%% file: main.tex
\RequirePackage{fix-cm}
\documentclass[a4paper,11pt]{article}
\pdfoutput=1

\usepackage{jheppub}
\usepackage[T1]{fontenc}
\usepackage{microtype}
\usepackage{amsmath,amssymb,mathtools}
\usepackage{bm}
\usepackage{booktabs}
\usepackage{placeins}
\usepackage{array}
\usepackage{xcolor}
\usepackage{listings}
\usepackage{tikz}
\usetikzlibrary{arrows.meta,positioning,shapes.geometric,shapes.multipart,fit,backgrounds,calc,decorations.pathreplacing}

\definecolor{sdpxBlue}{RGB}{27,79,138}
\definecolor{sdpxBlueBg}{RGB}{235,243,252}
\definecolor{sdpxTeal}{RGB}{18,116,117}
\definecolor{sdpxTealBg}{RGB}{232,246,246}
\definecolor{sdpxAmber}{RGB}{176,102,16}
\definecolor{sdpxAmberBg}{RGB}{254,246,232}
\definecolor{sdpxPurple}{RGB}{106,56,142}
\definecolor{sdpxPurpleBg}{RGB}{244,237,250}
\definecolor{sdpxCrimson}{RGB}{156,39,48}
\definecolor{sdpxCrimsonBg}{RGB}{252,238,240}
\definecolor{sdpxSlate}{RGB}{55,65,81}
\definecolor{sdpxSlateBg}{RGB}{244,246,249}
\definecolor{sdpxGrayBg}{RGB}{246,247,249}

\newcommand{\sdpx}{\texttt{SDPX.rs}}
\newcommand{\sdpb}{\texttt{SDPB}}
\newcommand{\sdpaomp}{\texttt{SDPA-OMP}}
\newcommand{\scone}{\texttt{scone}}
\newcommand{\mosek}{\texttt{MOSEK}}
\newcommand{\qics}{\texttt{QICS}}
\newcommand{\clarabel}{\texttt{Clarabel.rs}}
\newcommand{\svec}{\operatorname{svec}}

\newcommand{\Tr}{\operatorname{Tr}}
\newcommand{\diag}{\operatorname{diag}}
\newcommand{\cK}{\mathcal{K}}
\newcommand{\cO}{\mathcal{O}}
\newcommand{\cM}{\mathcal{M}}
\newcommand{\cH}{\mathcal{H}}
\newcommand{\R}{\mathbb{R}}
\newcommand{\C}{\mathbb{C}}
\newcommand{\bS}{\mathbb{S}}

\title{\boldmath \sdpx: A High-Precision Conic Solver in Rust for the Numerical Bootstrap}

\author[a,b,c]{Yongjun Xu}

\affiliation[a]{School of Fundamental Physics and Mathematical Sciences,\\
Hangzhou Institute for Advanced Study, UCAS, Hangzhou 310024, China}
\affiliation[b]{Institute of Theoretical Physics, Chinese Academy of Sciences,\\
Beijing 100190, China}
\affiliation[c]{University of Chinese Academy of Sciences,\\
Beijing 100049, China}

\emailAdd{xuyongjun23@mails.ucas.ac.cn}

\abstract{
We present \sdpx{}, an open-source conic optimization solver in Rust for
the numerical bootstrap. A single homogeneous primal--dual interior-point
engine unifies linear, second-order, semidefinite, sampled polynomial
matrix and operator relative entropy programs across \texttt{Float64} and
multiprecision \texttt{MPFR} arithmetic. Combining cone-specific Schur
reductions with residue-number-system matrix multiplication, certified
\texttt{f64}-preconditioned iterative refinement and centered-iterate
warm starts, \sdpx{} bridges specialized high-precision bootstrap codes
and general-purpose conic solvers. Across six benchmarks in effective
field theory, $S$-matrix scattering, matrix quantum mechanics, lattice
gauge theory and the 3D Ising CFT, \sdpx{} achieves $7.5$--$9.0\times$
speedups over \sdpb{} at matched precisions while also converging at
lower working precision and memory. On larger-scale instances, it
outperforms both \sdpaomp{} and \scone{} with speedups growing to an
order of magnitude at high truncation; it further extends thermal KMS
bounds beyond double-precision limits and remains competitive with
\mosek{} in double precision at a fraction of peak memory.
}


\hypersetup{
    pdftitle={SDPX.rs: A High-Precision Conic Solver in Rust for the Numerical Bootstrap},
    pdfauthor={Yongjun Xu}
}

\begin{document}
\maketitle
\flushbottom

\section{Introduction}
\label{sec:intro}

By combining algebraic consistency conditions with positivity, the
numerical bootstrap derives rigorous bounds on physical observables,
either across spaces of consistent theories or within a specific
strongly coupled model. Without assuming a microscopic Lagrangian,
crossing symmetry and unitarity in conformal field theories (CFTs)
constrain scaling dimensions and operator product expansion (OPE)
coefficients~\cite{Rattazzi:2008pe,El-Showk:2012cjh,Kos:2014bka,Poland:2018epd},
augmented in two dimensions by modular
invariance~\cite{Hellerman:2009bu,Friedan:2013cba,Collier:2016cls,Afkhami-Jeddi:2019zci,Hartman:2019pcd}.
In scattering theory, analyticity, crossing and partial-wave unitarity
carve out the allowed Wilson coefficients of effective field theories
(EFTs)~\cite{Adams:2006sv,Arkani-Hamed:2020blm,Caron-Huot:2020cmc,Tolley:2020gtv,Bellazzini:2020cot}
and the space of admissible
$S$-matrices~\cite{Paulos:2016but,Paulos:2017fhb,Guerrieri:2021ivu,Kruczenski:2022lot,EliasMiro:2026phases},
extending even to gravitational EFTs despite the $t$-channel graviton
pole~\cite{Caron-Huot:2021rmr}.
Conversely, when starting from a microscopic Hamiltonian or lattice
action, positivity paired with equations of motion or Schwinger--Dyson
loop equations bounds energies and correlators in quantum mechanics and
matrix models~\cite{Lin:2020mme,Han:2020bkb,Berenstein:2021dyf,Kazakov:2021lel}
as well as spin correlations and Wilson loops on the
lattice~\cite{Anderson:2016rcw,Cho:2022lcj,Kazakov:2022xuh,Kazakov:2024ald},
while Kubo--Martin--Schwinger (KMS) conditions extend such bounds to
thermal equilibrium~\cite{Fawzi:2023fpg,Cho:2024owx}. Closely related
semidefinite hierarchies bound ground-state energies in quantum
many-body systems~\cite{Barthel:2012sdp} and quantum Bell
correlations~\cite{Navascues:2008npa}. After finite truncation and,
where needed, convex relaxation, all of these problems reduce to conic
optimization.

Sharpening the resulting bounds requires pushing these truncations to
higher order, whether by enlarging an operator or amplitude basis or by
refining a kinematic grid. Doing so rapidly inflates the underlying
conic program, expanding dense moment and Wilson-loop matrices in
matrix and lattice models while multiplying linear inequalities and
low-dimensional Lorentz cones across energies and spins in dispersive
and $S$-matrix calculations. Finer truncations also degrade numerical
conditioning: high-order conformal block derivatives, near-threshold
partial-wave projections, and high-weight moment or entropy blocks
develop steep scale hierarchies and basis cancellations that render the
interior-point Newton systems too ill-conditioned for \texttt{Float64}
arithmetic~\cite{Simmons-Duffin:2015qma,Landry:2019qug}. Moving to
multiprecision arithmetic restores stability, at the cost of making the
assembly and factorization of these linear systems the dominant
computational bottleneck. Practical bootstrap studies compound this
expense further, since refining discretizations, rotating objectives
along an extremal boundary, or tracking allowed islands across external
parameters requires solving long sequences of closely related conic
programs~\cite{Kos:2016ysd,Reehorst:2021ykw}.

Existing solvers address these demands by balancing generality against
problem-specific structure in different ways. General-purpose conic solvers such as
\mosek~\cite{mosek}, \clarabel~\cite{Goulart:2024clarabel} and
\texttt{Hypatia.jl}~\cite{Coey:2020hypatia} accommodate linear,
second-order cone and semidefinite constraints within a single model,
and \texttt{Hypatia.jl} further supports arbitrary precision through
Julia's \texttt{BigFloat} type, yet treating structured bootstrap
constraints as generic dense or sparse blocks forfeits crucial
algebraic reductions. Conversely, specialized bootstrap and quantum
information solvers achieve high efficiency by tailoring their
representations to a single problem class: \scone{} enforces
partial-wave unitarity $|S_\ell(s)|\leq 1$ directly on discs in the
complex plane with automatic precision
selection~\cite{Guerrieri:2026scone}, \sdpb{} exploits the low-rank
bilinear structure of sampled polynomial matrix programs at arbitrary
precision~\cite{Simmons-Duffin:2015qma,Landry:2019qug},
\sdpaomp{} solves explicit multiprecision semidefinite
programs~\cite{Nakata:2010sdpa,Zheng:sdpa_omp}, and \qics{} imposes
operator relative entropy inequalities directly in double
precision~\cite{He:2024qics}. Can a single solver exploit each of
these structures within a unified framework while allowing the working
precision to match the numerical demands of the problem?

To address this question, we present \sdpx~\cite{sdpx_rs}, an
open-source conic solver written in Rust for the numerical bootstrap.
Building on the homogeneous primal--dual interior-point architecture of
\clarabel~\cite{Goulart:2024clarabel}, \sdpx{} executes the same
predictor--corrector method in hardware double precision or in
\texttt{MPFR} arithmetic at a user-selected precision, returning either
an optimal primal--dual pair or an infeasibility certificate. Although
the Newton system couples all shared variables, cone-specific structure
keeps its assembly compact: \sdpx{} compresses each eliminated
three-dimensional Lorentz unitarity disc to two constraint rows,
contracts sampled polynomial matrix blocks directly in the factored
bilinear representation of
\sdpb~\cite{Simmons-Duffin:2015qma,Landry:2019qug}, and evaluates
primal barrier gradients and Hessians to support operator relative
entropy cones. To accelerate multiprecision
linear algebra, \sdpx{} evaluates dense matrix products via residue
number systems (\texttt{RNS-BLAS}) and can solve the Newton equations
by mixed-precision iterative refinement, verifying residuals at the
requested precision and falling back to a full-precision factorization
whenever necessary. Across sequences of nearby problems, the solver can
reuse prepared data structures and warm-start from an interior-point
iterate of the preceding solve.

We evaluate \sdpx{} against five reference solvers across the six
bootstrap applications summarized in Table~\ref{tab:solver_ecosystem},
finding that relative performance depends on both cone structure and
working precision. In the high-precision regime, \sdpx{} is consistently
faster than the multiprecision solvers \sdpb{} and \sdpaomp{}; on the
three-dimensional Ising benchmark it also converges at a lower working
precision than \sdpb{} and uses less memory
(Tables~\ref{tab:bench_sdp_osc} and~\ref{tab:bench_pmp_prec}). For the
thermal two-matrix model, it outperforms \qics{} in double precision on
low-truncation instances and, at 256 and 512 bits, delivers converged
two-sided energy bounds at truncations where double precision stalls
(Table~\ref{tab:bench_ore}). In the scalar $S$-matrix bootstrap,
\scone{} remains faster at small truncations, whereas \sdpx{} becomes
faster once large truncations demand sustained multiprecision arithmetic
(Table~\ref{tab:bench_socp_rho}). In double precision, \sdpx{} is faster
than \mosek{} on all but the smallest gravitational EFT linear programs
(Table~\ref{tab:bench_lp_eft}); on large lattice $\mathrm{SU}(2)$
semidefinite programs it is somewhat slower than \mosek{} but needs more
than an order of magnitude less peak memory at the largest cutoff
(Table~\ref{tab:bench_sdp_su2}). Finally, warm starts
consistently reduce cumulative runtime when adding EFT positivity
constraints, rotating the $S$-matrix objective, or updating the Ising
crossing equations along a $\Sigma$-navigator trajectory.

\begin{table}[!htbp]
\centering
\small
\setlength{\tabcolsep}{3pt}
\renewcommand{\arraystretch}{1.15}
\begin{tabular*}{\linewidth}{@{\extracolsep{\fill}}lllc@{}}
\toprule
\textbf{Application} & \textbf{Formulation} & \textbf{Reference solver}
 & \textbf{Section} \\
\midrule
Gravitational EFT & Linear program & \mosek~\cite{mosek}
 & \ref{sec:bench_lp} \\
Scalar scattering & Unitarity discs & \scone~\cite{Guerrieri:2026scone}
 & \ref{sec:bench_socp} \\
Two matrices ($T=0$) & Moment SDP & \sdpaomp~\cite{Nakata:2010sdpa,Zheng:sdpa_omp}
 & \ref{sec:bench_osc} \\
Two matrices ($T>0$) & PSD and ORE cones & \qics~\cite{He:2024qics}
 & \ref{sec:bench_osc} \\
Lattice $\mathrm{SU}(2)$ & Wilson loop SDP & \mosek~\cite{mosek}
 & \ref{sec:bench_lym} \\
3D Ising (M27) & Sampled PMP & \sdpb~\cite{Landry:2019qug}
 & \ref{sec:bench_pmp} \\
\bottomrule
\end{tabular*}
\caption{Bootstrap problems and reference solvers used in the comparisons
with \sdpx{}. SDP and PMP denote semidefinite and polynomial matrix
programs. PSD and ORE denote positive semidefinite and operator relative
entropy constraints. Table~\ref{tab:benchmark_settings} gives the
working precisions and convergence tolerances.}
\label{tab:solver_ecosystem}
\end{table}

The remainder of this paper is organized as follows.
Section~\ref{sec:structure} formulates the bootstrap positivity
conditions as conic programs and distinguishes exact structural
reductions from convex relaxations. Section~\ref{sec:algorithms}
presents the interior-point algorithm of \sdpx{}, detailing its
cone-specific Newton assembly, multiprecision linear algebra,
original-coordinate verification and warm starts.
Section~\ref{sec:benchmarks} describes our evaluation protocol and
reports the numerical benchmarks across all six physical systems, and
Section~\ref{sec:conclusion} summarizes our conclusions and outlines
directions for GPU acceleration. Appendices~\ref{app:interfaces}
and~\ref{app:repro} provide interface examples and complete
reproducibility specifications, respectively.

\section{Conic Formulation and Bootstrap Problem Classes}
\label{sec:structure}

Before turning to solver algorithms, we place the physical problems of
Table~\ref{tab:solver_ecosystem} in a common convex-optimization
framework. We review how primal--dual conic duality certifies both
observable bounds and spectral exclusions, catalog the five cone
families that encode physical positivity across our benchmarks, and
distinguish exact structural reductions from convex relaxations.

\subsection{Primal--Dual Formulation and Bootstrap Bounds}
\label{sec:conic_duality}

Bootstrap calculations typically take one of two forms: extremizing an
observable over all configurations compatible with physical consistency,
or testing whether a proposed spectrum is feasible at all. In the
$\mathrm{SU}(2)$ lattice bootstrap of Section~\ref{sec:bench_lym}, for
instance, the unknowns are Wilson loop expectation values subject to
linear Schwinger--Dyson loop equations and positive semidefinite path
Gram matrices, and one minimizes the elementary plaquette
$W(\Box)$~\cite{Kazakov:2024ald}. In the Ising conformal bootstrap of
Section~\ref{sec:bench_pmp}, by contrast, one tests whether a candidate
pair of scaling dimensions is compatible with crossing symmetry and
unitarity. Both tasks admit the same conic formulation.

Collecting the real optimization variables in $x\in\R^n$, we write the
affine constraints in slack form as $s=b-Ax\in\cK$, where
$A\in\R^{m\times n}$, $b\in\R^m$ and
$\cK=\cK_1\times\cdots\times\cK_{N_{\rm c}}$ is a Cartesian product of closed
convex cones. Given a linear cost $q\in\R^n$, the primal and dual conic
programs are~\cite{Nesterov:1994,Boyd:2004,Goulart:2024clarabel}
\begin{align}
\text{(Primal)}\quad
  &\min_{x,s}\; q^\top x
  &&\text{subject to}\quad Ax+s=b,\quad s\in\cK,
  \label{eq:conic_primal}\\
\text{(Dual)}\quad
  &\max_{z}\; -b^\top z
  &&\text{subject to}\quad A^\top z+q=0,\quad z\in\cK^*.
  \label{eq:conic_dual}
\end{align}
(\sdpx{} also accepts a positive semidefinite quadratic objective term
$\tfrac12 x^\top P x$~\cite{Goulart:2024clarabel}; because every
bootstrap problem in Section~\ref{sec:benchmarks} has a linear
objective, we set $P=0$ throughout.) Here $z$ lies in the dual cone
\begin{equation}
\cK^* = \{z\in\R^m \mid z^\top s\geq 0
           \text{ for all }s\in\cK\}
       = \cK_1^*\times\cdots\times\cK_{N_{\rm c}}^*.
\label{eq:dual_cone}
\end{equation}
In particular, $d$ linear equalities---such as loop equations or
functional normalizations---fix the corresponding slack block to the
zero cone $\cK_0^d=\{0\}^d$, whose dual $(\cK_0^d)^*=\R^d$ leaves the
associated Lagrange multipliers unrestricted.

\paragraph{Duality gap and optimality.}
Weak duality guarantees that every dual-feasible point bounds the
primal optimum from below: for any primal-feasible $(x,s)$
in~\eqref{eq:conic_primal} and dual-feasible $z$
in~\eqref{eq:conic_dual}, substituting $q=-A^\top z$ and $b=Ax+s$ gives
\begin{equation}
q^\top x + b^\top z
= -z^\top Ax + (Ax+s)^\top z
= s^\top z \geq 0,
\label{eq:duality_gap}
\end{equation}
by~\eqref{eq:dual_cone}. Optimality is therefore certified by the
Karush--Kuhn--Tucker (KKT)
conditions~\cite{Boyd:2004,Goulart:2024clarabel}
\begin{equation}
\begin{aligned}
Ax+s &= b,      & s &\in\cK,   &&\text{(primal feasibility)} \\
A^\top z+q &= 0,& z &\in\cK^*, &&\text{(dual feasibility)} \\
s^\top z &= 0.  &   &          &&\text{(complementary slackness)}
\end{aligned}
\label{eq:kkt_conds}
\end{equation}
Conversely, under Slater's condition---the existence of a point
$\bar x$ with $b-A\bar x\in\operatorname{ri}\cK$, satisfying all linear
equalities exactly while lying in the relative interior of the
remaining cones---every primal minimizer admits a KKT multiplier $z$.
Although the objective gap $q^\top x+b^\top z$ equals $s^\top z$ for
any exactly feasible pair, nonzero feasibility residuals at an
approximate iterate decouple the two; our post-solve checks in
Section~\ref{sec:verification} therefore bound both quantities
independently.

\paragraph{Bounds on an observable.}
This primal--dual structure cleanly separates numerical optimization
error from physical truncation error. In the lattice gauge theory
example, let $W_{\min}^{(L)}$ and $W_{\max}^{(L)}$ denote the extrema
of the plaquette $W(\Box)=c^\top x$ subject to loop equations and
positivity constraints truncated to loops of length at most
$L$~\cite{Kazakov:2024ald}. Because the true expectation values satisfy
every retained constraint, the physical value $W_{\mathrm{phys}}(\Box)$
lies inside $[W_{\min}^{(L)},W_{\max}^{(L)}]$. Minimizing $\pm c^\top x$
corresponds to setting $q=\pm c$; for any dual-feasible
multipliers $z_\pm\in\cK^*$ satisfying $A^\top z_\pm=\pm c$ (with
$q=\mp c$ in~\eqref{eq:conic_dual}), weak duality implies
\begin{equation}
-b^\top z_- \leq W_{\min}^{(L)}
\leq W_{\mathrm{phys}}(\Box)
\leq W_{\max}^{(L)} \leq b^\top z_+.
\label{eq:weak_duality}
\end{equation}
Thus any dual-feasible point $z_-$ (or $z_+$) already furnishes a
rigorous outer bound on $W_{\mathrm{phys}}(\Box)$, while a feasible
primal--dual pair $(x,s,z_-)$ brackets the truncated endpoint
$W_{\min}^{(L)}$ within $[-b^\top z_-,c^\top x]$, an interval of
numerical width $s^\top z_-$ by~\eqref{eq:duality_gap}. Even when both
duality gaps are driven to zero, the physical interval
$[W_{\min}^{(L)},W_{\max}^{(L)}]$ generally retains finite width at
finite cutoff $L$ because higher-order constraints have been omitted.

\paragraph{Feasibility and exclusion functionals.}
Setting $q=0$ reduces~\eqref{eq:conic_primal} to a
feasibility test. If a primal solution $(x,s)$ exists, every dual
vector $z\in\cK^*$ with $A^\top z=0$ satisfies
$b^\top z=(Ax+s)^\top z=s^\top z\geq0$; finding such a $z$ with
$b^\top z<0$ therefore certifies primal infeasibility.
(Section~\ref{sec:ipm_kkt} embeds primal--dual optimization and such
infeasibility certificates into a single homogeneous system.)

In the conformal bootstrap, this infeasibility certificate takes the
form of an exclusion functional. Fix the scaling dimension
$\Delta_\sigma$ of a $\mathbb Z_2$-odd scalar $\sigma$ in a unitary
three-dimensional CFT, and collect in $\vec V_{\cO}$ the retained
derivatives of each primary's contribution to the
$\langle\sigma\sigma\sigma\sigma\rangle$ crossing equation. Crossing
symmetry and unitarity require~\cite{Rattazzi:2008pe,El-Showk:2012cjh}
\begin{equation}
\sum_{\cO\neq\mathbf 1}\lambda_{\sigma\sigma\cO}^2\vec V_{\cO}
=-\vec V_{\mathbf 1},\qquad \lambda_{\sigma\sigma\cO}^2\geq0.
\label{eq:scalar_crossing}
\end{equation}
Testing whether every nonidentity scalar primary in
$\sigma\times\sigma$ can satisfy $\Delta\geq\Delta_{\mathrm{gap}}$
asks whether $-\vec V_{\mathbf 1}$ lies in the convex cone generated
by the allowed vectors $\vec V_{\cO}$. A linear functional $\alpha$
obeying
\[
\alpha(\vec V_{\mathbf 1})=1,\qquad
\alpha(\vec V_{\cO})\geq0
\quad\text{for every allowed }\cO\neq\mathbf 1
\]
evaluates to a nonnegative left-hand side against $-1$ on the right
of~\eqref{eq:scalar_crossing}, ruling out the proposed gap even at
finite derivative truncation---whereas nonnegative OPE weights
satisfying~\eqref{eq:scalar_crossing} establish compatibility only
with the retained derivatives. Because the allowed dimensions
$\Delta\geq\Delta_{\mathrm{gap}}$ form a continuum, searching
directly for $\alpha$ (as in Section~\ref{sec:bench_pmp}) requires
encoding positivity over continuous spectral or kinematic ranges
within finite-dimensional convex cones, motivating the conic
representations to which we now turn.

\subsection{Positivity Constraints and Conic Representations}
\label{sec:positivity_cones}

\begin{figure}[t]
\centering
\resizebox{!}{207.75pt}{%
\begin{tikzpicture}[
  x=1mm,y=1mm,>=Stealth,line cap=round,line join=round,
  every node/.style={inner sep=0pt,outer sep=0pt,text=sdpxSlate},
  head/.style={anchor=west,font=\sffamily\bfseries\fontsize{9}{11}\selectfont},
  name/.style={anchor=west,font=\sffamily\bfseries\fontsize{9}{10}\selectfont,text=black!90},
  expr/.style={anchor=west,font=\fontsize{9}{10}\selectfont},
  route/.style={font=\sffamily\bfseries\fontsize{8.3}{9.4}\selectfont},
  link/.style={line width=.8pt,-{Stealth[length=2.2mm,width=1.5mm]}},
  guide/.style={line width=.38pt,draw=sdpxSlate!65},
  fine/.style={line width=.35pt,draw=sdpxSlate!20},
  plotline/.style={line width=.85pt}
]
\path[use as bounding box] (0,0) rectangle (150,73);
\node[head] at (0.5,70.5) {Bootstrap constraint};
\node[head,anchor=center] at (77.5,70.5) {Formulation};
\node[head] at (104,70.5) {Cone in \texttt{SDPX.rs}};
\draw[sdpxSlate,line width=.65pt] (0,66.3) -- (150,66.3);
\foreach \y in {53.2,40.1,13.9} \draw[fine] (0,\y)--(150,\y);
\draw[fine] (0,27)--(89,27);
\begin{scope}[shift={(1.1,59.75)}]
  \draw[guide] (0,4.4)--(0,-4.2)--(11.9,-4.2);
  \foreach \x/\y in {1.3/3.1,3.2/-.7,5.1/-3.1,7.0/-4.2,8.9/-2.6,10.8/1.6}{
    \draw[sdpxBlue!45,line width=.5pt] (\x,-4.2)--(\x,\y);
    \fill[sdpxBlue] (\x,\y) circle[radius=.54mm];}
\end{scope}
\node[name] at (16.5,62.1) {Gravitational EFT positivity};
\node[expr] at (16.5,57.45) {$2\alpha_x[1]=1,\ \alpha_x[p^2]=0$};
\draw[link,sdpxBlue] (58,59.75)--(99.5,59.75);
\node[route,text=sdpxBlue] at (77.5,62.3) {LP};
\node[expr,anchor=center] at (77.5,57.35) {$H_{\rm EFT}x\geq 0$};
\node[name,text=sdpxBlue] at (104,62.1) {Zero and nonnegative cones};
\node[expr] at (104,57.45) {$\cK_0^2\times\R_+^N$};
\begin{scope}[shift={(7,46.65)}]
  \fill[sdpxTeal!10] (0,0) circle[radius=4.6mm];
  \draw[guide] (-5.9,0)--(5.9,0) (0,-5.4)--(0,5.4);
  \draw[sdpxTeal,plotline] (0,0) circle[radius=4.6mm];
  \draw[sdpxTeal,plotline] (0,0)--(2.9,2.1);
  \fill[sdpxTeal] (2.9,2.1) circle[radius=.59mm];
\end{scope}
\node[name] at (16.5,49) {$S$-matrix unitarity};
\node[expr] at (16.5,44.35) {$|S_\ell(s)|\leq 1$};
\draw[link,sdpxTeal] (58,46.65)--(99.5,46.65);
\node[route,text=sdpxTeal] at (77.5,49.2) {SOCP};
\node[name,text=sdpxTeal] at (104,49) {Lorentz cone};
\node[expr] at (104,44.35) {$(1,\operatorname{Re}S_\ell,\operatorname{Im}S_\ell)\in\mathcal{Q}_3$};
\begin{scope}[shift={(2.4,29.0)}]
  \draw[sdpxPurple,line width=.55pt] (0,0) rectangle (9.2,9.2);
  \fill[sdpxPurple!30] (0,9.2) rectangle (4.6,4.6);
  \fill[sdpxPurple!60] (4.6,4.6) rectangle (9.2,0);
  \draw[sdpxPurple!60,line width=.36pt,step=2.3mm] (0,0) grid (9.2,9.2);
  \draw[sdpxPurple,line width=.55pt] (0,4.6)--(9.2,4.6) (4.6,0)--(4.6,9.2);
\end{scope}
\node[name] at (16.5,35.9) {Moments and Wilson loops};
\node[expr] at (16.5,31.25) {$[\langle\cO_a^\dagger\cO_b\rangle]_{ab}\succeq 0$};
\begin{scope}[shift={(1.1,20.45)}]
  \draw[guide] (0,4.6)--(0,-4.1)--(12,-4.1);
  \draw[sdpxPurple,plotline] (.45,3.85) .. controls (2.8,-8.1) and (4.5,2.8) .. (6.4,.35)
       .. controls (8,-1.7) and (9.9,-4.85) .. (11.5,3.85);
\end{scope}
\node[name] at (16.5,22.8) {Conformal bootstrap};
\node[expr] at (16.5,18.15) {$M_j(\xi;x)\succeq 0,\quad\xi\geq0$};
\draw[sdpxPurple,line width=.8pt] (58,33.55)--(88,33.55)
  .. controls (92.5,33.55) and (91.5,27) .. (95.6,27);
\draw[sdpxPurple,line width=.8pt] (58,20.45)--(88,20.45)
  .. controls (92.5,20.45) and (91.5,27) .. (95.6,27);
\draw[sdpxPurple,link] (95.6,27)--(99.5,27);
\node[route,text=sdpxPurple] at (74.2,36.1) {Explicit SDP};
\node[route,text=sdpxPurple] at (74.2,23) {PMP via SOS};
\node[name,text=sdpxPurple] at (104,29.4) {Positive semidefinite cone};
\node[expr] at (104,24.55) {$\bS_+^r$};
\begin{scope}[shift={(1.1,5.9)}]
  \fill[sdpxCrimson!11] (0,0) -- plot[domain=0.002:1.85,samples=48]
    ({5.8*\x},{5.25*\x*ln(\x)}) -- (0,5.974) --cycle;
  \draw[guide] (0,6.45)--(0,-3.3) (0,0)--(12,0);
  \draw[sdpxCrimson,plotline] (0,0) -- plot[domain=0.002:1.85,samples=48]
    ({5.8*\x},{5.25*\x*ln(\x)});
\end{scope}
\node[name] at (16.5,9.65) {Thermal equilibrium};
\node[expr] at (16.5,4.9) {$\beta C\succeq D_{\mathrm{op}}(A\Vert\widetilde B)$};
\draw[sdpxCrimson,link] (58,7.25)--(99.5,7.25);
\node[route,text=sdpxCrimson] at (77.5,9.85) {KMS inequality};
\node[name,text=sdpxCrimson] at (104,9.65) {Operator relative entropy};
\node[expr] at (104,4.9) {$\cK_{\mathrm{ORE}}$};
\draw[sdpxSlate,line width=.55pt] (0,.55)--(150,.55);
\end{tikzpicture}%
}
\caption{Conic representations of bootstrap constraints in \sdpx{}.
The two purple arrows lead to the same positive semidefinite (PSD)
cone. Moment matrices enter the semidefinite program (SDP) directly,
while a polynomial matrix program (PMP) introduces auxiliary PSD
matrices through a sum-of-squares (SOS) representation. The last row
shows the operator relative entropy cone.}
\label{fig:conic_hierarchy}
\end{figure}
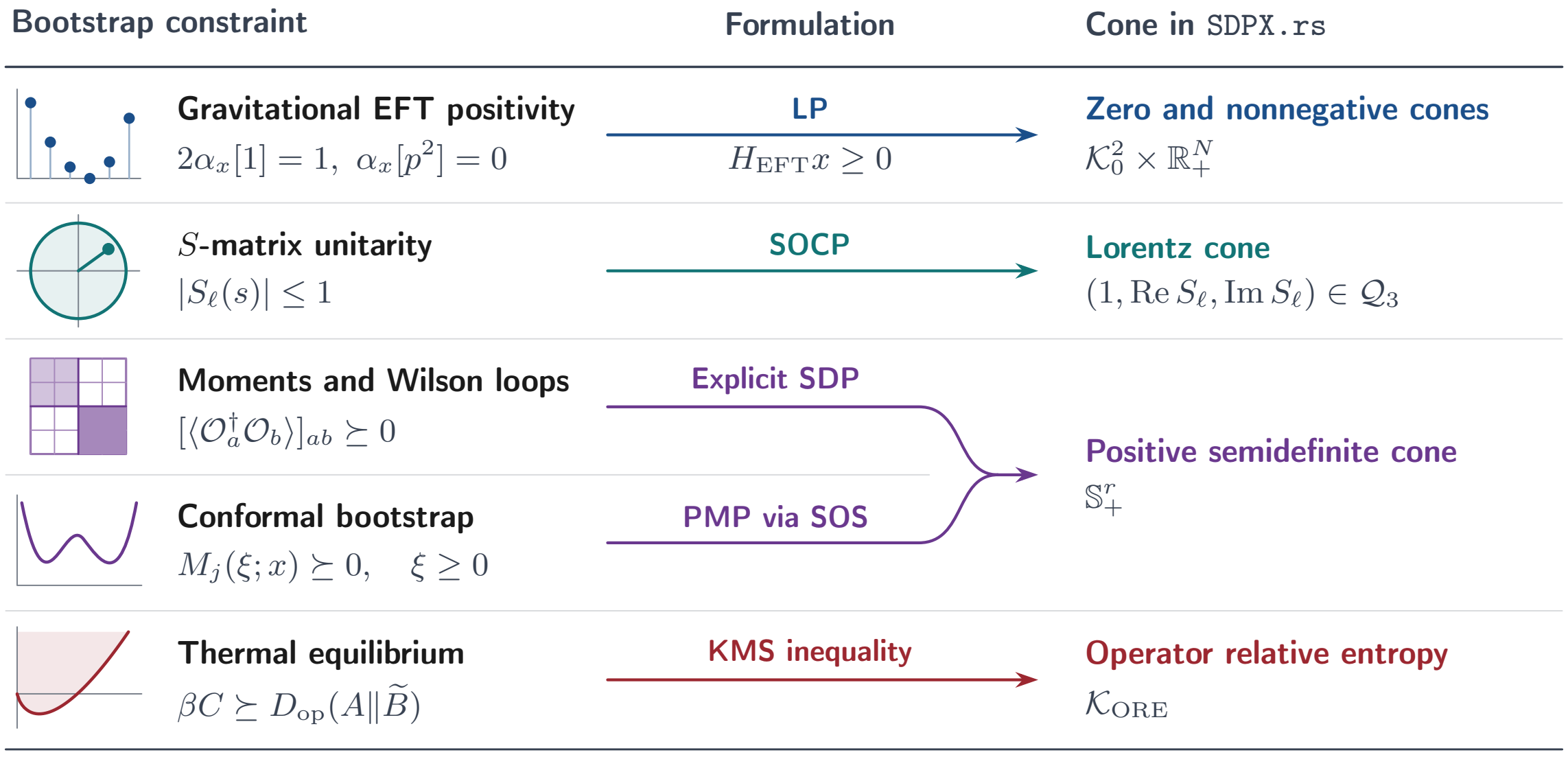

Partitioning the constraint in~\eqref{eq:conic_primal} into blocks
$s_j=b_j-A_j x\in\cK_j$ maps each physical positivity condition to one
of the five cone representations summarized in
Figure~\ref{fig:conic_hierarchy}. Even when two problems share the
same cone, their algebraic structure can differ sharply: in the lattice
bootstrap, each entry of a positive semidefinite slack block is a
Wilson loop expectation value~\cite{Kazakov:2024ald}, whereas in the
conformal bootstrap, auxiliary Gram matrices enter through low-rank
sampled basis vectors to certify polynomial positivity over a
continuous range of scaling dimensions~\cite{Simmons-Duffin:2015qma}.
Section~\ref{sec:schur_reductions} shows how \sdpx{} exploits this
distinction when assembling the Schur complement.

\paragraph{Zero and nonnegative cones (LP).}
A linear program (LP) with $r$ equalities and $N$ scalar inequalities
corresponds to the product cone $\cK_0^r\times\R_+^N$. In the
five-dimensional gravitational EFT of Section~\ref{sec:bench_lp},
massless graviton exchange produces a $1/p^2$ pole at momentum
transfer $t=-p^2$ that obstructs the forward limit of the dispersion
relation. Following Ref.~\cite{Caron-Huot:2021rmr}, we smear the
improved fixed-$t$ relation below the heavy mass gap $M$ with a
functional $\alpha_x[h]=\int_0^M dp\,f_x(p)h(p)$, where $x$ collects
the coefficients of $f_x$ in a weighted Jacobi basis. Requiring
$\alpha_x$ to be nonnegative on every heavy-state partial-wave kernel
yields linear inequalities on $x$, while the two equalities
$2\alpha_x[1]=1$ and $\alpha_x[p^2]=0$ isolate $g_2$ and project out
$g_3$, giving
\begin{equation}
0\leq\alpha_x\!\left[\frac{8\pi G_N}{p^2}+2g_2+g_3p^2\right]
  =g_2+q^\top x,\qquad
q^\top x=8\pi G_N\alpha_x[p^{-2}].
\label{eq:gravity_positivity}
\end{equation}
Minimizing $q^\top x$ thus yields the tightest lower bound
$g_2\geq-q^\top x$ within the chosen functional space. Discretizing the
heavy spectrum---across sampled masses at even spins, finite impact
parameters and the large-impact-parameter tail---gives the conic
constraint
\[
\bigl(2\alpha_x[1]-1,\,\alpha_x[p^2],\,H_{\rm EFT}x\bigr)
\in\cK_0^2\times\R_+^N .
\]
Refining this kinematic grid appends rows to $H_{\rm EFT}$ while
leaving the variable dimension and the two equalities unchanged,
keeping the condensed Newton system of Section~\ref{sec:ipm_kkt} at a
fixed order across all four benchmark grids.

\paragraph{Second-order cones (SOCP).}
Partial-wave unitarity $|S_\ell(s)|\leq1$ restricts each complex
partial wave to the unit disc, which coincides with the $t=1$ slice of
the three-dimensional Lorentz cone
(Figure~\ref{fig:conic_hierarchy}). In general dimension, the
second-order (Lorentz) cone
\begin{equation}
\mathcal Q_d=\{(t,\bm u)\in\R\times\R^{d-1}\mid\|\bm u\|_2\leq t\}
\label{eq:soc_def}
\end{equation}
is self-dual ($\mathcal Q_d^*=\mathcal Q_d$). For four-dimensional
scattering of identical unit-mass scalars,
$S_\ell(s)=1+i\rho_2(s)f_\ell(s)$ with phase-space factor
$\rho_2(s)=\sqrt{1-4/s}$. At each sampled kinematic pair
$j=(s_k,\ell)$ with $s_k>4$ and even $\ell$, the partial wave
$f_\ell(s_k)$ depends linearly on the real coefficients $x$ of a
crossing-symmetric $\rho$
expansion~\cite{Paulos:2017fhb,EliasMiro:2026phases}; writing
$\rho_2(s_k)f_\ell(s_k)=u_j+i v_j$ maps the unitarity disc to
\begin{equation}
|S_\ell(s_k)|=|1-v_j+i u_j|\leq1
\quad\Longleftrightarrow\quad
(1,\,1-v_j,\,u_j)\in\mathcal Q_3 .
\label{eq:unitarity_disc}
\end{equation}
Each disc can equivalently be written as a $2\times2$ real symmetric
positive semidefinite block,
$\bigl(\begin{smallmatrix}2-v_j & u_j \\ u_j & v_j\end{smallmatrix}\bigr)\succeq0$,
though keeping the native $\mathcal Q_3$ representation avoids generic
SDP block overhead. Whereas \scone{} operates directly on these
complex discs~\cite{Guerrieri:2026scone}, \sdpx{} solves the SOCP on
the same kinematic grid with one $\mathcal Q_3$ block per disc
(Section~\ref{sec:bench_socp}). Because the first slack coordinate
in~\eqref{eq:unitarity_disc} is constant, only two rows of each
constraint block depend on $x$, allowing \sdpx{} to compress each
disc's contribution to the Schur complement to two rows
(Section~\ref{sec:schur_reductions}).

\paragraph{Positive semidefinite cones (SDP).}
Positivity of $\langle\cO^\dagger\cO\rangle$ for any superposition
$\cO=\sum_a v_a\cO_a$ requires the Gram matrix
$[\langle\cO_a^\dagger\cO_b\rangle]_{ab}$ to be positive semidefinite.
For real symmetric blocks the cone is
$\bS_+^r=\{X\in\bS^r\mid v^\top Xv\geq0\text{ for all }v\in\R^r\}$,
which is self-dual under $\Tr(XY)$. In the planar two-matrix model of
Section~\ref{sec:bench_osc}, with
$\omega(B)=N^{-1}\langle0|\Tr B|0\rangle$, Hilbert-space positivity
and $H-E_0\succeq0$ give two matrix inequalities on the singlet ground
state~\cite{Han:2020bkb,Lin:2025srf},
\begin{equation}
\bigl[\omega(\cO_a^\dagger\cO_b)\bigr]_{ab}\succeq0,
\qquad
\bigl[\omega(\cO_a^\dagger[H,\cO_b])\bigr]_{ab}\succeq0.
\label{eq:matrix_positivity}
\end{equation}
In the Euclidean $\mathrm{SU}(2)$ lattice gauge theory of
Section~\ref{sec:bench_lym}, let $U_a$ be parallel transporters along
paths $\gamma_a$ sharing initial and final sites, so concatenating
$\gamma_a^{-1}$ with $\gamma_b$ forms a closed Wilson
loop~\cite{Anderson:2016rcw,Kazakov:2024ald},
\begin{equation}
\cM_{ab}=\tfrac12\langle\Tr(U_a^\dagger U_b)\rangle
        =W(\gamma_a^{-1}\gamma_b),\qquad \cM\succeq0.
\label{eq:wilson_gram}
\end{equation}
Here $\cM\succeq0$ because for any $M=\sum_a v_a U_a$,
$\Tr(M^\dagger M)\geq0$ holds pointwise on every link configuration
and the Euclidean Boltzmann weight $e^{-S_W}$ is positive;
Osterwalder--Schrader reflection across lattice planes supplies
additional PSD blocks.

\paragraph{Polynomial matrix programs and sums of squares.}
In the mixed-correlator Ising bootstrap of
Section~\ref{sec:bench_pmp}, a $\mathbb Z_2$-even primary $\cO$ can
appear in both $\sigma\times\sigma$ and $\epsilon\times\epsilon$, so
applying an exclusion functional $\alpha$ produces a quadratic form in
$(\lambda_{\sigma\sigma\cO},\lambda_{\epsilon\epsilon\cO})$. Positivity
for unrestricted OPE couplings requires a $2\times2$ PSD matrix,
whereas $\mathbb Z_2$-odd exchanges in $\sigma\times\epsilon$ (and the
isolated pair at fixed OPE ratio) yield scalar
inequalities~\cite{Kos:2014bka,Kos:2016ysd}.

In each sector $j$ of fixed spin and symmetry with
$\Delta\geq\Delta_j^{\min}$, set $\xi=\Delta-\Delta_j^{\min}$ and
approximate the conformal block derivatives by polynomials times a
common positive prefactor. Stripping off this prefactor and fixing one
of the $N$ functional components by normalization yields a polynomial
matrix program (PMP) in the remaining variables $x$,
\begin{equation}
M_j(\xi;x)\equiv M_j^{(0)}(\xi)
  +\sum_{n=1}^{N-1}x_n M_j^{(n)}(\xi)\succeq0
\qquad\text{for all }\xi\geq0 .
\label{eq:pmp_def}
\end{equation}
For an $m\times m$ polynomial matrix $M(\xi)$ of degree at most $d$,
positivity on the half-line $\xi\geq0$ is equivalent to the existence
of PSD Gram matrices $Y_0,Y_1$ satisfying the sum-of-squares (SOS)
identity~\cite{Simmons-Duffin:2015qma}
\begin{equation}
M(\xi)=\bigl(I_m\otimes v_0(\xi)\bigr)^\top Y_0\bigl(I_m\otimes v_0(\xi)\bigr)
      +\xi\,\bigl(I_m\otimes v_1(\xi)\bigr)^\top Y_1\bigl(I_m\otimes v_1(\xi)\bigr),
\label{eq:pmp_sos}
\end{equation}
for polynomial bases $v_a(\xi)$
through degree $\lfloor(d-a)/2\rfloor$ ($a=0,1$), with the second term
absent when $d=0$.

Rather than matching coefficients in the monomial basis---which becomes
severely ill-conditioned at high degree $d$---one evaluates $M(\xi)$
at $d+1$ sample nodes $\xi_0,\ldots,\xi_d\geq0$ weighted by the
stripped conformal-block prefactor, and orthogonalizes low-degree
polynomials against this prefactor weighting (via a small Cholesky or
QR factorization) to obtain well-conditioned bilinear-basis values
$v_a(\xi_k)$ directly at the
nodes~\cite{Simmons-Duffin:2015qma,Landry:2019qug}. This sampling
differs fundamentally from the kinematic grids in the EFT and
$S$-matrix programs above: discretizing non-polynomial kernels in mass
or energy enforces positivity only at the chosen grid points and can
miss violations between them (see Figure~\ref{fig:eft_dispersion}),
whereas both sides of~\eqref{eq:pmp_sos} are polynomials of degree at
most $d$. Matching them at any $d+1$ distinct nodes enforces the
polynomial identity~\eqref{eq:pmp_sos} everywhere, so $Y_0,Y_1\succeq0$
guarantees positivity of the polynomial approximation across the entire
continuous half-line $\xi\geq0$, while leaving each sampled constraint
matrix as a low-rank outer product of $v_a(\xi_k)$ that \sdpx{}
contracts directly in Section~\ref{sec:schur_reductions}.

\paragraph{Operator relative entropy cones.}
At finite temperature, Gram positivity in~\eqref{eq:matrix_positivity}
persists, whereas downward transitions from excited states can violate
the ground-state commutator inequality. In the ungauged two-matrix
model of Section~\ref{sec:bench_osc}, where the Gibbs trace
$\langle Q\rangle_\beta=\Tr_{\cH}(e^{-\beta H}Q)/Z_\beta$ includes
both singlet and nonsinglet states~\cite{Adams:2025nww}, write
$\omega_\beta(X)=N^{-1}\langle\Tr X\rangle_\beta$ at inverse
temperature $\beta>0$ and define for $r$ operators in a symmetry
sector
\begin{equation}
A_{ab}=\omega_\beta(\cO_a^\dagger\cO_b),\qquad
\widetilde B_{ab}=\omega_\beta(\cO_b\cO_a^\dagger),\qquad
C_{ab}=\omega_\beta(\cO_a^\dagger[H,\cO_b]).
\label{eq:kms_mats}
\end{equation}
The Kubo--Martin--Schwinger (KMS) condition relates the two operator
orderings $A$ and $\widetilde B$ and, for $A,\widetilde B\succ0$,
implies~\cite{Fawzi:2023fpg,Cho:2024owx}
\begin{equation}
\beta C\succeq D_{\mathrm{op}}(A\Vert\widetilde B)
\equiv -A^{1/2}\log\!\bigl(A^{-1/2}\widetilde B A^{-1/2}\bigr)A^{1/2}.
\label{eq:kms_ore}
\end{equation}
To see how the logarithm arises, let $p_n=e^{-\beta E_n}/Z_\beta$ so
that $\beta(E_m-E_n)=-\log(p_m/p_n)$ for each transition $n\to m$.
Stacking $\sqrt{p_n/N}\,\langle m|\cO_a|n\rangle$ (including color
indices) in column $a$ of $V$ and setting $R=\diag(p_m/p_n)$ gives
$A=V^\dagger V$, $\widetilde B=V^\dagger R V$ and
$\beta C=V^\dagger(-\log R)V$. Since $U=VA^{-1/2}$ satisfies
$U^\dagger U=I$, operator Jensen's inequality for $-\log$ yields
$-\log(U^\dagger R U)\preceq U^\dagger(-\log R)U$, and conjugating by
$A^{1/2}$ gives~\eqref{eq:kms_ore}.\footnote{A trace-class Gibbs
density matrix $e^{-\beta H}/Z_\beta$ is not required to obtain this
cone: for any algebraic state $\omega$ with a cyclic and separating
GNS vector $|\Omega\rangle$, the Tomita--Takesaki modular operator
$\Delta_\omega$ satisfies
$A_{ab}=\langle\cO_a\Omega|\cO_b\Omega\rangle$ and
$\widetilde B_{ab}=\omega(\cO_b\cO_a^\dagger)=\langle\cO_a\Omega|\Delta_\omega\cO_b\Omega\rangle$.
Applying operator Jensen's inequality to the spectral decomposition of
$\Delta_\omega$ yields
$[\langle\cO_a\Omega|(-\log\Delta_\omega)\cO_b\Omega\rangle]_{ab}\succeq D_{\mathrm{op}}(A\Vert\widetilde B)$
even in non-thermal settings; for a $\beta$-KMS state,
$-\log\Delta_\omega$ generates $\beta[H,\cdot]$ and
recovers~\eqref{eq:kms_ore}.}

Although the matrix logarithm admits semidefinite
approximations~\cite{Fawzi:2019ore}, both \qics{} and \sdpx{} impose
$(\beta C,A,\widetilde B)\in\cK_{\mathrm{ORE}}(r)$ directly on each
real symmetric block, where
\begin{equation}
\cK_{\mathrm{ORE}}(r)=
\operatorname{cl}\!\left\{(T,X,Y)\in(\bS^r)^3\mid
X,Y\succ0,\quad T\succeq D_{\mathrm{op}}(X\Vert Y)\right\}.
\label{eq:k_ore}
\end{equation}
When $A=\widetilde B$ identically, \eqref{eq:kms_ore} reduces to
$A,C\succeq0$, and conserved directions are eliminated beforehand by a
Schur complement. Having specified the five cone classes, we next
examine which reformulations of the constraints preserve the bounds
exactly and which introduce convex relaxations.

\subsection{Structural Reductions and Convex Relaxations}
\label{sec:truncations_relaxations}

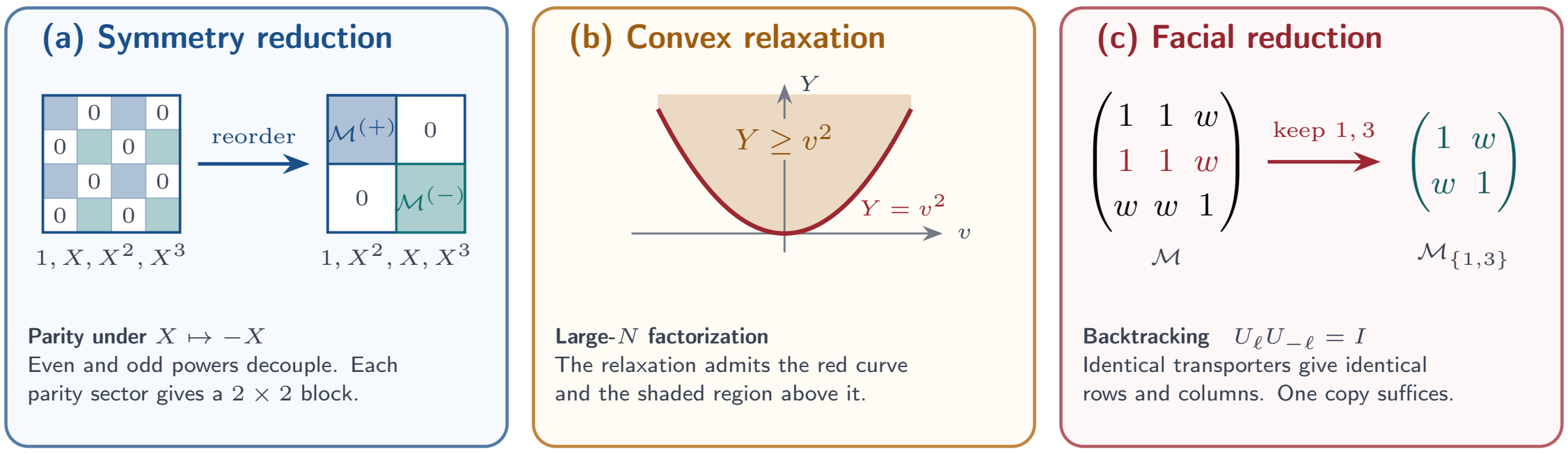
\begin{figure}[t]
\centering
\resizebox{0.98\textwidth}{!}{%
\begin{tikzpicture}[
  >=Stealth, font=\sffamily\scriptsize,
  panel/.style={rounded corners=6pt,line width=.85pt},
  heading/.style={font=\sffamily\bfseries\footnotesize,anchor=west},
  detail/.style={align=left,text width=4.35cm,font=\sffamily\tiny,text=sdpxSlate},
  note/.style={font=\tiny,text=sdpxSlate},
  arrow/.style={->,line width=.95pt}
]
\begin{scope}
  \filldraw[panel,draw=sdpxBlue!75,fill=sdpxBlueBg!45]
      (-.20,-1.78) rectangle (4.55,2.38);
  \node[heading,text=sdpxBlue] at (0,2.08) {(a) Symmetry reduction};
  \begin{scope}[shift={(.15,.25)},x=.325cm,y=.325cm]
    \fill[white] (0,0) rectangle (4,4);
    \foreach \i in {0,2} {
      \foreach \j in {0,2} {
        \fill[sdpxBlue!35] (\i,3-\j) rectangle ++(1,1);
        \fill[sdpxTeal!35] (\i+1,2-\j) rectangle ++(1,1);
        \node[note] at (\i+1.5,3.5-\j) {$0$};
        \node[note] at (\i+.5,2.5-\j) {$0$};
      }
    }
    \foreach \k in {1,2,3} {
      \draw[sdpxBlue!45,line width=.35pt] (\k,0)--(\k,4) (0,\k)--(4,\k);
    }
    \draw[sdpxBlue,line width=.7pt] (0,0) rectangle (4,4);
  \end{scope}
  \node[note] at (.80,.02) {$1,X,X^2,X^3$};
  \draw[arrow,sdpxBlue] (1.62,.90)--(2.68,.90);
  \node[note,above,text=sdpxBlue!90!black] at (2.15,.96) {reorder};
  \filldraw[fill=white,draw=sdpxBlue,line width=.7pt] (2.85,.25) rectangle (4.15,1.55);
  \filldraw[fill=sdpxBlue!35,draw=sdpxBlue,line width=.65pt] (2.85,.90) rectangle (3.50,1.55);
  \filldraw[fill=sdpxTeal!35,draw=sdpxTeal,line width=.65pt] (3.50,.25) rectangle (4.15,.90);
  \node[note,text=sdpxBlue!95!black] at (3.175,1.225) {$\cM^{(+)}$};
  \node[note,text=sdpxTeal!95!black] at (3.825,.575) {$\cM^{(-)}$};
  \node[note] at (3.825,1.225) {$0$};
  \node[note] at (3.175,.575) {$0$};
  \node[note] at (3.50,.02) {$1,X^2,X,X^3$};
  \node[detail] at (2.18,-1.02) {%
    \textbf{Parity under $X\mapsto-X$}\\
    Even and odd powers decouple. Each\\
    parity sector gives a $2\times2$ block.};
\end{scope}
\begin{scope}[shift={(5,0)}]
  \filldraw[panel,draw=sdpxAmber!80,fill=sdpxAmberBg!45]
      (-.20,-1.78) rectangle (4.55,2.38);
  \node[heading,text=sdpxAmber!90!black] at (0,2.08) {(b) Convex relaxation};
  \begin{scope}[shift={(2.18,.24)}]
    \fill[sdpxAmber!25] plot[smooth,domain=-1.20:1.20,samples=41]
      (\x,{.82*\x*\x}) -- (1.20,1.32) -- (-1.20,1.32) -- cycle;
    \draw[->,line width=.55pt,sdpxSlate!70] (-1.45,0)--(1.50,0) node[right,note] {$v$};
    \draw[->,line width=.55pt,sdpxSlate!70] (0,-.18)--(0,1.42) node[right,note] {$Y$};
    \draw[line width=1.2pt,sdpxCrimson] plot[smooth,domain=-1.20:1.20,samples=41]
      (\x,{.82*\x*\x});
    \node[font=\scriptsize,text=sdpxAmber!80!black,fill=sdpxAmber!25,inner sep=1.5pt]
      at (0,.89) {$Y\geq v^2$};
    \node[note,text=sdpxCrimson] at (1.13,.27) {$Y=v^2$};
  \end{scope}
  \node[detail] at (2.18,-1.02) {%
    \textbf{Large-$N$ factorization}\\
    The relaxation admits the red curve\\
    and the shaded region above it.};
\end{scope}
\begin{scope}[shift={(10,0)}]
  \filldraw[panel,draw=sdpxCrimson!75,fill=sdpxCrimsonBg!45]
      (-.20,-1.78) rectangle (4.55,2.38);
  \node[heading,text=sdpxCrimson!95!black] at (0,2.08) {(c) Facial reduction};
  \node[font=\footnotesize,inner sep=0pt] at (.80,.92) {%
    \setlength{\arraycolsep}{2pt}%
    $\begin{pmatrix}
       1&1&w\\
       \color{sdpxCrimson}1&\color{sdpxCrimson}1&\color{sdpxCrimson}w\\
       w&w&1
     \end{pmatrix}$};
  \draw[arrow,sdpxCrimson] (1.76,.92)--(2.83,.92);
  \node[note,above,text=sdpxCrimson] at (2.295,.98) {keep $1,3$};
  \node[font=\footnotesize,inner sep=0pt,text=sdpxTeal!80!black] at (3.62,.92) {%
    \setlength{\arraycolsep}{2pt}%
    $\begin{pmatrix}1&w\\ w&1\end{pmatrix}$};
  \node[note] at (.80,.02) {$\cM$};
  \node[note] at (3.62,.02) {$\cM_{\{1,3\}}$};
  \node[detail] at (2.18,-1.02) {%
    \textbf{Backtracking}\quad $U_\ell U_{-\ell}=I$\\
    Identical transporters give identical\\
    rows and columns. One copy suffices.};
\end{scope}
\end{tikzpicture}%
}
\caption{Three reformulations at a fixed cutoff. (a) Reordering the
operators makes the two parity blocks explicit. (b) Replacing
$Y=v^2$ by $Y\geq v^2$ can widen the energy bounds.
(c) The first two paths have the same transporter, so
$\cM_{13}=\cM_{23}=w$. Keeping
indices $1$ and $3$ preserves the condition $|w|\leq1$.
The transformations in (a) and (c) preserve the bounds exactly.}
\label{fig:sdp_reductions}
\end{figure}

Before solving a truncated problem, one typically simplifies its conic
blocks. As illustrated in Figure~\ref{fig:sdp_reductions}, symmetry
block-diagonalization and facial reduction shrink matrix dimensions
while preserving the feasible set and physical bounds \emph{exactly},
whereas convex relaxation replaces nonconvex physical constraints by
their convex hull and can widen the allowed interval.

\paragraph{Symmetry reduction.}
In a state invariant under $X\mapsto-X$, all odd moments vanish, so
reordering the basis as $(1,X^2,X,X^3)$ splits the $4\times4$ Gram
matrix into two $2\times2$ parity blocks
(Figure~\ref{fig:sdp_reductions}(a)). More generally, when the
retained operators carry a unitary representation of a compact symmetry
group $G$ leaving the state invariant, the moment matrix $\cM$ commutes
with $G$. By Schur's lemma, a unitary basis change $U$
yields~\cite{Lin:2025srf,Kazakov:2024ald}
\begin{equation}
U^\dagger\cM U=\bigoplus_\alpha I_{d_\alpha}\otimes\cM_\alpha,
\qquad
\cM\succeq0\quad\Longleftrightarrow\quad
\cM_\alpha\succeq0\quad\text{for all }\alpha .
\label{eq:symmetry_blocks}
\end{equation}
An irreducible representation of dimension $d_\alpha$ with multiplicity
$m_\alpha$ thus reduces $d_\alpha$ identical copies to a single PSD
block of order $m_\alpha$, lowering dense matrix-operation costs to
$O(\sum_\alpha m_\alpha^3)$. In Section~\ref{sec:bench_osc} we
decompose two-matrix operators by $\mathrm{SU}(N)$ representation,
$O(2)$ spin and discrete parities, while in
Section~\ref{sec:bench_lym} we decompose lattice paths by
endpoint-fixing subgroups of the cubic group $B_3$.

\paragraph{Convex relaxation.}
Nonlinear identities among expectation values can make the physical
feasible set nonconvex. In a single phase of the planar two-matrix
model, large-$N$ factorization equates double-trace expectations
$Y_{ij}=\langle T_i T_j\rangle$ of real normalized traces $T_i$ to
products of single-trace expectations $v_i=\langle T_i\rangle$, giving
the rank-one surface $Y=vv^\top$ (the red parabola in
Figure~\ref{fig:sdp_reductions}(b)). Treating $Y$ as independent
variables and dropping the rank-one constraint relaxes $Y=vv^\top$ to
the positive semidefinite Schur-complement
condition~\cite{Lin:2025srf,Lasserre:2001}
\begin{equation}
\begin{pmatrix}1&v^\top\\ v&Y\end{pmatrix}\succeq0
\quad\Longleftrightarrow\quad Y-vv^\top\succeq0 ,
\label{eq:trace_lift}
\end{equation}
which enforces nonnegative variance (the shaded region in
Figure~\ref{fig:sdp_reductions}(b)). Because every factorized state
remains feasible, optimizing over~\eqref{eq:trace_lift} still yields
rigorous outer bounds on $\langle H\rangle/N^2$, though the relaxed
interval can retain nonzero width even at zero duality gap. A second
convex relaxation occurs in the $S$-matrix bootstrap for a
$\mathbb Z_2$-odd unit-mass scalar: below the four-particle threshold
($4<s<16$), exact elastic unitarity $|S_\ell(s)|=1$ restricts each
partial wave to the boundary circle, which
Section~\ref{sec:bench_socp} relaxes to its convex hull, the closed
disc $|S_\ell(s)|\leq1$
in~\eqref{eq:unitarity_disc}~\cite{Paulos:2017fhb,EliasMiro:2026phases}.

\paragraph{Facial reduction.}
Redundant operators force a PSD block onto the boundary of its cone. On
the lattice, inserting a backtracked link $U_\ell U_{-\ell}=I$ leaves a
parallel transporter unchanged, producing identical rows and columns
in~\eqref{eq:wilson_gram}; in Figure~\ref{fig:sdp_reductions}(c),
$e_1-e_2$ is a null vector for all $w$, so the $3\times3$ matrix is
never strictly positive definite even though its positivity reduces to
the $2\times2$ principal submatrix on $\{1,3\}$. More generally, for an
affine symmetric block $\cM(x)=M_0+\sum_{i=1}^n x_i M_i$ with
nontrivial common nullspace $\mathcal N=\bigcap_{i=0}^n\ker M_i$, every
feasible matrix lies on a proper face of
$\bS_+^r$~\cite{Borwein:1981facial}, violating strict interiority.
Projecting onto an orthonormal basis $Q$ of $\mathcal N^\perp$ sets
$\widetilde{\cM}(x)=Q^\top\cM(x)Q$ and gives
\begin{equation}
\cM(x)=Q\widetilde{\cM}(x)Q^\top,\qquad
\cM(x)\succeq0\quad\Longleftrightarrow\quad
\widetilde{\cM}(x)\succeq0 .
\label{eq:facial_projection}
\end{equation}
In practice, our matrix and lattice generators eliminate common null
directions over the rationals by restricting each block to an
equivalent principal submatrix (note that Slater's condition in
Section~\ref{sec:conic_duality} still requires a single $x$ placing all
reduced slacks simultaneously in their relative interiors). Even after
these reductions, the surviving conic blocks remain coupled through
shared optimization variables and vary widely in dimension, rank and
conditioning---motivating the interior-point architecture of
Section~\ref{sec:algorithms}.

\section{Core Algorithms and High-Precision Architecture of \sdpx}
\label{sec:algorithms}

\sdpx~\cite{sdpx_rs} solves the conic
program~\eqref{eq:conic_primal}--\eqref{eq:conic_dual} with a
homogeneous primal--dual interior-point method derived from
\clarabel~\cite{Goulart:2024clarabel}, implemented generically as
\texttt{Solver<T>} in either double precision (\texttt{T = f64}) or
multiprecision \texttt{MPFR} arithmetic (\texttt{T = MpFloat<N>} at
$p=64N$ bits). Section~\ref{sec:ipm_kkt} presents the homogeneous
predictor--corrector interior-point method and traces one complete
iteration cycle, Section~\ref{sec:schur_reductions} describes
cone-preserving preconditioning and structured Schur-complement
assembly, Section~\ref{sec:arith_rns} details high-precision linear
algebra, mixed-precision linear solvers and parallelism,
Section~\ref{sec:verification} covers original-coordinate verification
and feasibility certificates, and Section~\ref{sec:warm_starts}
describes warm starts across parameter scans.

\subsection{Homogeneous Interior-Point Method}
\label{sec:ipm_kkt}

\paragraph{Homogeneous embedding and central path.}
In bootstrap feasibility scans, the primal problem~\eqref{eq:conic_primal}
is often infeasible, so no point satisfies the KKT
conditions~\eqref{eq:kkt_conds} and an unhomogenized primal--dual
iteration can diverge. To treat optimal solutions and infeasibility
certificates within a single always-solvable system, \sdpx{} rescales
the constant data $(q,b)$ by $\tau\geq0$ and introduces a complementary
scalar $\kappa\geq0$ alongside
$(x,s,z)\in\R^n\times\cK\times\cK^*$~\cite{Ye:1994hsd,Goulart:2024clarabel}.
At $y=(x,s,z,\tau,\kappa)$, the linear homogeneous residuals are
\begin{equation}
\begin{aligned}
r_d &\equiv -(A^\top z+q\tau),\\
r_p &\equiv Ax+s-b\tau,\\
r_g &\equiv q^\top x+b^\top z+\kappa.
\end{aligned}
\label{eq:hsd_system}
\end{equation}
Whenever $\tau>0$, the rescaled quantities $-r_d/\tau$, $r_p/\tau$ and
$(r_g-\kappa)/\tau$ recover the dual residual, primal residual and
objective gap at $(x,s,z)/\tau$, while all problem data cancel in the
inner-product identity
\begin{equation}
x^\top r_d+z^\top r_p+\tau r_g = s^\top z+\tau\kappa.
\label{eq:hsd_complementarity}
\end{equation}
Because $s^\top z\geq0$ and $\tau\kappa\geq0$, any nontrivial point with
$(r_d,r_p,r_g)=0$ forces both $s^\top z=0$ and $\tau\kappa=0$. This
leaves two mutually exclusive outcomes: either $\tau>0$ and $\kappa=0$,
in which case $(x,s,z)/\tau$ satisfies the KKT optimality
conditions~\eqref{eq:kkt_conds}, or $\tau=0$ and $\kappa>0$, reducing~\eqref{eq:hsd_system} to
\begin{equation}
Ax+s=0,\qquad A^\top z=0,\qquad q^\top x+b^\top z=-\kappa<0,
\label{eq:hsd_rays}
\end{equation}
where $z/\kappa\in\cK^*$ certifies primal infeasibility when
$b^\top z<0$ (an exclusion functional for $q=0$) and $(x,s)/\kappa$
certifies dual infeasibility when $q^\top x<0$.

Because the cone boundary $\partial\cK$ is non-smooth and its active
face at optimality is unknown \emph{a priori}, Newton's method cannot
be applied directly to $s^\top z=0$. Instead, interior-point methods
keep $y$ strictly interior ($\tau,\kappa>0$ and
$(s,z)\in\operatorname{int}(\cK\times\cK^*)$) by endowing each
inequality cone $\cK_j$ with a smooth, strictly convex,
$\nu_j$-logarithmically homogeneous barrier $f_j(s_j)$ (such as
$-\log\det S_j$ on $\bS_+^r$) satisfying $-s_j^\top\nabla f_j(s_j)=\nu_j$,
and replacing complementarity by the smooth centering conditions
\[
\begin{aligned}
z_j+\mu\nabla f_j(s_j) &= 0 \quad (\nu_j>0),
\qquad s_j = 0 \quad (\nu_j=0),\\
\tau\kappa &= \mu.
\end{aligned}
\]
By~\eqref{eq:hsd_complementarity}, the residuals $(r_d,r_p,r_g)$ cannot
all vanish while $\tau,\kappa>0$, so the solver reduces them in tandem
with the average complementarity
\begin{equation}
\mu=\frac{s^\top z+\tau\kappa}{\nu+1},
\qquad
\nu=\sum_{j=1}^{N_{\rm c}}\nu_j,
\label{eq:ipm_mu}
\end{equation}
where each centered block contributes
$s_j^\top z_j=-\mu s_j^\top\nabla f_j(s_j)=\nu_j\mu$. In the solver's
normalization, $\nu_j$ equals $0$ for equalities, $d$ for $\R_+^d$, $1$
for $\mathcal Q_d$,\footnote{Following \clarabel~\cite{Goulart:2024clarabel},
\sdpx{} assigns $\nu_j=1$ to $\mathcal Q_d$, matching its unit element
$e=(1,\bm 0)^\top$ with $e^\top e=1$ and the scaled barrier
$-\tfrac12\log(t^2-\|\bm u\|_2^2)$ (half the canonical rank-$2$
self-concordant barrier).} $r$ for $\bS_+^r$ and $3r$ for
$\cK_{\mathrm{ORE}}(r)$.

\paragraph{Linearized Newton system and Schur condensation.}
Linearizing the homogeneous residual and barrier-centrality equations
around an interior iterate $y$ produces a unified linear system for the
increment $\Delta y=(\Delta x,\Delta s,\Delta z,\Delta\tau,\Delta\kappa)$,
\begin{equation}
\begin{aligned}
A^\top\Delta z+q\,\Delta\tau &= \eta r_d,\\
A\Delta x+\Delta s-b\,\Delta\tau &= -\eta r_p,\\
q^\top\Delta x+b^\top\Delta z+\Delta\kappa &= -\eta r_g,\\
\kappa\,\Delta\tau+\tau\,\Delta\kappa &= r_\kappa,\\
\Delta s+H\Delta z &= -c,
\end{aligned}
\label{eq:cone_scaling}
\end{equation}
parametrized by the stage right-hand side $(\eta,r_\kappa,c)$. Since
$r=(r_d,r_p,r_g)$ is linear in $y$, the first three equations ensure
$r(y+\alpha\Delta y)=(1-\alpha\eta)\,r(y)$ in exact arithmetic for any
step length $\alpha$.

In the fifth equation, $H=\diag(H_1,\ldots,H_{N_{\rm c}})$ is a symmetric
block-diagonal scaling matrix that depends only on the current $(s,z)$.
Differentiating $z_j+\mu\nabla f_j(s_j)=0$ directly gives
$\mu\nabla^2 f_j(s_j)\Delta s_j+\Delta z_j$ on the left-hand side, so
multiplying by the inverse Hessian $H_j=(\mu\nabla^2 f_j(s_j))^{-1}\succ0$
yields $\Delta s_j+H_j\Delta z_j=-c_j$. \sdpx{} uses this primal-barrier
scaling on nonsymmetric ORE blocks; on symmetric cones ($\R_+^d$,
$\mathcal Q_d$ and $\bS_+^r$), it replaces $H_j$ by the primal--dual
symmetric Nesterov--Todd scaling~\cite{NesterovTodd:1998} $H_j\succ0$
satisfying $H_jz_j=s_j$ even off the central
path (reducing to $\diag(s_j/z_j)$ on $\R_+^d$). Equality blocks
($\nu_j=0$) fix $H_j=0$ and $c_j=0$, enforcing $\Delta s_j=0$.

Eliminating $\Delta s=-c-H\Delta z$ from the second row
of~\eqref{eq:cone_scaling} reduces the $(x,s,z)$ equations to the
$(n+m)\times(n+m)$ symmetric quasi-definite augmented KKT system
\begin{equation}
\underbrace{\begin{pmatrix}
0 & A^\top\\ A & -H
\end{pmatrix}}_{K}
\begin{pmatrix}\Delta x\\ \Delta z\end{pmatrix}
=
\begin{pmatrix}r_x\\ r_z\end{pmatrix}
+\Delta\tau\begin{pmatrix}-q\\ b\end{pmatrix},
\qquad
\begin{aligned}
r_x&=\eta r_d,\\
r_z&=c-\eta r_p.
\end{aligned}
\label{eq:kkt_augmented}
\end{equation}
Because $K$ does not depend on $(\Delta\tau,\Delta\kappa)$, solving the
two right-hand sides $Kv_1=(r_x,r_z)$ and $Kv_2=(-q,b)$ with
$v_i=(v_{ix},v_{iz})$ expresses $(\Delta x,\Delta z)=v_1+\Delta\tau\,v_2$.
Substituting this relation into the third and fourth rows
of~\eqref{eq:cone_scaling} determines $(\Delta\tau,\Delta\kappa)$ in
closed form:
\begin{equation}
\Delta\tau
=\frac{\eta r_g+r_\kappa/\tau+q^\top v_{1x}+b^\top v_{1z}}
      {\kappa/\tau+v_{2z}^\top Hv_{2z}},
\qquad
\Delta\kappa=\frac{r_\kappa-\kappa\,\Delta\tau}{\tau}.
\label{eq:ipm_corrector}
\end{equation}
Here $Kv_2=(-q,b)$ implies
$-q^\top v_{2x}-b^\top v_{2z}=v_{2z}^\top Hv_{2z}\geq0$, so the
denominator in~\eqref{eq:ipm_corrector} is strictly positive throughout
the cone interior. Once $\Delta\tau$ is evaluated, one immediately
recovers $(\Delta x,\Delta z)=v_1+\Delta\tau\,v_2$ and
$\Delta s=-c-H\Delta z$.

In typical bootstrap discretizations $m\gg n$, so factoring the full
$(n+m)\times(n+m)$ matrix $K$ directly would be costly. Partitioning the
cone blocks of a general solve $K\binom{u}{w}=\binom{g}{h}$ into an
eliminated set $\mathcal E$ (where $H_j\succ0$ is inverted blockwise via
$w_j=H_j^{-1}(A_j u-h_j)$) and a retained set $\mathcal R$ (all
surviving equalities, where $H_j=0$, plus any blocks kept to limit
fill-in), substitution into the top block row defines
\begin{equation}
\begin{aligned}
S &= \sum_{j\in\mathcal E}S_j, \qquad S_j \equiv A_j^\top H_j^{-1}A_j,\\
\widetilde g &= g+\sum_{j\in\mathcal E}A_j^\top H_j^{-1}h_j,
\end{aligned}
\label{eq:schur_blocks}
\end{equation}
and condenses~\eqref{eq:kkt_augmented} to the smaller system
\begin{equation}
\begin{pmatrix}
S & A_{\mathcal R}^\top\\
A_{\mathcal R} & -H_{\mathcal R}
\end{pmatrix}
\begin{pmatrix}u\\w_{\mathcal R}\end{pmatrix}
=
\begin{pmatrix}\widetilde g\\h_{\mathcal R}\end{pmatrix}.
\label{eq:schur_system}
\end{equation}
When $\mathcal R=\emptyset$, each linear solve reduces to the
$n\times n$ positive-definite system $Su=\widetilde g$; when only $d$
equalities remain in $\mathcal R$ ($H_{\mathcal R}=0$),
\eqref{eq:schur_system} maintains fixed order $n+d$ regardless of the
number of inequalities, since each scalar inequality
$a_i^\top x\leq b_i$ simply adds $(z_i/s_i)\,a_ia_i^\top$ to $S$.

\paragraph{Predictor--corrector directions and iterate update.}
Rather than solving the barrier equations at fixed $\mu$ before reducing
$\mu$, Mehrotra's method~\cite{Mehrotra:1992} solves~\eqref{eq:cone_scaling}
twice at the same iterate $y$, keeping $H$---and hence $K$, $S$ and
$v_2$---fixed across both stages. First, the \emph{affine predictor}
probes how far the iterate can move directly toward an unperturbed KKT
point ($\mu=0$) by setting
\[
\eta=1,\qquad r_\kappa=-\tau\kappa,\qquad c=s
\]
(with $s_j=0$ on equality blocks) to obtain $\Delta y_{\rm aff}$.
Instead of stepping along this uncentered direction, the solver measures
the largest cone-feasible step length $\alpha_{\rm aff}\in[0,1]$ from
$y$ and sets the centering parameter
\[
\sigma=(1-\alpha_{\rm aff})^3,
\]
so boundary-blocked directions ($\alpha_{\rm aff}\ll1$) enforce strong
centering ($\sigma\approx1$), whereas unobstructed directions
($\alpha_{\rm aff}\approx1$) favor rapid reduction of the residuals and
duality gap ($\sigma\ll1$).

\begin{figure}[t]
\centering
\resizebox{\textwidth}{!}{%
\begin{tikzpicture}[
  x=1mm,y=1mm,>=Stealth,line cap=round,line join=round,
  every node/.style={inner sep=0pt,outer sep=0pt,text=sdpxSlate},
  box/.style={rounded corners=2.2mm,line width=.75pt},
  head/.style={font=\sffamily\bfseries\fontsize{8.7}{10}\selectfont},
  txt/.style={font=\sffamily\fontsize{7.6}{9.1}\selectfont},
  tag/.style={font=\sffamily\bfseries\fontsize{7.5}{8.8}\selectfont},
  flow/.style={line width=.85pt,draw=sdpxSlate!85,-{Stealth[length=2.1mm,width=1.5mm]}},
  mpflow/.style={line width=.85pt,draw=sdpxAmber!90!black,-{Stealth[length=2.0mm,width=1.45mm]}}
]
\path[use as bounding box] (0,0) rectangle (156,92);

\filldraw[box,draw=sdpxSlate!70,fill=sdpxSlateBg] (11,78.5) rectangle (95,90.5);
\node[head,text=black!88] at (53,86.7) {Precondition \& Initialize};
\node[txt] at (53,82.0) {Boost \& Ruiz scaling (\S\ref{sec:schur_reductions}); interior $y^{(0)}$ (cold / warm, \S\ref{sec:warm_starts})};

\filldraw[rounded corners=1.8mm,line width=.5pt,draw=sdpxSlate!35,fill=white] (101,78.5) rectangle (155,90.5);
\filldraw[rounded corners=.6mm,draw=sdpxBlue!80,fill=sdpxBlueBg] (103.8,85.4) rectangle (107.4,88.0);
\node[txt,anchor=west] at (109.2,86.7) {Precision-$p$ state \& \texttt{RNS-BLAS}};
\filldraw[rounded corners=.6mm,draw=sdpxAmber!90!black,fill=sdpxAmberBg] (103.8,80.6) rectangle (107.4,83.2);
\node[txt,anchor=west,text=sdpxAmber!85!black] at (109.2,81.9) {\texttt{f64} factor + $p$-bit refinement};

\draw[flow] (53,78.5) -- (53,72.3);

\filldraw[box,draw=sdpxBlue!80,fill=sdpxBlueBg!65] (11,56.3) rectangle (95,72.3);
\node[head,text=sdpxBlue!95!black] at (53,68.4) {Evaluate Residuals \& Centrality};
\node[txt] at (53,63.9) {Compute residuals $(r_d,r_p,r_g)$ and centrality $\mu$ at $y$};
\node[txt] at (53,59.5) {Optimal ($\kappa/\tau\leq 1$) or infeasibility ray ($\kappa/\tau\gg 1$)?};

\draw[flow,draw=sdpxTeal!90!black] (95,64.3) -- (105.5,64.3);
\node[tag,text=sdpxTeal!90!black] at (100.2,66.8) {Yes};

\filldraw[box,draw=sdpxTeal!80,fill=sdpxTealBg!70] (105.5,56.3) rectangle (155,72.3);
\node[head,text=sdpxTeal!90!black] at (130.25,68.4) {Unscale \& Verify (\S\ref{sec:verification})};
\node[txt] at (130.25,63.9) {Recover $(x,s,z)/\tau$ or ray $/\kappa$};
\node[txt] at (130.25,59.5) {Audit original-data residuals};

\draw[flow] (43.5,56.3) -- (43.5,49.8);
\node[tag] at (47.5,53.1) {No};

\filldraw[box,draw=sdpxBlue!80,fill=sdpxBlueBg!55] (11,31.8) rectangle (76,49.8);
\node[head,text=sdpxBlue!95!black] at (43.5,45.8) {Cone Scaling \& Schur Assembly};
\node[txt] at (43.5,40.9) {Update $H(s,z)$; assemble $K$ or $S=\sum_{j\in\mathcal E}S_j$};
\node[txt] at (43.5,36.1) {Cone kernels (\S\ref{sec:schur_reductions}) \& $p$-bit \texttt{RNS-BLAS} (\S\ref{sec:arith_rns})};

\draw[flow] (76,40.8) -- (83.5,40.8);

\filldraw[box,line width=1.0pt,draw=sdpxAmber!90!black,fill=sdpxAmberBg!85] (83.5,31.8) rectangle (155,49.8);
\node[head,text=sdpxAmber!85!black] at (119.25,45.8) {Single Factorization (Mixed Precision)};
\node[txt] at (119.25,40.9) {Factor scaled \texttt{f64} copy $\mathcal P\approx J^{-1}$ \emph{once} per step};
\node[txt] at (119.25,36.1) {(fallback: direct $p$-bit \texttt{MPFR} factorization, \S\ref{sec:arith_rns})};

\draw[line width=.85pt,draw=sdpxAmber!90!black] (119.25,31.8) -- (119.25,26.3) -- (36,26.3);
\draw[mpflow] (36,26.3) -- (36,22.2);
\draw[mpflow] (96.25,26.3) -- (96.25,22.2);
\node[tag,text=sdpxAmber!85!black] at (77.5,28.6) {shared \texttt{f64} solve $\mathcal P$ + $p$-bit iterative refinement};

\filldraw[box,draw=sdpxPurple!75,fill=sdpxPurpleBg!65] (11,5.2) rectangle (61,22.2);
\node[head,text=sdpxPurple!95!black] at (36,18.3) {Affine Predictor};
\node[txt] at (36,13.7) {$\eta=1,\; c=s,\; r_\kappa=-\tau\kappa$};
\node[txt] at (36,9.1) {Solve $(v_2,v_1^{\rm aff}) \to$ probe $\alpha_{\rm aff}$};

\draw[flow,draw=sdpxPurple!85!black] (61,13.7) -- (72,13.7);
\node[txt,text=sdpxPurple!95!black] at (66.5,16.6) {$\sigma$};

\filldraw[box,draw=sdpxPurple!75,fill=sdpxPurpleBg!65] (72,5.2) rectangle (120.5,22.2);
\node[head,text=sdpxPurple!95!black] at (96.25,18.3) {Combined Corrector};
\node[txt] at (96.25,13.7) {Reuse $v_2$; $\eta=1-\sigma$, target $\sigma\mu$};
\node[txt] at (96.25,9.1) {Curvature RHS $\to$ solve $v_1 \to \Delta y$};

\draw[flow] (120.5,13.7) -- (127.5,13.7);

\filldraw[box,draw=sdpxTeal!80,fill=sdpxTealBg!70] (127.5,5.2) rectangle (155,22.2);
\node[head,text=sdpxTeal!90!black] at (141.25,18.3) {Line Search};
\node[txt] at (141.25,13.7) {Cone-interior $\alpha$};
\node[txt] at (141.25,9.1) {$y\leftarrow y+\alpha\Delta y$};

\draw[flow] (141.25,5.2) -- (141.25,1.4) -- (4.2,1.4) -- (4.2,64.3) -- (11,64.3);
\node[txt] at (73,3.0) {next iteration};
\end{tikzpicture}%
}
\caption{Flowchart of a complete \sdpx{} interior-point solve. At each
non-terminal iteration, the cone scaling $H$ and Schur complement $S$ are
assembled at the working precision $p$, while the chosen Newton matrix $J$
(either $K$ in~\eqref{eq:kkt_augmented} or the condensed matrix
in~\eqref{eq:schur_system}) is factored once.
In multiprecision mode ($p\geq 128$), mixed precision acts at this linear
solve stage (amber): a diagonally scaled \texttt{f64} factorization
$\mathcal P\approx J^{-1}$ is built once per iteration and drives
certified precision-$p$ iterative refinement across both the predictor
and corrector right-hand sides, falling back to a direct precision-$p$
\texttt{MPFR} factorization only when conditioning requires it.}
\label{fig:kkt_pipeline}
\end{figure}
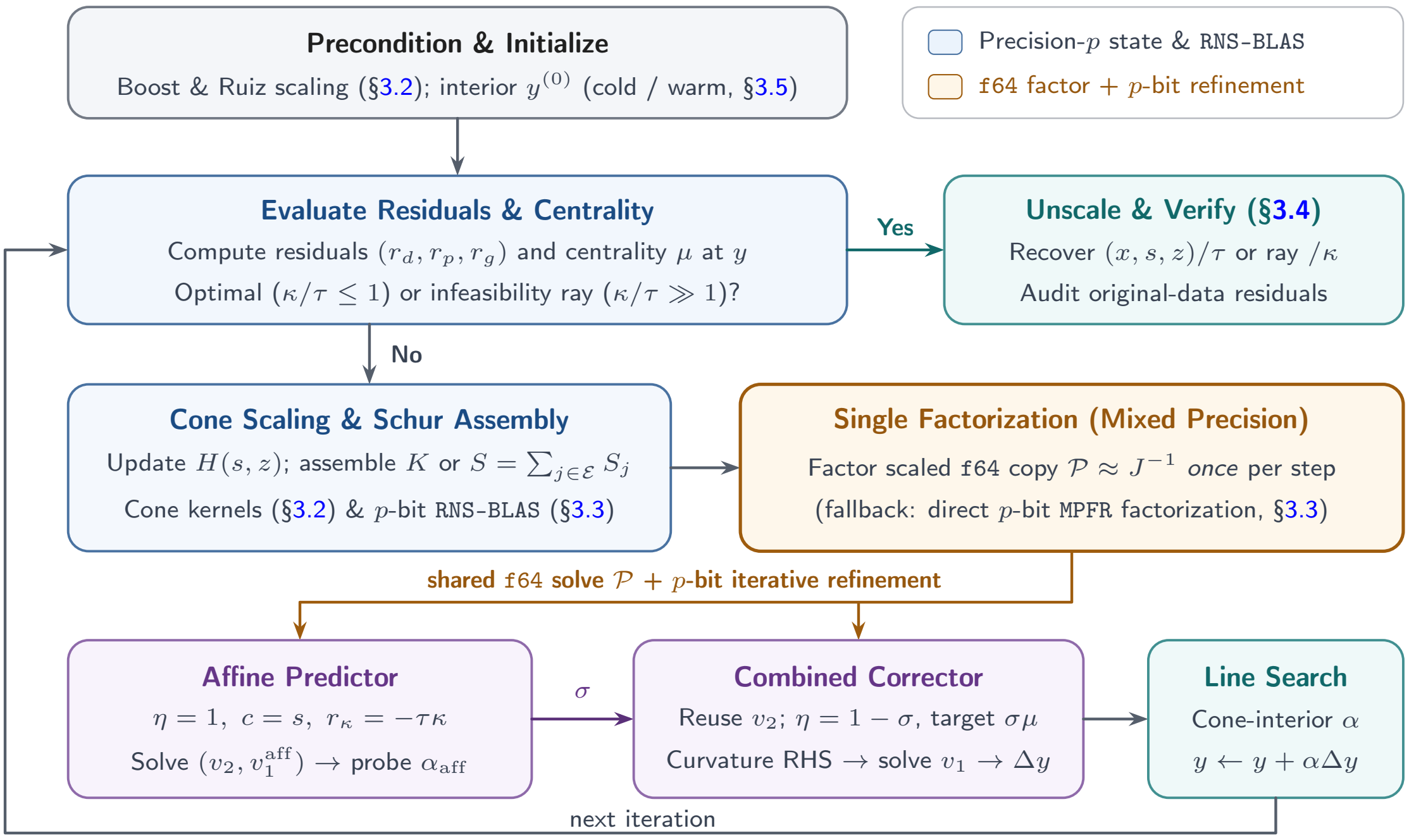

Next, the \emph{combined corrector} targets
the centered barrier level $\sigma\mu$ while incorporating second-order
cross-terms from $\Delta y_{\rm aff}$ to compensate for central-path
curvature:
\[
\eta=1-\sigma,\qquad
r_\kappa=\sigma\mu-\tau\kappa-\Delta\tau_{\rm aff}\Delta\kappa_{\rm aff},
\]
together with the corresponding centered and curvature cone terms in
$c$---for instance,
$c_i=(s_iz_i-\sigma\mu+\Delta s_{i,\rm aff}\Delta z_{i,\rm aff})/z_i$
on $\R_+^d$, and its Jordan-algebra or higher-order barrier counterparts
on $\mathcal Q_d$, $\bS_+^r$ and $\cK_{\mathrm{ORE}}(r)$. Along the
resulting combined direction $\Delta y$, a damped cone-interior line
search selects the largest step $\alpha\in(0,1]$ preserving
$(s+\alpha\Delta s,z+\alpha\Delta z)\in\operatorname{int}(\cK\times\cK^*)$
and $\tau+\alpha\Delta\tau,\kappa+\alpha\Delta\kappa>0$ (with barrier
backtracking on nonsymmetric ORE blocks), and advances the iterate via
$y\leftarrow y+\alpha\Delta y$.

\paragraph{A complete iteration.}
Figure~\ref{fig:kkt_pipeline} summarizes the resulting solve cycle.
Starting from a preconditioned interior point $y^{(0)}$ (initialized
from a shifted identity-scaled KKT solve, cone unit elements, or a
warm-start checkpoint; Section~\ref{sec:warm_starts}), each iteration
tests $(r_d,r_p,r_g)$ and $\mu$ for optimality ($\kappa/\tau\leq1$) or
an infeasibility ray~\eqref{eq:hsd_rays} ($\kappa/\tau\gg1$). Otherwise,
\sdpx{} evaluates $H$ and assembles $K$ or the Schur complement $S$ at
the working precision $p$, and prepares the linear solver \emph{once} for
the iteration. In multiprecision mode ($p\geq128$), mixed precision acts
at this linear-solve stage (Section~\ref{sec:arith_rns}): \sdpx{}
factors a diagonally scaled \texttt{f64} copy once per step and uses it
to drive certified precision-$p$ iterative refinement (or GMRES) across
both the predictor solve for $(v_2,v_1^{\rm aff})$ and the corrector
solve for $v_1$ (reusing $v_2$), falling back to a direct precision-$p$
\texttt{MPFR} factorization only when ill-conditioning demands it. A
cone-interior line search then updates $y\leftarrow y+\alpha\Delta y$
and starts the next iteration. Near convergence, an optional fixed-$\tau$
phase locks $\Delta\tau=\Delta\kappa=0$ and omits $v_2$; upon
termination, \sdpx{} divides $(x,s,z)$ by $\tau$ (or $\kappa$), undoes
preconditioning, and verifies all KKT residuals in the original
coordinates (Section~\ref{sec:verification}).

\subsection{Preconditioning and Structured Schur Assembly}
\label{sec:schur_reductions}

Before starting the interior-point loop, \sdpx{} equilibrates row and
column scales without distorting the underlying cones; inside each
iteration, it then exploits cone-specific structure to assemble the
Schur-complement blocks $S_j=A_j^\top H_j^{-1}A_j$
in~\eqref{eq:schur_blocks}.

\paragraph{Cone-preserving preconditioning.}
To balance steep coefficient hierarchies across rows and columns, \sdpx{}
applies a cone-preserving variant of Ruiz equilibration~\cite{Ruiz:2001}:
each pass rescales columns and separable scalar rows ($\cK_0$ and
$\R_+^d$) by the inverse square root of their infinity norms, while
assigning a single scalar factor to each Lorentz, semidefinite or ORE
block from its largest entry. Accumulating the bounded factors into
positive diagonal matrices $D$ and $E$ gives
\begin{equation}
\widehat A = EAD,\qquad \widehat b = Eb,\qquad \widehat q = Dq,
\label{eq:ruiz_scaling}
\end{equation}
preserving feasibility, complementarity and both objectives under
$x=D\widehat x$, $\widehat s=Es$ and $z=E\widehat z$ (hats omitted below
until unscaling in Section~\ref{sec:verification}).

On a unitarity disc $\mathcal Q_3$ written around threshold as
$s_j=(t_j,t_j-v_j,u_j)$ with constant $t_j>0$ (generalizing~\eqref{eq:unitarity_disc}),
a uniform block factor cannot fix an internal scale mismatch when
$v_j\ll t_j$, where $t_j-v_j$ loses precision against $t_j$. Prior to
Ruiz scaling in \texttt{MPFR} mode, \sdpx{} therefore applies an
$\mathrm{SO}(1,1)$ light-cone boost with $g_j=2^{2p_j}$
($p_j\in\mathbb Z_{\geq0}$ chosen from the row norms relative to $t_j$),
\begin{equation}
s'_j=\left(
  t_j+\frac{g_j-1}{2}\,v_j,\;
  t_j-\frac{g_j+1}{2}\,v_j,\;
  \sqrt{g_j}\,u_j
\right),
\label{eq:so11_boost}
\end{equation}
which multiplies $2t_jv_j-v_j^2-u_j^2$ by $g_j>0$, amplifying
$(v_j,u_j)$ relative to $t_j$ while preserving $\mathcal Q_3$ membership
in exact arithmetic.

\paragraph{Lorentz unitarity discs.}
Because $t_j$ in~\eqref{eq:so11_boost} enters only the constant vector
$b$ and Ruiz equilibration~\eqref{eq:ruiz_scaling} assigns a single
scalar factor to the entire $\mathcal Q_3$ block, the first two rows of
the scaled constraint block $A_j$ remain proportional both for $p_j=0$
(where the first row vanishes) and for $p_j>0$. Writing $A_j=R_j B_j$ in
terms of its bottom two rows $B_j$ and
\[
R_j^\top = \begin{pmatrix}\gamma_j & 1 & 0\\ 0 & 0 & 1\end{pmatrix},
\qquad
\gamma_j = -\frac{g_j-1}{g_j+1},
\]
reduces $S_j = B_j^\top\bigl(R_j^\top H_j^{-1}R_j\bigr)B_j$ via a
$2\times2$ Cholesky factor of $R_j^\top H_j^{-1}R_j$ to a two-row Gram
product, while the cone constraint retains all three coordinates.

\paragraph{Semidefinite blocks and sampled PMPs.}
Under isometric upper-triangle packing $\svec:\bS^r\to\R^{r(r+1)/2}$
(scaling off-diagonal entries by $\sqrt{2}$ so that
$\svec(X)^\top\svec(Y)=\Tr(XY)$), $H_j^{-1}$ acts on each symmetric
matrix column of $A_j$ by $r\times r$ matrix congruence rather than an
$O(r^4)$ dense operator. Explicit semidefinite programs
(Sections~\ref{sec:bench_osc} and~\ref{sec:bench_lym}) apply this
congruence directly to the active columns of $A_j$ to assemble
$S_j=A_j^\top H_j^{-1}A_j$.

In sampled polynomial matrix programs, matching entry $(\alpha,\beta)$ of
the SOS identity~\eqref{eq:pmp_sos} at node $\xi_k$ writes each
constraint column for $Y_a$ ($a\in\{0,1\}$) as a symmetrized rank-two
outer product of the vectors $u_i=e_\alpha\otimes v_a(\xi_k)$
($i=(\alpha,k)$), weighted by a
prefactor $w_p$ absorbing the sample scaling and $\xi_k^a$. Applying the
Nesterov--Todd congruence factor directly to $u_i\mapsto\widetilde u_i$
without expanding the zero blocks of $I_m\otimes v_a(\xi_k)$ and forming
the basis Gram matrix $G_{ih}=\widetilde u_i^\top\widetilde u_h$ once per
block yields, for pairs $p=(i,h)$ and $q=(c,d)$~\cite{Simmons-Duffin:2015qma,Landry:2019qug},
\begin{equation}
(S_j)_{pq} = \frac{w_p w_q}{2}\bigl(G_{ic}G_{hd}+G_{id}G_{hc}\bigr).
\label{eq:pmp_gram_schur}
\end{equation}

\paragraph{Operator relative entropy blocks.}
On an ORE block $s_j=(T,X,Y)\in\cK_{\mathrm{ORE}}(r)$,
\eqref{eq:cone_scaling} gives $H_j^{-1}=\mu\nabla^2 f_j(s_j)$ for the
primal barrier~\cite{Fawzi:2023fpg,He:2024qics}
\[
f_j(T,X,Y) = -\log\det\!\bigl(T-D_{\mathrm{op}}(X\Vert Y)\bigr)
             -\log\det X-\log\det Y.
\]
\sdpx{} evaluates the matrix-logarithm derivatives by divided
differences in a generalized eigenbasis of $(X,Y)$ (using a
divide-and-conquer tridiagonal eigensolver~\cite{Gu:1995dc} at larger
orders). At moderate $r$ it Cholesky-factors $\nabla^2 f_j(s_j)$ to form
$S_j=\mu A_j^\top\nabla^2 f_j(s_j)A_j$, whereas at larger $r$ an
optional matrix-free path avoids storing the $O(r^4)$ Hessian by
applying $\nabla^2 f_j(s_j)$ directly to each nonzero column of $A_j$ in
$O(r^3)$ operations.

\subsection{High-Precision Linear Algebra, Solvers, and Parallelism}
\label{sec:arith_rns}

Double precision accelerates two stages of Figure~\ref{fig:kkt_pipeline}:
evaluating high-precision matrix products via exact modular arithmetic,
and providing approximate factorizations for mixed-precision iterative
refinement.

\paragraph{Inline multiprecision storage and \texttt{RNS-BLAS} matrix products.}
At precision $p=64N$ bits, \texttt{MpFloat<N>} stores all $N$
significand words inline with the sign and exponent, avoiding per-entry
heap allocations. Direct dot products align finite products by binary
exponent and accumulate them exactly before rounding once to $p$ bits.

For dense matrix products $UV$ of inner dimension $k$, a residue number
system (RNS) executes this exact accumulation through double-precision
\texttt{BLAS}~\cite{Ozaki:2025scheme2} (as also used in
\sdpb{}~3.0~\cite{Chang:2024stress}, improving on floating-point slice
splitting~\cite{Ozaki:2012efp}). Factoring out blockwise exponents
$U=2^{e_U}\widetilde U$ and $V=2^{e_V}\widetilde V$ with integer entries
bounded in magnitude by $2^{w_U}$ and $2^{w_V}$, every entry of
$\widetilde U\widetilde V$ has magnitude below $k\,2^{w_U+w_V}$, so
unique signed reconstruction modulo pairwise coprime integers
$m_1,\ldots,m_d$ requires
\begin{equation}
M = \prod_{\nu=1}^{d} m_\nu > 2k\,2^{w_U+w_V},
\label{eq:crt_bound}
\end{equation}
with $d$ growing linearly in $p$ at fixed $k$ and exponent spread.
Splitting the inner sum into chunks whose centered-residue products stay
below $2^{53}$ keeps each modular \texttt{dgemm} exact in
\texttt{binary64}; the Chinese remainder theorem then recovers
$\widetilde U\widetilde V\in(-M/2,M/2)$, restores $2^{e_U+e_V}$ and
rounds once to $p$ bits. Sampled PMP blocks cache the static basis
residues across iterations, while small blocks or wide exponent spreads
fall back to direct dot products.

\paragraph{System selection, mixed-precision refinement, and fallback.}
From cone dimensions, sparsity and precision, \sdpx{} estimates fill-in
and operation counts to select between the augmented
system~\eqref{eq:kkt_augmented} and the condensed
system~\eqref{eq:schur_system} (using~\eqref{eq:schur_system} whenever
matrix-free ORE products are active). Positive-definite Schur
complements ($\mathcal R=\emptyset$) use dense or block-bordered
Cholesky, while indefinite or sparse retained systems use sparse
$LDL^\top$.

Denoting the chosen linear system of dimension $N_J$ for one right-hand side
by $Ju=f$, a direct \texttt{MPFR} factorization costs $O(N_J^3)$ software
operations, whereas matrix--vector products and triangular back-solves
cost only $O(N_J^2)$. Across early and intermediate interior-point
iterations, slacks and multipliers sit well inside
$\operatorname{int}(\cK\times\cK^*)$: once symmetric diagonal scaling
absorbs row and column magnitude disparities (preventing
\texttt{binary64} overflow or underflow), the effective condition number
of $J$ typically remains well below $2^{53}\approx10^{16}$---or within
the wider reach of preconditioned GMRES~\cite{CarsonHigham:2017}---with
extreme ill-conditioning appearing only in the final boundary steps as
$\mu\to0^+$.

In single-process (shared-memory threaded) mode at $p\geq128$, \sdpx{}
exploits this regime by factoring a diagonally scaled \texttt{f64} copy
of $J$ (checking pivots and its condition estimate) to define an
approximate inverse $\mathcal P$, while keeping $J$, $f$ and every
iterate $u_i$ at full working precision $p$ (whereas multi-rank MPI
solves factor $J$ directly at precision $p$). Starting from
$u_0=\mathcal P f$, each refinement pass evaluates the residual $r_i$ at
precision $p$, rescales it into the \texttt{f64} dynamic range so
$\mathcal P$ resolves the leading digits of the \emph{remaining error}
rather than of $u_i$ itself, and updates $u_i$ at precision $p$:
\[
r_i = f - J u_i,\qquad
u_{i+1} = u_i + \mathcal P r_i,
\]
switching to $\mathcal P$-preconditioned GMRES~\cite{CarsonHigham:2017}
if stationary decay stalls. Because $\mathcal P$ acts purely as a
correction operator while residuals are accumulated at precision $p$,
using \texttt{f64} factors sacrifices no final accuracy: a candidate $u$
is accepted only when the true precision-$p$ residual against the
unshifted matrix $J$ passes the componentwise backward-error certificate
\[
\|f-Ju\|_\infty \leq
\max\!\left\{t_f,\;4\varepsilon_p\bigl\|\,|J|\,|u|\,\bigr\|_\infty\right\},
\qquad
\varepsilon_p = 2^{1-p},
\]
where $t_f = t_{\rm abs}\min\{1,\|f\|_\infty\} + t_{\rm rel}\|f\|_\infty$
scales with $\|f\|_\infty$ below unity (preventing large relative errors
on small right-hand sides), and condensed solutions
of~\eqref{eq:schur_system} are verified in the full
system~\eqref{eq:kkt_augmented}. Whenever late-stage ill-conditioning
causes \texttt{f64} pivot checks or refinement to fail this certificate,
\sdpx{} falls back automatically to factoring $J$ directly at precision
$p$.

\paragraph{Intra-solve parallelism.}
Cone scalings, sampled basis Gram matrices~\eqref{eq:pmp_gram_schur},
modular \texttt{RNS-BLAS} products and dense \texttt{MPFR} Cholesky
tiles are independent at each step. Within a process, Rayon threads
distribute work across cone blocks, RNS moduli and matrix tiles; under
MPI, ranks partition sampled PMP blocks by estimated cost and gather
their Gram matrices in block order, and factor local diagonal blocks of
block-bordered Schur systems before reducing the shared border.

\subsection{Solution Verification and Feasibility Certificates}
\label{sec:verification}

\paragraph{Original-coordinate verification.}
Upon termination, \sdpx{} recovers $(x,s,z)$ by undoing the $\tau$ (or
$\kappa$) scaling, Ruiz equilibration~\eqref{eq:ruiz_scaling},
light-cone boosts~\eqref{eq:so11_boost} and presolve reductions. From
the original data $(A,b,q)$ (evaluating unscaled polynomial bases on
sampled PMP blocks), we recompute
\[
e_p = Ax+s-b,\qquad e_d = A^\top z+q,\qquad
c_p = q^\top x,\qquad c_d = -b^\top z.
\]
At an approximate iterate, nonzero feasibility residuals decouple the
objective gap from complementarity,
\begin{equation}
(c_p-c_d)-s^\top z = x^\top e_d - z^\top e_p.
\label{eq:audit_gap_identity}
\end{equation}
To accept an optimization run, our benchmark driver requires status
\texttt{Solved}, finite vectors, and bounds on both gap measures
(checked before restoring any constant objective shift):
\begin{equation}
\begin{aligned}
\max\!\left\{\frac{\|e_p\|_\infty}{1+\|b\|_\infty},\,
             \frac{\|e_d\|_\infty}{1+\|q\|_\infty}\right\}
  &\leq \epsilon_{\rm feas},\\
\max\!\left\{|c_p-c_d|,\,|s^\top z|\right\}
  &\leq \max\!\left\{\epsilon_{\rm abs},\,
           \epsilon_{\rm rel}\min(|c_p|,|c_d|)\right\}.
\end{aligned}
\label{eq:benchmark_audit}
\end{equation}

\paragraph{Dual bounds and feasibility certificates.}
By weak duality~\eqref{eq:weak_duality}, any dual-feasible $z\in\cK^*$
with $A^\top z+q=0$ furnishes a rigorous lower bound $-b^\top z$ on the
primal optimum, or an exclusion certificate when $q=0$ and $b^\top z<0$.
On sampled PMP feasibility tests, an optional early-exit check returns
\texttt{DualFeasible} prior to full optimality by absorbing the dual
equality residual into the Gram blocks, certifying positive definiteness
via Cholesky lower bounds on their smallest eigenvalues, and rechecking
$A^\top z+q$ and all dual-cone constraints with the original operator.
For rational inputs, verifying a rationalized dual point in exact
arithmetic certifies the finite program rigorously.

\subsection{Warm Starts Across Parameter Scans}
\label{sec:warm_starts}

Across sequences of related programs, \sdpx{} separates in-place data
updates from starting-point transfer. Updating $q$ in place preserves
$A$, its Ruiz equilibration~\eqref{eq:ruiz_scaling} and the KKT sparsity
pattern; on sampled PMPs with linear equalities, compatible updates to
$A$ likewise retain the equilibration factors and symbolic structure.

Because optimal iterates lie near $\partial\cK\times\partial\cK^*$ and
force short initial steps after a perturbation, a warm checkpoint
records an earlier, well-centered iterate $y=(x,s,z,\tau,\kappa)$
together with its equilibration and boost factors, mapping it to the
updated coordinates at $\tau=1$. When new inequalities
$a_i^\top x\leq b_i$ are appended without altering existing rows,
\sdpx{} draws a complementarity scale $\mu_{\rm w}>0$ from the
transferred iterate and sets
\[
s_i = \max\!\bigl\{b_i-a_i^\top x,\;\sqrt{\mu_{\rm w}}\bigr\},
\qquad
z_i = \frac{\mu_{\rm w}}{s_i},
\]
ensuring $s_i,z_i>0$ and $s_iz_i=\mu_{\rm w}$ even if $x$ violates the
new cut. Appended Lorentz or semidefinite blocks are shifted analogously
along their cone unit elements into $\operatorname{int}(\cK\times\cK^*)$
before starting a fresh numerical factorization.

\section{Numerical Benchmarks Across the Bootstrap}
\label{sec:benchmarks}

We benchmark \sdpx{} against the domain and general-purpose solvers of
Table~\ref{tab:solver_ecosystem} across six bootstrap problems spanning
all five cone families of Section~\ref{sec:positivity_cones}. After
stating our evaluation protocol in Section~\ref{sec:bench_protocol},
Sections~\ref{sec:bench_lp}--\ref{sec:bench_pmp} derive the conic
optimization form of each physical problem and examine solver accuracy,
scaling, memory footprint and warm-start performance.

\subsection{Benchmark protocol}
\label{sec:bench_protocol}

All benchmarks run on a single node of the UCAS HIAS cluster equipped
with two AMD EPYC~7742 processors ($2\times64$ physical cores),
allocating identical physical core counts to paired solvers on the same
truncation and kinematic grid. We denote working precision by $p$
significand bits ($p=53$ for \texttt{binary64}); matched-precision
comparisons use identical $p$, whereas \scone{} runs in its automatic
precision mode and Section~\ref{sec:bench_pmp} scans $p$ explicitly to
determine the minimum precision required for convergence.

Because internal residual scalings vary across solvers, primal--dual
solutions are verified independently in the original coordinates
against~\eqref{eq:benchmark_audit} using the tolerances in
Table~\ref{tab:benchmark_settings} (before restoring any constant
objective offset); problem-specific certificate checks---interval
enclosure against a 512-bit reference for \scone{}, rational dual
verification for ground-state matrix bounds, and matched internal
thresholds for M27---are noted in the corresponding subsections and
detailed in Appendix~\ref{app:repro}. Unless stated otherwise, reported
times measure solver wall-clock execution (excluding problem generation,
format conversion and post-solve verification), peak memory is measured
by resident set size (RSS), and speedups $T_{\rm ref}/T_{\rm SDPX}$ are
evaluated prior to display rounding whenever both solvers pass
verification. Warm-start experiments compare cumulative times across
identical problem sequences starting from the same initial cold solve.

\subsection{Positivity bounds in gravitational effective field theory}
\label{sec:bench_lp}

\paragraph{Physical setup and conic LP formulation.}
Consider $2\to2$ scattering of identical massless scalars coupled to
gravity in $D=5$ dimensions, with leading tree-level contact terms
$g_2(s^2+t^2+u^2)+g_3stu$. Without gravity, forward dispersion relations
imply $g_2\geq0$; graviton exchange introduces a $t$-channel pole
$8\pi G_N/(-t)$ that obstructs the $t\to0$ limit and allows $g_2$ to dip
negative by $\cO(G_N/M^2)$ below the heavy mass gap
$M$~\cite{Caron-Huot:2021rmr}. At fixed spacelike momentum transfer
$t=-p^2$ ($0<p<M$), combining the twice-subtracted dispersion relation
with crossing-symmetric forward $t$-derivatives eliminates all contact
terms beyond $g_3$ and yields the improved sum
rule~\cite{Caron-Huot:2021rmr}
\[
\frac{8\pi G_N}{p^2}+2g_2+g_3p^2
=\sum_{J=0,2,\ldots}\int_{M^2}^{\infty}
 d\mu_J(m^2)\,C^{\mathrm{imp}}_{2,-p^2}(m^2,J),
\qquad 0<p<M,
\]
with $d\mu_J(m^2)\geq0$ by unitarity. For $y=p^2/m^2\in(0,1)$, the
heavy-state kernel and normalized $D=5$ Gegenbauer partial wave read
\[
\begin{aligned}
m^4 C^{\mathrm{imp}}_{2,-p^2}(m^2,J)
&= 2+3y+\frac{2-y}{(1-y)^2}\bigl(P_J(1-2y)-1\bigr)
   +\frac{4J(J+2)}{3}\frac{y^3}{1-y^2},\\[3pt]
P_J(\cos\theta)
&= \frac{\sin\bigl((J+1)\theta\bigr)}{(J+1)\sin\theta}.
\end{aligned}
\]

Because $P_J(1-2y)$ oscillates in $p$ for $J\geq2$, we smear the sum
rule with $\alpha_x[h]=\int_0^M dp\,f_x(p)h(p)$ expanded in nine shifted
Jacobi coefficients $x=(x_0,\ldots,x_8)\in\R^9$ ($r=p/M$):
\[
f_x(p)\,dp = 30\,r^2(1-r)^3\sum_{j=0}^{8}x_j P_j^{(3,0)}(2r-1)\,dr.
\]
The factor $r^2$ cancels the $1/p^2$ graviton pole, while $(1-r)^3$
suppresses endpoint oscillations at large impact parameter and matches
the orthogonality weight of $P_j^{(3,0)}(2r-1)$, isolating $x_0$ in the
pole integral $\alpha_x[p^{-2}]=\frac{15}{2M^2}x_0$.\footnote{Whereas
the smearing functions $r^n-r^2$ in Ref.~\cite{Caron-Huot:2021rmr}
vanish linearly at $r=1$, the cubic zero $(1-r)^3$ pushes endpoint
oscillations in~\eqref{eq:eft_dispersion} to $\cO(k^{-5})$, one power
below the leading nonoscillatory $\cO(k^{-4})$ tail. For a related
formulation based on finite-resolution sampling of the graviton pole,
see Ref.~\cite{Peng:2026grav}.} Imposing normalization and projecting out
$g_3$ yields the lower bound
\begin{equation}
\widehat g_2 \equiv \frac{g_2 M^2}{8\pi G_N}
\geq -M^2\alpha_x[p^{-2}] = -\frac{15}{2}x_0
\label{eq:eft_ir}
\end{equation}
from the semi-infinite linear program
\[
\min_{x\in\R^9}\; \frac{15}{2}\,x_0
\qquad\text{subject to}\qquad
\begin{aligned}
&2\alpha_x[1]=1,\qquad \alpha_x[p^2]=0,\\
&\alpha_x\!\bigl[C^{\mathrm{imp}}_{2,-p^2}(m^2,J)\bigr]\geq0
 \quad (m\geq M,\;\text{even }J\geq0).
\end{aligned}
\]

Discretizing the heavy spectrum casts this problem into the standard
conic form~\eqref{eq:conic_primal} over $\cK=\cK_0^2\times\R_+^N$. At
$J=0$, $m^4 C^{\mathrm{imp}}_{2,-p^2}(m^2,0)=2+3p^2/m^2$ is affine in
$M^2/m^2\in[0,1]$, so a single row at $m=M$ (together with $m\to\infty$
below) suffices; for the $12$ even spins $J=2,4,\ldots,24$, sampling
$N_m$ Chebyshev nodes in $M^2/m^2\in(0,1]$ contributes $12N_m$ rows. In
the high-energy limit $m,J\to\infty$ at fixed impact parameter
$b=2J/m$, $P_J(1-2y)\to\sin(bp)/(bp)$ reduces positivity
to~\cite{Caron-Huot:2021rmr}
\begin{equation}
F_x(k) = \int_0^M dp\,f_x(p)\,\frac{\sin(kp/M)}{kp/M}\geq0,
\qquad k=bM\geq0,
\label{eq:eft_dispersion}
\end{equation}
which we enforce through $81$ uniform samples on $0\leq k\leq28$
together with $79$ exact rational linear inequalities certifying
$F_x(k)\geq0$ across the entire tail $k\geq28$,\footnote{Whereas
Ref.~\cite{Caron-Huot:2021rmr} models the $k\geq28$ tail with a
$2\times2$ polynomial matrix in \sdpb{}, integrating~\eqref{eq:eft_dispersion}
by parts to termination writes $k^4 F_x(k)$ as an exact polynomial in
$1/k$ modulated by $\cos k$ and $\sin k$; bounding
$(\cos k,\sin k)\in[-1,1]^2$ in the Bernstein basis on $28/k\in[0,1]$
produces $79$ linear inequalities that certify asymptotic positivity in
double-precision LP form.} giving $N=12N_m+161$ inequalities in total.

\paragraph{Solver performance and warm-start refinement.}
Across the four mass grids in Table~\ref{tab:bench_lp_eft}, $N$ grows to
nearly $6\times10^5$ dense inequalities while $n=9$ and $d=2$ stay
fixed. Because the entire $\R_+^N$ block is eliminated into the
$9\times9$ Schur complement $S$, the condensed Newton
matrix~\eqref{eq:schur_system} maintains fixed order $11$ on every grid:
factorization cost is negligible, and each step reduces to streaming
$O(N)$ matrix--vector and rank-one Gram updates without sparse fill-in.
Both \sdpx{} and \mosek{} pass~\eqref{eq:benchmark_audit} on all runs
and agree on the finest-grid bound $\widehat g_2\geq-18.409591$ to
within $10^{-9}$; past the smallest grid, \sdpx{} is consistently faster
while maintaining a substantially smaller memory footprint throughout
(Table~\ref{tab:bench_lp_eft}).

\begin{table}[!htbp]
\centering
\small
\setlength{\tabcolsep}{3pt}
\renewcommand{\arraystretch}{1.12}
\begin{tabular*}{\linewidth}{@{\extracolsep{\fill}}rrrrrrr@{}}
\toprule
& & \multicolumn{2}{c}{Solve time (s)} & &
\multicolumn{2}{c}{Peak RSS (MiB)} \\
\cmidrule(lr){3-4}\cmidrule(l){6-7}
$N_m$ & Inequalities & \sdpx & \mosek &
Speedup & \sdpx & \mosek \\
\midrule
6\,144 & 73\,889 & 0.665 & 0.621 & 0.93 & 117 & 198 \\
12\,288 & 147\,617 & 1.638 & 2.458 & 1.50 & 225 & 324 \\
24\,576 & 295\,073 & 3.731 & 4.809 & 1.29 & 410 & 678 \\
49\,152 & 589\,985 & 7.119 & 12.438 & 1.75 & 806 & 1\,259 \\
\bottomrule
\end{tabular*}
\caption{Single-core performance of \sdpx{} and \mosek{} on the
gravitational EFT linear programs at double precision ($n=9$ variables,
$d=2$ equalities and $N=12N_m+161$ inequalities). Solve times and peak
RSS are medians over six paired runs; speedup is
$T_{\mathrm{MOSEK}}/T_{\mathrm{SDPX}}$.}
\label{tab:bench_lp_eft}
\end{table}

\begin{figure}[!t]
\centering
\includegraphics[width=\linewidth]{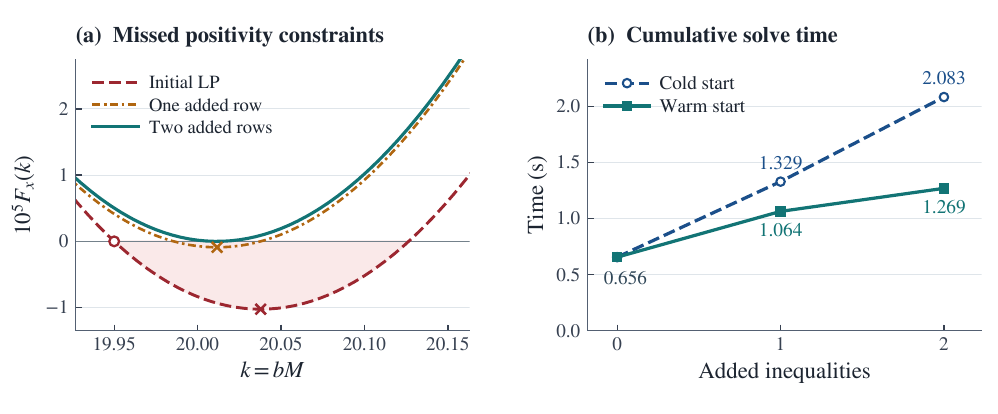}
\caption{Adaptive refinement of the impact-parameter grid for
the gravitational EFT bound. (a) Functional $F_x(k)$ before and after
appending two violated positivity cuts (crosses) between original grid
nodes (circle) on the $N_m=6\,144$ LP. (b) Median cumulative single-core
solve times for cold versus warm starts over six runs (including the
shared initial cold solve).}
\label{fig:eft_dispersion}
\end{figure}

Because discrete sampling on $0\leq k\leq28$ can miss narrow dips of
$F_x(k)$ between adjacent nodes, we refine the $N_m=6\,144$ solution by
iteratively appending the most violated point as a linear cut; two cuts
eliminate all inter-node violations above tolerance and tighten the
bound to $\widehat g_2\geq-18.409920$
(Figure~\ref{fig:eft_dispersion}(a)).\footnote{Ref.~\cite{Caron-Huot:2021rmr}
obtains $\widehat g_2^{\min}\simeq-17.89$ in $D=5$ using a
17-dimensional functional space incorporating the null constraints $X_4$
and $X_6$, which are omitted in our nine-parameter benchmark.} Because
existing rows and equilibration scales remain valid, transferring a
centered snapshot and initializing each new row at scale $\mu_{\rm w}$
(Section~\ref{sec:warm_starts}) avoids repeating full central-path
traversals from scratch---dropping the two refinement solves from $26$
and $28$ cold iterations to $15$ and $7$ warm iterations and cutting
median cumulative solve time by $39\%$, from $2.083$\,s to $1.269$\,s
($33\%$, from $2.276$\,s to $1.522$\,s, including model preparation and
iterate transfer; Figure~\ref{fig:eft_dispersion}(b)).

\subsection{Partial-wave bounds in the scalar \texorpdfstring{$S$}{S}-matrix bootstrap}
\label{sec:bench_socp}

\paragraph{Physical setup and crossing-symmetric ansatz.}
Consider $2\to2$ scattering of identical $\mathbb Z_2$-odd scalars of
unit mass in $D=4$ spacetime dimensions~\cite{Paulos:2017fhb,EliasMiro:2026phases},
with Mandelstam invariants obeying $s+t+u=4$. Assuming no bound-state
poles below threshold, the scattering amplitude $T(s,t,u)$ is symmetric
under permutations of $(s,t,u)$ and analytic on the physical sheet away
from the two-particle cuts $[4,\infty)$ in each channel. Around the
crossing-symmetric point $s=t=u=4/3$, its low-energy expansion defines
the dimensionless couplings $c_0$ and $c_2$,
\[
\frac{T(s,t,u)}{32\pi}
= c_0 + c_2\sum_{x=s,t,u}\left(x-\frac43\right)^2 + \cdots.
\]
We first maximize $-c_0$ (bounding how negative the amplitude can be at
the symmetric point) across increasing basis truncations, and then maximize
rotating linear combinations of $(-c_0,c_2)$ to trace the boundary of
the allowed coupling region via warm starts.

\begin{figure}[!t]
\centering
\includegraphics[width=\linewidth]{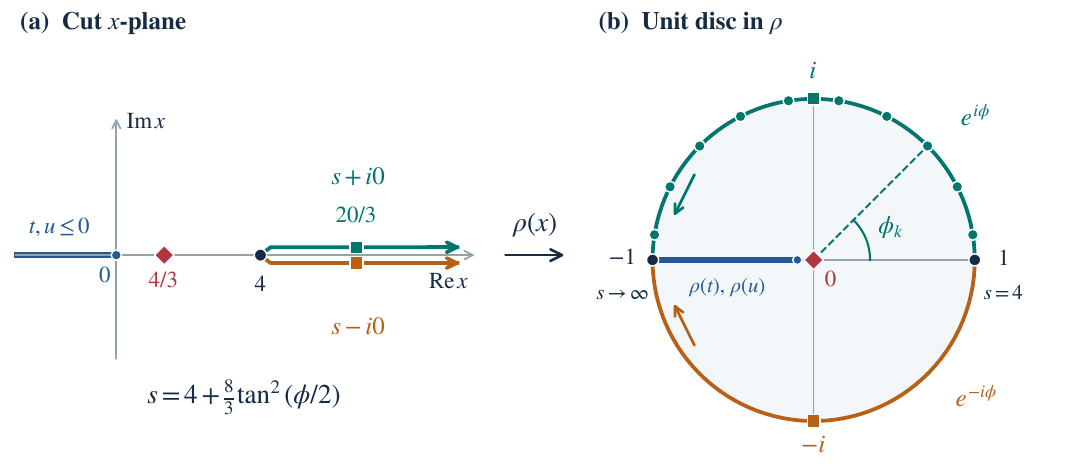}
\caption{Conformal mapping of the Mandelstam variables. (a) Complex
$x$-plane with the two-particle cut $[4,\infty)$. (b) Image under the
conformal map~\eqref{eq:rho_map}: the crossing-symmetric point (red
diamond) maps to the origin, the upper and lower rims of the cut map to
the unit semicircles (squares mark $20/3\pm i0$), and crossed-channel
kinematics $t,u\leq0$ lie on the negative real segment. Circles
illustrate angular sampling in $\phi$ ($N_s=300$ midpoints in
computations).}
\label{fig:rho_conformal_map}
\end{figure}

Rigorous outer bounds on $(c_0,c_2)$ can be derived directly from
dispersion relations and moment formulations~\cite{Guerrieri:2021msx,EliasMiro:2022xaa,EliasMiro:2025csdr,Rodina:2026real};
here we adopt the complementary primal approach and build maximal
analyticity and crossing symmetry directly into a variational ansatz,
mapping each channel variable from the cut plane
$x\in\C\setminus[4,\infty)$ onto the open unit disc by~\cite{Paulos:2017fhb}
\begin{equation}
\rho(x)=\frac{\sqrt{8/3}-\sqrt{4-x}}{\sqrt{8/3}+\sqrt{4-x}},
\qquad x\in\{s,t,u\}.
\label{eq:rho_map}
\end{equation}
As shown in Figure~\ref{fig:rho_conformal_map}, $\rho(4/3)=0$, physical
crossed-channel values $t,u\leq0$ lie on $(-1,0]$, and the upper and
lower rims of the physical cut map to the unit circle,
\[
\rho(s\pm i0)=e^{\pm i\phi},\qquad
s=4+\frac{8}{3}\tan^2\frac{\phi}{2},\qquad 0<\phi<\pi.
\]
Expanding $T(s,t,u)$ through total degree $N_{\max}$ in symmetrized
monomials $\Sigma_{ab}(s,t,u)$ (the sum over distinct permutations of
$\rho(s)^a\rho(t)^b$, e.g.\ $\Sigma_{01}=\rho(s)+\rho(t)+\rho(u)$)
together with an explicit two-particle threshold singularity
gives~\cite{Paulos:2017fhb}
\begin{equation}
T(s,t,u)
= \alpha_0
  +\alpha_{\rm th}\sum_{x=s,t,u}\frac{1}{\sqrt{4-x}}
  +\sum_{\substack{0\leq a\leq b\\ 1\leq a+b\leq N_{\max}}}
   \alpha_{ab}\,\Sigma_{ab}(s,t,u).
\label{eq:rho_ansatz}
\end{equation}
The explicit $(4-x)^{-1/2}$ term captures near-threshold $S$-wave
enhancements that finite polynomials in $\rho$ cannot resolve: on the
upper cut its $s$-channel branch $i\alpha_{\rm th}/\sqrt{s-4}$ is
canceled by the two-particle phase-space factor
$\rho_2(s)=\sqrt{1-4/s}$ in the $S$-wave product
$\lim_{s\to4^+}\rho_2(s)f_0(s)=i\alpha_{\rm th}/(32\pi)$. For even
$N_{\max}$, collecting all real coefficients into $x\in\R^n$ gives
\[
n = \left(\frac{N_{\max}}{2}+1\right)^2 + 1
\]
optimization variables. Because $\rho(4/3)=0$, Taylor-expanding~\eqref{eq:rho_ansatz}
around $s=t=u=4/3$ expresses both $c_0$ and $c_2$ as sparse linear
functionals of $x$:
\begin{equation}
\begin{aligned}
32\pi c_0
&= \alpha_0 + 3\sqrt{\frac38}\,\alpha_{\rm th},\\[4pt]
32\pi c_2
&= \frac{27}{512}\sqrt{\frac38}\,\alpha_{\rm th}
  +\frac{9}{512}\alpha_{01}
  +\frac{9}{1024}\alpha_{02}
  -\frac{9}{2048}\alpha_{11}.
\end{aligned}
\label{eq:rho_couplings}
\end{equation}

\paragraph{Partial-wave discretization and conic SOCP formulation.}
In the physical $s$-channel ($s>4$), scattering angle $z=\cos\vartheta$
sets $t=-\frac12(s-4)(1-z)$ and $u=-\frac12(s-4)(1+z)$, and $t\leftrightarrow u$
symmetry restricts the partial-wave expansion to even spins $\ell$:
\begin{equation}
\begin{aligned}
f_\ell(s;x) &= \frac{1}{32\pi}\int_{-1}^{1} dz\,P_\ell(z)\,T(s,t,u;x),\\[4pt]
|S_\ell(s;x)| &= \bigl|1+i\rho_2(s)f_\ell(s;x)\bigr|\leq 1
\qquad (s>4,\;\ell=0,2,4,\ldots).
\end{aligned}
\label{eq:pw_unitarity}
\end{equation}
As noted in Section~\ref{sec:truncations_relaxations}, imposing the
disc inequality $|S_\ell(s)|\leq1$ across all $s>4$ relaxes exact
two-particle elastic unitarity $|S_\ell(s)|=1$ on $4<s<16$ to its convex
hull while enforcing inelastic unitarity for $s\geq16$.

To discretize~\eqref{eq:pw_unitarity}, we sample the upper semicircle of
Figure~\ref{fig:rho_conformal_map}(b) at $N_s=300$ uniform angular
midpoints,
\[
\phi_k = \frac{(2k+1)\pi}{2N_s},\qquad
s_k = 4+\frac{8}{3}\tan^2\frac{\phi_k}{2}
\qquad (k=0,\ldots,N_s-1),
\]
which clusters points densely near $s\to4^+$ while reaching high
energies, and retain at each $s_k$ the $L_{\rm cut}+1$ even spins
($L_{\rm cut}=N_{\max}/4+5$)
\begin{equation}
\ell\in\{0,2,\ldots,L_{\rm cut}\}\cup
\{L_{\rm cut}+4,L_{\rm cut}+8,\ldots,3L_{\rm cut}\}.
\label{eq:spin_schedule}
\end{equation}
Evaluating the Legendre integrals by high-precision Gauss--Legendre
quadrature (Appendix~\ref{app:repro}) expresses each sampled partial
wave $j=(s_k,\ell)$ linearly in $x$ as
$\rho_2(s_k)f_\ell(s_k;x) = a_{u,j}^\top x + i\,a_{v,j}^\top x$,
with fixed real vectors $a_{u,j},a_{v,j}\in\R^n$. Via~\eqref{eq:unitarity_disc},
the $M=N_s(L_{\rm cut}+1)$ unitarity discs form the standard conic
SOCP~\eqref{eq:conic_primal} on $\cK=(\mathcal Q_3)^M$:
\[
\min_{x\in\R^n}\; q^\top x
\qquad\text{subject to}\qquad
s_j = \begin{pmatrix} 1 \\ 1 - a_{v,j}^\top x \\ a_{u,j}^\top x \end{pmatrix}
\in \mathcal Q_3
\quad (j=1,\ldots,M),
\]
where $q^\top x=c_0(x)$ when maximizing $-c_0$. Notice that the top row
of every block $A_j$ vanishes identically while near-threshold high-spin
rows satisfy $\|a_{u,j}\|,\|a_{v,j}\|=\cO\bigl((s_k-4)^{\ell+1/2}\bigr)\ll1$, the
exact structure targeted by the $\mathrm{SO}(1,1)$ light-cone
boost~\eqref{eq:so11_boost} and two-row $\mathcal Q_3$ compression of
Section~\ref{sec:schur_reductions}. Both \sdpx{} and \scone{} receive
identical high-precision partial-wave matrices on this grid.

\paragraph{High-precision scaling and solver performance.}
Two physical mechanisms drive severe ill-conditioning as $N_{\max}$
grows: near threshold ($s_0-4\simeq1.8\times10^{-5}$), centrifugal
suppression $f_\ell(s)=\cO((s-4)^\ell)$ forces large cancellations in
Legendre projections, while at high degree $N_{\max}$ symmetrized
$\rho$-monomials become nearly collinear on the cut, causing optimal
basis coefficients to grow from $\cO(10^8)$ at $N_{\max}=20$ to
$\cO(10^{24})$ at $N_{\max}=60$. Consequently, $p=128$ in \sdpx{}
succeeds at $N_{\max}=20,28$ but stalls above tolerance at
$N_{\max}=36$, whereas $p=256$ and $p=512$ solve all six truncations in
identical iteration counts ($35$--$44$ steps), matching every certified
\scone{} interval to all displayed digits
(Table~\ref{tab:bench_socp_rho}).\footnote{Because $\|x\|_\infty$ reaches
$\cO(10^{24})$ at $N_{\max}=60$, \eqref{eq:audit_gap_identity} requires
$\|e_d\|_\infty\lesssim 10^{-36}$ so that $x^\top e_d$ cannot contaminate
the $10^{-12}$ duality gap, motivating the tightened feasibility
thresholds $\epsilon_{\rm feas}=10^{-35}$ and $10^{-45}$ at $p=256$ and
$512$ in Table~\ref{tab:benchmark_settings}. At $N_{\max}=36$, the
128-bit run terminates with primal residual $1.96\times10^{-9}$ above
the $10^{-16}$ threshold. At $N_{\max}=60$, single-run 256-bit and
512-bit timings on separate nodes differ by under $3\%$, within
node-to-node variation; \sdpx{} peak RSS includes the 768-bit input
retained in memory for original-coordinate verification.}

Table~\ref{tab:bench_socp_rho} illustrates two distinct performance
regimes across 64 cores. At small truncation ($N_{\max}=20$), where low
precision suffices, \scone{}, which is specialized to complex unitarity
discs and selects its working precision automatically, is faster than
\sdpx{}'s general homogeneous \texttt{MPFR} engine, making \scone{}
preferable for modest-truncation $S$-matrix studies. Once $N_{\max}\geq44$
forces sustained multiprecision arithmetic, however, \sdpx{} pulls ahead:
its iteration count stays nearly flat ($35$--$44$ steps), whereas \scone{}
requires precision escalation and a restart reaching $273$ iterations at
$N_{\max}=60$, and 64-core \texttt{RNS-BLAS} assembly paired with
\texttt{f64}-preconditioned iterative refinement keeps 512-bit solves
close to 256-bit solve times at large $n$, trading a modestly larger
memory footprint for up to an order-of-magnitude speedup.

\begin{table}[!htbp]
\centering
\includegraphics[width=\linewidth]{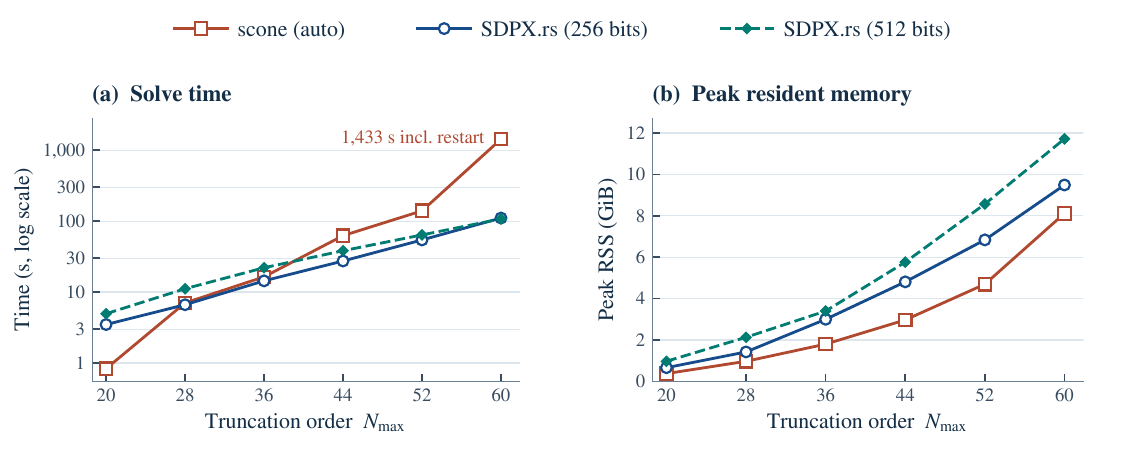}
\par\smallskip
\small
\setlength{\tabcolsep}{3pt}
\begin{tabular*}{\linewidth}{@{\extracolsep{\fill}}rrrrrrrr@{}}
\toprule
\multicolumn{5}{l}{Problem size and bound} & \multicolumn{3}{c}{Iterations}\\
\cmidrule(lr){1-5}\cmidrule(l){6-8}
$N_{\max}$ & $L_{\rm cut}$ & $n$ & Discs & $-c_0$ & 128 & 256 / 512 & \scone{}\\
\midrule
20 & 10 & 122 & 3\,300 & 6.0449081951 & 33 & 35 & 29\\
28 & 12 & 226 & 3\,900 & 6.6323496263 & 35 & 37 & 37\\
36 & 14 & 362 & 4\,500 & 6.9105882242 & $35^\dagger$ & 40 & 37\\
44 & 16 & 530 & 5\,100 & 7.0209673352 & --- & 39 & 63\\
52 & 18 & 730 & 5\,700 & 7.0789720984 & --- & 42 & 56\\
60 & 20 & 962 & 6\,300 & 7.1073837451 & --- & 44 & 273\\
\bottomrule
\end{tabular*}
\par\smallskip
\begin{tabular*}{\linewidth}{@{\extracolsep{\fill}}rrrrrrrr@{}}
\toprule
$N_{\max}$ & \multicolumn{2}{c}{\sdpx{} 256} & \multicolumn{2}{c}{\sdpx{} 512} & \multicolumn{2}{c}{\scone{} auto} & Speedup\\
\cmidrule(lr){2-3}\cmidrule(lr){4-5}\cmidrule(lr){6-7}
 & s & GiB & s & GiB & s & GiB & \\
\midrule
20 & 3.48 & 0.66 & 4.94 & 0.97 & 0.83 & 0.37 & $0.24\times$ \\
28 & 6.62 & 1.42 & 11.13 & 2.13 & 7.02 & 0.97 & $1.06\times$ \\
36 & 14.37 & 3.00 & 22.00 & 3.40 & 16.37 & 1.80 & $1.14\times$ \\
44 & 27.39 & 4.81 & 38.25 & 5.76 & 62.37 & 2.97 & $2.28\times$ \\
52 & 54.27 & 6.83 & 63.86 & 8.57 & 139.66 & 4.69 & $2.57\times$ \\
60 & 110.54 & 9.49 & 107.67 & 11.72 & 1432.89 & 8.12 & $12.96\times$ \\
\bottomrule
\end{tabular*}
\caption{Maximizing $-c_0$ at 300 energies on 64 physical cores.
Panels (a) and (b) show solve time (s) and peak RSS (GiB),
respectively. The lower table gives both measurements for each
setting that converged at every truncation.
The last \scone{} timing includes a restart. The \sdpx{} memory
measurements include the high-precision input. Iteration counts agree
at 256 and 512 bits for \sdpx{}. We report path-following iterations
for \scone{} in automatic mode. Speedup is
$T_{\mathrm{scone}}/T_{\mathrm{SDPX},256}$. At 128 bits the first two
solves took $5.67$ and $10.62$ seconds. A dagger marks a numerical
error. We omit subsequent 128-bit results.}
\label{tab:bench_socp_rho}
\end{table}

\begin{figure}[!htbp]
\centering
\includegraphics[width=\linewidth]{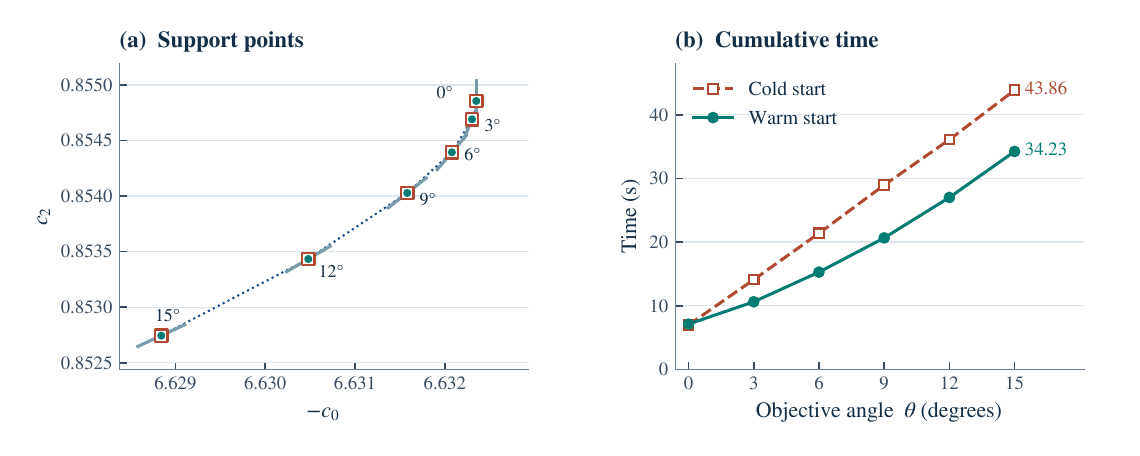}
\caption{Warm starts along the boundary of the allowed $(-c_0,c_2)$
region at $(N_{\max},L_{\rm cut})=(28,12)$, using \sdpx{} at
256 bits on 64 physical cores. (a) Supporting hyperplanes and contact
points (cold- and warm-start curves coincide). (b) Cumulative scan time
across the six angles, including the shared initial cold solve, model
preparation, objective updates and checkpoint transfers.}
\label{fig:warm_start_scan}
\end{figure}

\FloatBarrier
\paragraph{Boundary scan via objective warm starts.}
Holding the $3\,900$ unitarity discs fixed at $(N_{\max},L_{\rm cut})=(28,12)$,
we trace the boundary of the allowed $(-c_0,c_2)$ region at 256 bits on
64 cores by maximizing supporting hyperplanes
\[
h_\theta = \cos\theta\,(-c_0) - 10\sin\theta\,c_2,
\qquad \theta=0^\circ,3^\circ,\ldots,15^\circ,
\]
using~\eqref{eq:rho_couplings} (Figure~\ref{fig:warm_start_scan}(a)).\footnote{While
Section~\ref{sec:warm_starts} also supports appending new kinematic
discs, holding $A$ fixed here isolates pure objective warm starts.}
Updating $q$ in place preserves the boosted and Ruiz-equilibrated
operator $A$, while initializing each step from the preceding solve's
centered checkpoint avoids repeating early central-path iterations (for
instance cutting the $\theta=3^\circ$ step from $36$ cold iterations to
$16$ warm iterations), lowering total iterations from $223$ to $167$ and
cutting cumulative scan time by $22\%$, from $43.86$\,s to $34.23$\,s,
while matching cold-start objectives to within $2\times10^{-14}$
throughout (Figure~\ref{fig:warm_start_scan}(b)).

\subsection{Ground-state and thermal bounds in two-matrix quantum mechanics}
\label{sec:bench_osc}

We next turn to the matrix quantum mechanics bootstrap, bounding both the
ground-state energy and the finite-temperature internal energy of two
interacting $N\times N$ Hermitian matrices $X_1,X_2$ with conjugate
momenta $P_1,P_2$~\cite{Han:2020bkb,Lin:2025srf,Cho:2024owx,Adams:2025nww}:
\begin{equation}
 H=\frac12\sum_{a=1}^2\Tr\!\left(P_a^2+m^2X_a^2\right)
   -\frac{\lambda}{2N}\Tr\!\left([X_1,X_2]^2\right),
 \qquad \lambda=g_{\rm YM}^2N .
 \label{eq:quartic_ham}
\end{equation}
The commutator interaction $-\Tr([X_1,X_2]^2)=\Tr\bigl((i[X_1,X_2])^2\bigr)$
is nonnegative and nonintegrable. Throughout this section we work in the
planar limit $N\to\infty$ at $m=\lambda=1$, bounding two physical
ensembles within a common operator algebra: at zero temperature we impose
$\mathrm{SU}(N)$ Gauss's law and bound the singlet vacuum energy density
$e=E_0/N^2$ via a semidefinite program, whereas at finite temperature
($\beta=1$) we consider the ungauged Gibbs state
$\langle Q\rangle_\beta=Z_\beta^{-1}\Tr_{\cH}(e^{-\beta H}Q)$---which
sums over both singlet and nonsinglet representations~\cite{Adams:2025nww}---and
bound $e=\langle H\rangle_\beta/N^2$ via coupled semidefinite and
operator relative entropy (ORE) cones.

\paragraph{Operator hierarchy, planar equalities, and conic formulation.}
Following Ref.~\cite{Lin:2025srf}, we assign weight~$1$ to each
coordinate $X_a$ and weight~$2$ to each momentum $P_a$, so a matrix word
$\cO$ carries weight
\[
 w(\cO)=N_X(\cO)+2N_P(\cO).
\]
Under this grading, both kinetic and quartic terms in~\eqref{eq:quartic_ham}
have homogeneous weight~$4$, and commuting any word with $H$ increases
its weight by at most~$1$.

Write $\omega(W)=N^{-1}\langle\Tr W\rangle$ for normalized single-trace
expectations in either state. Because $X_a$ and $P_b$ are matrix-valued
operators obeying $[X_{a,ij},P_{b,kl}]=i\delta_{ab}\delta_{il}\delta_{jk}$,
traces are not freely cyclic: moving a letter past a word contracts open
color indices and splits single traces into planar double-trace contact
terms,
\[
 \omega(X_aW)-\omega(WX_a)
 =iN\sum_{W=W_1P_aW_2}\omega(W_1)\,\omega(W_2),
\]
where the sum runs over the occurrences of $P_a$ in the word $W$.
At truncation level $L$, we retain neutral single-trace moments and
multi-trace products of total weight at most $L$ as independent linear
variables. Every operator identity within the cutoff then becomes linear:
canonical commutation contacts, Schwinger--Dyson stationarity
$\omega([H,W])=0$ (whose lowest-weight instance fixes the kinetic energy
in terms of coordinate moments via the virial relation), discrete
symmetries, and---at zero temperature only---Gauss's law
$\omega(WG)=\omega(GW)=0$ for the traceless $\mathrm{SU}(N)$ generator
$G=\sum_{a=1}^2[X_a,P_a]-2iN\,I$, with $[X_a,P_a]$ the matrix commutator.
Passing to 't~Hooft-normalized operators
$(\widetilde X_a,\widetilde P_a)=N^{-1/2}(X_a,P_a)$ (rescaling each word
of length $\ell$ by $N^{-\ell/2}$) absorbs all explicit factors of $N$
above and renders every planar expectation $\cO(1)$ as $N\to\infty$.
Eliminating these linear equations
exactly over $\mathbb{Q}$ leaves $n$ independent moment variables
$x\in\R^n$, in terms of which the energy density $e(x)=\langle H\rangle/N^2$
is linear.

To form the conic constraints on $x$, we decompose operators into
irreducible blocks~\eqref{eq:symmetry_blocks} under $\mathrm{SU}(N)$
color (singlet versus traceless adjoint), $O(2)$ flavor spin, reflection,
charge conjugation, and time reversal, and apply rational facial
reduction~\eqref{eq:facial_projection}.\footnote{Reflection pairs
opposite helicities at nonzero $O(2)$ spin and splits spin zero into two
parities, while combining time reversal with reflection yields a real
symmetric basis. Lifted multi-trace variables $Y_{uv}$ are constrained
by the planar factorization relaxation~\eqref{eq:trace_lift}, together
with energy-windowed PSD lifts $(e-e_-)G_0(x)\succeq0$ and
$(e_+-e)G_0(x)\succeq0$ formed from singlet operators of weight at most
$\lfloor(L-4)/2\rfloor$ and rigorous analytical bounds $e_-\leq e\leq e_+$
(oscillator and Gaussian variational bounds at $T=0$, and $-\log Z_\beta$
concavity secants at $\beta=1$; Appendix~\ref{app:repro}).} In each
symmetry sector $\alpha$, let $\{\cO_i\}$ span operators of weight
$w\leq\lfloor L/2\rfloor$ and $\{\widetilde\cO_i\}$ span those of weight
$w\leq\lfloor(L-1)/2\rfloor$, defining the affine symmetric matrices
\[
\begin{aligned}
 G_\alpha(x) &= \bigl[\omega(\cO_i^\dagger\cO_j)\bigr]_{ij}, &\qquad
 C_\alpha(x) &= \bigl[\omega(\widetilde\cO_i^\dagger[H,\widetilde\cO_j])\bigr]_{ij},\\[5pt]
 A_\alpha(x) &= \bigl[\omega(\widetilde\cO_i^\dagger\widetilde\cO_j)\bigr]_{ij}, &\qquad
 \widetilde B_\alpha(x) &= \bigl[\omega(\widetilde\cO_j\widetilde\cO_i^\dagger)\bigr]_{ij}.
\end{aligned}
\]
Minimizing and maximizing $e(x)$ subject to the trace-lift PSD blocks
then yields two standard conic programs~\eqref{eq:conic_primal} across
all sectors $\alpha$:
\[
\begin{aligned}
 \text{Ground state ($T=0$ SDP):}\quad &
 G_\alpha(x)\succeq 0,\quad C_\alpha(x)\succeq 0,\\[5pt]
 \text{Thermal state ($\beta>0$ SDP+ORE):}\quad &
 G_\alpha(x)\succeq 0,\quad
 \bigl(\beta C_\alpha(x),\,A_\alpha(x),\,\widetilde B_\alpha(x)\bigr)
 \in\cK_{\mathrm{ORE}}(r_\alpha).
\end{aligned}
\]
At finite temperature, downward transitions from excited states break
$C_\alpha(x)\succeq0$, which is replaced directly by the operator KMS
cone~\eqref{eq:kms_ore}--\eqref{eq:k_ore}.

\paragraph{Ground-state SDP bounds and high-precision performance.}
Table~\ref{tab:bench_sdp_osc} reports the rational-dual certified bounds
on $E_0/N^2$ and 32-core solve times at 512-bit precision across
$8\leq L\leq12$, comparing \sdpx{} against the OpenMP/GMP solver
\sdpaomp{}~\cite{Nakata:2010sdpa,Zheng:sdpa_omp} on identical reduced
SDPs. Convergence with $L$ exhibits sharp parity steps: $L=9$ and $L=10$
agree to all displayed digits, whereas advancing to $L=11$ narrows the
allowed energy bracket by more than fiftyfold, reaching a certified
width of $3.24\times10^{-6}$ at $L=12$.\footnote{At $L=8$, the upper
bound coincides with the Gaussian variational estimate to all displayed
digits. Across all ten endpoint solves, \sdpx{} and \sdpaomp{} satisfy
the $10^{-12}$ audit~\eqref{eq:benchmark_audit} and agree in objective
value to within $4.72\times10^{-13}$.}

\begin{table}[!htbp]
\centering\small
\setlength{\tabcolsep}{2.5pt}
\begin{tabular*}{\linewidth}{@{\extracolsep{\fill}}rrrrrrrrr@{}}
\toprule
& & & & & & \multicolumn{2}{c}{Solve time (s)} & \\
\cmidrule(lr){7-8}
$L$ & $n$ & $N_{\rm PSD}$ & $r_{\max}$ & Lower bound & Upper bound
& \sdpx{} & \sdpaomp{} & Speedup \\
\midrule
8 & 13 & 26 & 5 & 1.1702832934 & 1.1822578845 & 0.160 & 0.244 & $1.53\times$\\
9 & 31 & 30 & 10 & 1.1720747336 & 1.1722839151 & 0.508 & 1.624 & $3.20\times$\\
10 & 39 & 38 & 11 & 1.1720747336 & 1.1722839151 & 0.806 & 2.036 & $2.53\times$\\
11 & 108 & 44 & 25 & 1.1720975662 & 1.1721014481 & 3.033 & 32.655 & $10.77\times$\\
12 & 135 & 48 & 26 & 1.1720977131 & 1.1721009558 & 3.669 & 28.938 & $7.89\times$\\
\bottomrule
\end{tabular*}
\caption{Ground-state energy bounds for the interacting two-matrix model
at $m=\lambda=1$. Here $n$ denotes the number of independent variables
after reduction, $N_{\rm PSD}$ the number of positive semidefinite
blocks (including scalar blocks), and $r_{\max}$ the largest block
order. Both solvers use 512-bit arithmetic with 32 physical cores
allocated per run. Solve times sum the lower- and upper-bound
calculations. Speedup is $T_{\rm SDPA}/T_{\rm SDPX}$. The bounds on
$E_0/N^2$ are independently certified using rational dual solutions
and rounded outwards. Certification time is excluded.}
\label{tab:bench_sdp_osc}
\end{table}

Computationally, symmetry reduction produces many small-to-moderate
dense PSD blocks ($N_{\rm PSD}=26\text{--}48$, $r_{\max}\leq26$) coupled
through $n\leq135$ variables. Once $L\geq11$ enlarges the dominant
blocks to $r_{\max}\geq25$ and $n>100$, \sdpx{} achieves roughly an
order-of-magnitude speedup over \sdpaomp{}. We expect three design
choices to contribute, although we have not isolated them by ablation:
contiguous inline \texttt{MpFloat<8>} storage avoids per-scalar GMP heap
allocations, \texttt{RNS-BLAS} accelerates dense block congruences in
parallel across blocks, and \texttt{f64}-preconditioned iterative
refinement avoids factoring the dense $n\times n$ Schur complement in
full 512-bit arithmetic at every Newton step.

\paragraph{Thermal KMS bounds: double-precision ORE performance and multiprecision scaling.}
Table~\ref{tab:bench_ore} benchmarks the finite-temperature KMS program
at $\beta=1$ on 32 cores in two stages. First, Table~\ref{tab:bench_ore}(a)
compares \sdpx{} in \texttt{f64} against \qics{}~\cite{He:2024qics} on
identical symmetry-reduced PSD and ordinary ORE inputs under a common
$10^{-8}$ audit tolerance. \sdpx{} is faster than \qics{} by factors of
about $5$--$60$ at every endpoint where both solvers pass the audit,
including the PSD-only $L=4$ problems, so the gap cannot be attributed
to the ORE kernels of Section~\ref{sec:schur_reductions} alone. At the same time, Table~\ref{tab:bench_ore}(a)
exposes the rapid onset of double-precision breakdown for nonsymmetric
matrix-logarithm barriers: while both endpoints converge through $L=5$
($r_{\rm ORE}=2$), upper-bound solves fail the $10^{-8}$ audit for
$L\geq6$, and neither solver recovers a complete interval by
$L=8$.\footnote{At $L=4$, symmetry reduction leaves only PSD blocks. At
$L=8$ on the common formulation, \sdpx{} passes the $10^{-8}$ audit on
the lower bound alone, while neither solver certifies the upper bound.}

\begin{table}[!htbp]
\centering\small
\setlength{\tabcolsep}{3pt}
\begin{tabular*}{\linewidth}{@{\extracolsep{\fill}}rrrrrrr@{}}
\toprule
\multicolumn{7}{@{}l}{\rlap{(a) Double precision, common formulation. Median solve times (ms)}}\\
\addlinespace
& & & \multicolumn{2}{c}{Lower bound} & \multicolumn{2}{c}{Upper bound}\\
\cmidrule(lr){4-5}\cmidrule(l){6-7}
$L$ & $n$ & $r_{\rm ORE}$ & \sdpx{} & \qics{} & \sdpx{} & \qics{}\\
\midrule
4 & 4 & --- & 2.31 & 58.45 & 27.14 & 134.61\\
5 & 4 & 2 & 5.56 & 326.28 & 7.74 & 245.39\\
6 & 13 & 2 & 8.06 & 283.62 & --- & ---\\
7 & 13 & 5 & 99.69 & 880.42 & --- & ---\\
\midrule
\end{tabular*}
\par\nointerlineskip
\begin{tabular*}{\linewidth}{@{\extracolsep{\fill}}rrrrrrr@{}}
\addlinespace
\multicolumn{7}{@{}l}{\rlap{(b) Native \sdpx{} formulation. Numerical bounds and total solve times (s)}}\\
\addlinespace
$L$ & $n$ & Lower bound & Upper bound & Width & 256 bits & 512 bits\\
\midrule
7 & 10 & 2.032152525 & 2.232554260 & 0.20040 & 0.67 & 0.94\\
8 & 14 & 2.032152597 & 2.209775945 & 0.17762 & 1.74 & 3.06\\
9 & 39 & 2.058214434 & 2.133880875 & 0.07567 & 8.15 & 12.61\\
10 & 48 & 2.058214434 & 2.133880875 & 0.07567 & 10.94 & 16.30\\
11 & 151 & 2.075325662 & 2.101951176 & 0.02663 & 156.06 & 271.92\\
\bottomrule
\end{tabular*}
\caption{Thermal energy bounds for the ungauged two-matrix model at
$m=\lambda=\beta=1$, with 32 physical cores allocated per run.
(a) Double-precision comparison using identical PSD and ORE constraints.
Here $n$ is the number of optimization variables and $r_{\rm ORE}$ is
the largest ORE block order. Times are in milliseconds and report
the median of three runs after warm-up. We omit timings unless both
solvers satisfy the common acceptance criteria in all three runs.
(b) High-precision results using the native \sdpx{} formulation with
additional recession-direction reductions. Times are in seconds and
include both endpoints. The numerical bounds on $\langle H\rangle_\beta/N^2$
agree at 256 and 512 bits to the digits shown.}
\label{tab:bench_ore}
\end{table}

To push to higher truncations ($7\leq L\leq11$), Table~\ref{tab:bench_ore}(b)
uses the native \sdpx{} formulation---which additionally projects out
common boundary recession directions of the ORE blocks---together with
elevated working precision.\footnote{At $L=7$, recession projection
reduces $n$ from $13$ to $10$ and restores double-precision convergence
on both endpoints, but \texttt{f64} again fails on both endpoints at
$L=8$. Under tightened multiprecision tolerances ($\epsilon_{\rm feas}=10^{-24}$,
$\epsilon_{\rm gap}=10^{-18}$), $p=128$ passes on only four of the ten
endpoints across $7\leq L\leq11$.} Whereas \texttt{f64} and $p=128$
stall as $L$ grows, $p=256$ and $p=512$ converge across all ten endpoint
problems with identical iteration counts and agree to all displayed digits,
shrinking the allowed thermal energy bracket by $7.5\times$ between
$L=7$ and $L=11$ while incurring less than a twofold runtime overhead
from 256 to 512 bits.

\FloatBarrier
\subsection{Plaquette bounds in three-dimensional \texorpdfstring{$\mathrm{SU}(2)$}{SU(2)} lattice gauge theory}
\label{sec:bench_lym}

Whereas Sections~\ref{sec:bench_socp} and~\ref{sec:bench_osc} focused on
multiprecision arithmetic, we
now test the large-scale double-precision performance of \sdpx{} on the
lattice Yang--Mills bootstrap~\cite{Anderson:2016rcw,Kazakov:2022xuh,Kazakov:2024ald,Guo:2025su3}.
Consider pure $\mathrm{SU}(2)$ gauge theory on a three-dimensional cubic
lattice, with link matrices $U_\ell\in\mathrm{SU}(2)$ ($U_{-\ell}=U_\ell^\dagger$),
ordered path products $U_C=\prod_{\ell\in C}U_\ell$, and Wilson action
\begin{equation}
 S_W=-\frac{\beta}{2}\sum_p\operatorname{Re}\Tr U_p,\qquad
 W(C)=\frac12\langle\Tr U_C\rangle,
 \label{eq:wilson_action}
\end{equation}
where $p$ runs over elementary plaquettes and we fix
$\beta=2$ throughout.\footnote{In the conventions of
Ref.~\cite{Kazakov:2024ald}, $\beta=2N^2/\lambda$, so $\beta=2$ for
$\mathrm{SU}(2)$ corresponds to $\lambda=4$.} Our objective is a rigorous
lower bound on the elementary plaquette expectation value $W(\Box)$.

\paragraph{Linear loop equations and conic SDP formulation.}
Varying a single link matrix $U_\ell\mapsto e^{i\epsilon^a\tau^a}U_\ell$
in the Euclidean path integral generates Makeenko--Migdal
(Schwinger--Dyson) loop equations that generically split a Wilson loop at
self-intersections into double-trace expectations---requiring either
large-$N$ factorization as in Section~\ref{sec:bench_osc} or an explicit
multi-trace hierarchy as in finite-$N$ $\mathrm{SU}(3)$ lattice gauge
theory~\cite{Guo:2025su3}. Specific to $\mathrm{SU}(2)$ is the exact
trace identity $A+A^{-1}=(\Tr A)I$, which implies
\[
 \Tr A\,\Tr B=\Tr(AB)+\Tr(AB^{-1}),
 \qquad A,B\in\mathrm{SU}(2),
\]
so every double-trace contact recombines into single-trace Wilson loops
at finite $N=2$ without any convex relaxation~\cite{Kazakov:2024ald}.
Explicitly, varying the initial link $\ell$ of a closed walk $C=\ell R$
against~\eqref{eq:wilson_action} yields the exact linear homogeneous
identity
\[
\begin{aligned}
 \frac32 W(C)
 +\frac{\beta}{4}\sum_{p\ni\ell}\bigl[W(Cp)-W(Cp^{-1})\bigr]
 &+\sum_{R=R_1\ell R_2}\!\left[\frac12 W(C)+W(R_1R_2^{-1})\right]\\[4pt]
 &-\sum_{R=R_1\ell^{-1}R_2}\!\left[\frac12 W(C)+W(\ell R_1\ell^{-1}R_2^{-1})\right]
 = 0,
\end{aligned}
\]
where $p\ni\ell$ runs over the $2(D-1)=4$ plaquettes $p=\ell\tilde p$
starting with $\ell$, and the last two sums run over additional forward or reverse
traversals of the same geometric link along $R$.

At loop-length cutoff $L$, we retain closed loops of length at most $L$,
identify loops equivalent under lattice translations, the cubic point
group $B_3$, and path reversal, and eliminate all rational
Schwinger--Dyson equations over $\mathbb{Q}$ to obtain $n$ independent
loop variables $x\in\R^n$, in terms of which $W(\Box;x)$ is affine
linear.\footnote{Although basis paths are non-backtracking, we also vary
links at the tips of backtracking segments before canceling adjacent
inverse links $U_\ell U_{-\ell}=I$, generating additional independent
linear loop equations.} Positivity is enforced through two families of
Hermitian inner products on paths of length at most $L/2$:
\begin{itemize}
\item \emph{Endpoint Gram positivity.} Grouping
non-backtracking walks from the origin by their cubic-inequivalent
endpoints $\mathbf{x}$ ($0\leq x_1\leq x_2\leq x_3$) into sets
$\mathcal P_{\mathbf{x}}^{(L)}$ gives~\eqref{eq:wilson_gram},
\[
 \cM^{(\mathbf{x})}(x)
 =\bigl[W(\gamma_i^{-1}\gamma_j)\bigr]_{
       \gamma_i,\gamma_j\in\mathcal P_{\mathbf{x}}^{(L)}}
 \succeq 0.
\]
\item \emph{Osterwalder--Schrader reflection positivity.}
Across each site, link, or diagonal reflection plane
$\pi$~\cite{Kazakov:2024ald}, grouping paths confined to one half-space
by their shared boundary endpoints (with connecting links of length~$1$
and half-paths of length $\leq L/2-1$ for link reflections) gives
\[
 \cM^{(\pi)}(x)
 =\bigl[W(\gamma_i^{-1}\Theta_\pi\gamma_j)\bigr]_{ij}
 \succeq 0,
\]
where $\Theta_\pi$ reflects a path across $\pi$.
\end{itemize}
Decomposing each $\cM^{(\mathbf{x})}$ and $\cM^{(\pi)}$ into irreducible
representations of its stabilizer subgroup in $B_3$~\eqref{eq:symmetry_blocks}
and removing common null directions over
$\mathbb{Q}$~\eqref{eq:facial_projection} casts $\min_{x\in\R^n} W(\Box;x)$
into the standard multi-block SDP~\eqref{eq:conic_primal} on
$\cK=\prod_{j=1}^{N_{\rm PSD}}\bS_+^{r_j}$ with
$m=\sum_j r_j(r_j+1)/2$ scalar rows. Because three-dimensional
non-backtracking walks of length $k$ grow as $6\times 5^{k-1}$, each
step of two in $L$ expands $(n,m)$ by more than an order of magnitude
(Table~\ref{tab:bench_sdp_su2}(a)).\footnote{For instance, the endpoint
$\mathbf{x}=(0,1,2)$ grows from $50$ paths at $L=12$ to $915$ paths at
$L=14$, whose stabilizer splits into two PSD blocks of orders $510$ and
$405$ accounting for roughly $30\%$ of all scalar rows at $L=14$.}

\begin{table}[!htbp]
\centering\small
\setlength{\tabcolsep}{3pt}
\begin{tabular*}{\linewidth}{@{\extracolsep{\fill}}rrrrrr@{}}
\toprule
\multicolumn{6}{@{}l}{\rlap{(a) Reduced SDP dimensions}}\\
\addlinespace
$L$ & $N_{\rm end}$ & $n$ & $m$ & $N_{\rm PSD}$ & $r_{\max}$\\
\midrule
12 & 21 & 1\,619 & 39\,596 & 96 & 90\\
14 & 29 & 24\,470 & 711\,429 & 116 & 510\\
16 & 39 & 427\,669 & 14\,676\,314 & 138 & 1\,830\\
\midrule
\end{tabular*}
\par\nointerlineskip
\begin{tabular*}{\linewidth}{@{\extracolsep{\fill}}rrrrrr@{}}
\addlinespace
\multicolumn{6}{@{}l}{\rlap{(b) Plaquette lower bounds and solver performance}}\\
\addlinespace
& & \multicolumn{2}{c}{Solve time (s)} & \multicolumn{2}{c}{Peak RSS (GiB)}\\
\cmidrule(lr){3-4}\cmidrule(l){5-6}
$L$ & $W_{\min}^{(L)}$ & \sdpx{} & \mosek{} & \sdpx{} & \mosek{}\\
\midrule
12 & 0.3828067 & 4.73 & 4.03 & 1.53 & 1.69\\
14 & 0.3843988 & 587.06 & 513.13 & 11.06 & 164.77\\
\bottomrule
\end{tabular*}
\caption{Plaquette bounds in three-dimensional $\mathrm{SU}(2)$
lattice gauge theory at $\beta=2$ with all inequivalent endpoint
sectors. (a) $N_{\rm end}$ counts nontrivial Gram sectors up to
cubic symmetry, $n$ and $m$ count variables and scalar rows, and
$N_{\rm PSD}$ and $r_{\max}$ give the number of PSD blocks and
the largest block order. (b) Numerical lower bounds and measurements
from one successful double-precision run per solver and cutoff on
64 physical cores. Solve times exclude model generation, input
conversion and independent checks. Peak RSS is measured over the
solver process lifetime. Neither solver completed the $L=16$ run.}
\label{tab:bench_sdp_su2}
\end{table}

\paragraph{Double-precision performance and memory scaling.}
Table~\ref{tab:bench_sdp_su2}(b) compares \sdpx{} against
\mosek{}~11.2.2~\cite{mosek} in \texttt{f64} on 64 physical cores using
identical reduced SDPs under a common $10^{-7}$ audit tolerance. At both
$L=12$ and $L=14$, the two solvers reconstruct identical eliminated loop
hierarchies to within $3.5\times10^{-9}$ on $W(\Box)$, and \mosek{} is faster
by $13\text{--}15\%$ of the \sdpx{} solve time.

The decisive architectural difference emerges in memory footprint at
$L=14$ ($n=24\,470$, $m=711\,429$, $r_{\max}=510$): \sdpx{} completes in
$11.06$\,GiB peak RSS, whereas \mosek{} requires $164.77$\,GiB---nearly
$15\times$ more memory.\footnote{The initial \mosek{} run at $L=14$
aborted under a $236$\,GiB virtual address-space cap and succeeded upon
rerunning under a $220$\,GiB resident-memory cap on the same processor
model (Appendix~\ref{app:repro}).} In \sdpx{}'s condensed KKT engine
(Sections~\ref{sec:schur_reductions}--\ref{sec:arith_rns}), per-block
congruences $A_j^\top H_j^{-1} A_j$ stream directly into a single dense
$n\times n$ symmetric Schur matrix ($\simeq4.5$\,GiB in \texttt{f64} at
$L=14$) that is factored in place by \texttt{LAPACK} Cholesky, so the
workspace is dominated by this one matrix; we have not inspected the
internal workspace of \mosek{}. At $L=16$ ($n=427\,669$), a dense
$n\times n$ Schur complement alone would occupy about $1.5$\,TB, far
above the $236$\,GiB per-process cap, consistent with the failure of
\sdpx{}; \mosek{} also did not complete.

\subsection{Conformal bounds in the three-dimensional Ising model}
\label{sec:bench_pmp}

Finally, we benchmark factored sampled polynomial matrix programs (PMPs)
in the three-dimensional Ising conformal field theory, letting $\sigma$
and $\epsilon$ denote the lowest-dimension $\mathbb{Z}_2$-odd and
nonidentity $\mathbb{Z}_2$-even scalar primaries. Crossing symmetry and
unitarity of the mixed four-point correlator
system~\cite{Kos:2014bka,Kos:2016ysd}
\[
  \langle\sigma\sigma\sigma\sigma\rangle,\qquad
  \langle\sigma\sigma\epsilon\epsilon\rangle,\qquad
  \langle\epsilon\epsilon\epsilon\epsilon\rangle
\]
carve out rigorous bounds on $(\Delta_\sigma,\Delta_\epsilon)$, which we
use to examine two computational regimes: (i) at derivative order
$\Lambda=27$ with fixed OPE ratio
$r=\lambda_{\epsilon\epsilon\epsilon}/\lambda_{\sigma\sigma\epsilon}$, we
compare minimum working-precision requirements, memory footprint, and
single-node parallel scaling (8--128 cores) between \sdpx{} and
\sdpb{}~\cite{Simmons-Duffin:2015qma,Landry:2019qug}; and (ii) at
$\Lambda=19$ with $r$ free, we trace the boundary of the Ising island via
the $\Sigma$-navigator~\cite{Reehorst:2021ykw} to benchmark warm starts
when the entire constraint operator $A(p)$ changes at every step.

\paragraph{Mixed-correlator crossing equations and sampled SOS SDP formulation.}
The five independent crossing equations take the compact vector
form~\cite{Kos:2014bka,Kos:2016ysd}
\begin{equation}
  \vec V_{\mathbf 1}
  +\sum_{\cO^+\ne\mathbf 1}
  \boldsymbol{\lambda}_{\cO}^{\top}
  \vec V_{+,\Delta,\ell}
  \boldsymbol{\lambda}_{\cO}
  +\sum_{\cO^-}
  \lambda_{\sigma\epsilon\cO}^{2}
  \vec V_{-,\Delta,\ell}
  =0,
  \label{eq:ising_crossing}
\end{equation}
where $\cO^\pm$ denote $\mathbb{Z}_2$-even and $\mathbb{Z}_2$-odd
primaries, $\boldsymbol{\lambda}_{\cO}=(\lambda_{\sigma\sigma\cO},\lambda_{\epsilon\epsilon\cO})^\top$,
each component of $\vec V_+$ is a symmetric $2\times2$ matrix, and each
component of $\vec V_-$ is a scalar. Expanding~\eqref{eq:ising_crossing}
in derivatives around the crossing-symmetric point $z=\bar z=1/2$ through
total order $\Lambda$ produces $N$ scalar sum rules. Imposing the scalar
gaps
\[
  \Delta_{\sigma'}\geq 3,\qquad
  \Delta_{\epsilon'}\geq 3
\]
isolates $\sigma$ and $\epsilon$ as the sole relevant nonidentity
scalars, and permutation symmetry
$\lambda_{\sigma\epsilon\sigma}=\lambda_{\sigma\sigma\epsilon}$ combines
their contributions into a single quadratic form
$\boldsymbol{\lambda}_\epsilon^\top\vec M_{\rm iso}\boldsymbol{\lambda}_\epsilon$
with
\begin{equation}
  \vec M_{\rm iso}
  =\vec V_{+,\Delta_\epsilon,0}
  +\begin{pmatrix}
    \vec V_{-,\Delta_\sigma,0} & 0\\
    0 & 0
  \end{pmatrix}.
  \label{eq:ising_iso}
\end{equation}

Applying a linear functional $\alpha\in\R^N$ to~\eqref{eq:ising_crossing}
and approximating conformal-block derivatives in each continuous spin and
$\mathbb{Z}_2$ sector $j$ ($\Delta\geq\Delta_j^{\min}$, with
$\Delta_j^{\min}=3$ for scalars and $\ell+1$ for $\ell\geq1$) by a
positive prefactor $\chi_j(\Delta)>0$ times an $m_j\times m_j$ polynomial
matrix $M_j(\xi;\alpha)$ of degree $d_j$ in $\xi=\Delta-\Delta_j^{\min}\geq0$
($m_j=2$ for $\cO^+$, $m_j=1$ for $\cO^-$) reduces continuous spectral
positivity to
\[
  \alpha\bigl(\vec V_{\pm,\Delta_j^{\min}+\xi,\ell}\bigr)
  \approx \chi_j(\Delta_j^{\min}+\xi)\,M_j(\xi;\alpha)\succeq 0
  \qquad (\xi\geq 0).
\]
Fixing one functional component via a linear normalization leaves
$n=N-1$ free functional variables $x\in\R^{N-1}$, and matching the
sum-of-squares decomposition~\eqref{eq:pmp_sos} at $d_j+1$ sample nodes
$\xi_{j,0},\ldots,\xi_{j,d_j}\geq0$ yields the factored sampled conic SDP:
\[
  M_j(\xi_{j,k};x)
  =\sum_{a=0,1}\xi_{j,k}^a
   \bigl(I_{m_j}\otimes v_{j,a}(\xi_{j,k})\bigr)^\top
   Y_{j,a}
   \bigl(I_{m_j}\otimes v_{j,a}(\xi_{j,k})\bigr),
  \qquad Y_{j,a}\succeq 0,
\]
whose rank-one outer-product structure in the prefactor-orthogonalized
basis $v_{j,a}(\xi_{j,k})$ is contracted directly into the $(N-1)\times(N-1)$
Schur complement without forming dense intermediate constraint matrices
(Section~\ref{sec:schur_reductions}).

\paragraph{Exclusion at fixed dimensions (M27).}
Our first benchmark, M27, tests exclusion feasibility at derivative order
$\Lambda=27$ ($N=5\times105=525$, $n=524$) at the external point
\[
  (\Delta_\sigma,\Delta_\epsilon)=(0.5181489,1.415)
\]
with fixed OPE ratio
$r=\lambda_{\epsilon\epsilon\epsilon}/\lambda_{\sigma\sigma\epsilon}=1.456889$.
Fixing $r$ pins the direction of $\boldsymbol{\lambda}_\epsilon$,
projecting the isolated $2\times2$ block~\eqref{eq:ising_iso} (after
restoring the respective conformal-block prefactors) onto a single scalar
inequality~\cite{Kos:2016ysd},
\begin{equation}
  \widehat v_r^\top\alpha(\vec M_{\rm iso})\widehat v_r\geq0,
  \qquad
  \widehat v_r=\frac{1}{\sqrt{1+r^2}}
  \begin{pmatrix}1\\r\end{pmatrix}.
  \label{eq:ising_projection}
\end{equation}
Retaining $77$ spins ($39$ even; Appendix~\ref{app:repro}) yields $39$
even-spin $2\times2$ blocks, $77$ $\mathbb{Z}_2$-odd scalar blocks, and
the isolated scalar inequality~\eqref{eq:ising_projection} ($117$ blocks
in total). Setting a zero objective with normalization
\[
  \alpha(\vec V_{\mathbf 1})=1
\]
turns exclusion into conic feasibility: any feasible functional $\alpha$
contradicts~\eqref{eq:ising_crossing} and rigorously excludes the point
under the stated gaps and truncation.\footnote{The benchmark point was
selected in a preliminary check where both solvers reproduced exclusion
at 512 bits on two separate nodes; preliminary runs are excluded from
timing comparisons.}

\input{ising_performance}

\paragraph{Tracing the Ising island via the $\Sigma$-navigator.}
At derivative order $\Lambda=19$ ($N=275$, $n=274$), we leave the OPE
ratio $r$ free~\cite{Kos:2014bka,Kos:2016ysd}, replacing the scalar
projection~\eqref{eq:ising_projection} by the full $2\times2$ matrix
positivity constraint
\[
  \alpha(\vec M_{\rm iso})\succeq0.
\]
To locate the allowed island and trace its boundary in
$p=(\Delta_\sigma,\Delta_\epsilon)$, we evaluate the $\Sigma$-navigator
$\mathcal N(p)$~\cite{Reehorst:2021ykw} by solving a separate PMP at each
point $p$.\footnote{An alternative continuation approach,
skydiving~\cite{Liu:2023elz}, updates external parameters simultaneously
with interior-point iterations.} Deforming the identity vector
in~\eqref{eq:ising_crossing} according to
\[
  \vec V_{\mathbf 1}(p)\longrightarrow
  \vec V_{\mathbf 1}(p)-t\,\vec\Sigma(p),
\]
where $\vec\Sigma(p)$ is a positive weighted sum of sampled crossing
matrix traces with weights fixed at a reference point
(Appendix~\ref{app:repro}), defines $\mathcal N(p)$ as the minimal $t\in\R$
admitting positive semidefinite OPE data---or, by conic duality, the
optimal value of the bounded PMP
\begin{equation}
  \begin{aligned}
    \mathcal N(p)=\max_{\alpha}\quad&
      \alpha\bigl(\vec V_{\mathbf 1}(p)\bigr)\\
    \text{subject to}\quad&
      \alpha\bigl(\vec\Sigma(p)\bigr)=1,\\
    & \alpha\bigl(\vec M_{\rm iso}(p)\bigr)\succeq0,\qquad
      M_j(\xi;\alpha,p)\succeq0\quad (\forall\,j,\;\xi\geq0).
  \end{aligned}
  \label{eq:sigma_navigator}
\end{equation}
Points with $\mathcal N(p)>0$ are excluded (rescaling $\alpha/\mathcal N(p)$
restores unit identity normalization), $\mathcal N(p)<0$ marks the
allowed interior, and the zero contour
\[
  \mathcal N(\Delta_\sigma,\Delta_\epsilon)=0
\]
defines the island boundary, with $\nabla_p\mathcal N(p)$ obtained
directly from the primal-dual solution at each point.

\input{ising_navigator}

\section{Conclusions and Outlook}
\label{sec:conclusion}

We have presented \sdpx{}, an open-source, high-precision conic
optimization solver written in Rust for the numerical bootstrap. Across
effective field theory dispersion relations, nonperturbative $S$-matrix
partial waves, matrix quantum mechanics, lattice gauge theories,
conformal field theories, and finite-temperature equilibrium states,
bootstrap positivity axioms reduce to linear, second-order, positive
semidefinite, factored sampled polynomial matrix, and operator relative
entropy cones. Unifying all five cone families within a single
homogeneous primal--dual interior-point framework spanning hardware
\texttt{f64} through user-selected \texttt{MPFR} precision allows both cone
representation and working precision to match the structure and
conditioning of each physical problem.

Benchmarks against five established solvers---\mosek{}, \scone{},
\sdpaomp{}, \sdpb{}, and \qics{}---clarify where each architectural
choice matters. In the high-precision regime ($p\geq256$), \sdpx{}
converges at a lower working precision than \sdpb{}, is substantially
faster than \sdpb{}, \sdpaomp{} and large-truncation \scone{}, and uses
less peak memory than \sdpb{}. We attribute this to the combination of
cone-specific Schur reductions ($\mathrm{SO}(1,1)$ disc boosts and
two-row compression, explicit PSD congruences, low-rank PMP bilinear
contractions, and spectral ORE kernels) with \texttt{RNS-BLAS} and
\texttt{f64}-preconditioned iterative refinement, although we have not
isolated the individual contributions.
Where low precision suffices, specialized domain solvers such as \scone{}
remain faster at modest $S$-matrix truncations; in double precision,
\sdpx{} outperforms \mosek{} on all but the smallest tall-skinny
dispersive EFT linear programs, approaches \mosek{}'s runtime on large multi-block lattice
gauge SDPs at a fraction of peak memory, and accelerates thermal ORE
solves relative to \qics{} up to the onset of \texttt{f64} barrier
breakdown. Across multi-point bootstrap scans---adaptive constraint
refinement, rotating hyperplane scans, and operator-changing
$\Sigma$-navigator trajectories---in-memory problem updates paired with
centered-checkpoint warm starts substantially cut interior-point
iterations and cumulative solve times without sacrificing certified
accuracy.

\paragraph{Outlook.}
A natural direction for extending \sdpx{} is GPU acceleration of
high-precision interior-point linear algebra. Building on GPU conic
architectures such as \texttt{CuClarabel}~\cite{Chen:2024cuclarabel},
the residue-number-system arithmetic of Section~\ref{sec:arith_rns} maps
directly onto low-precision and integer GPU Tensor Cores following Ozaki
Scheme~II~\cite{Ozaki:2025scheme2}. Offloading independent modular matrix
products offers high throughput both for Gram-dominated Schur complement
assembly and for trailing-matrix updates in blocked multiprecision LU and
mixed-precision Cholesky
factorizations~\cite{Kouya:2026lu,Nakamae:2026cholesky}, provided residue
conversion and CPU--GPU transfer overheads are amortized across large
blocks.

\paragraph{Note on development.}
Much of the author's grounding in convex optimization comes from
Professor Stephen Boyd's 2023 lectures for Stanford's \emph{EE364A:
Convex Optimization~I}, and the author is grateful to him for making
them freely available. Development of the solver began in August~2026
with a Julia prototype, \texttt{SDPX.jl}~\cite{sdpx_jl}
(\url{https://github.com/yongjunx23-del/SDPX.jl}), originally intended
solely as a high-precision semidefinite programming solver---from which
the name \texttt{SDPX} originates. Encountering the operator relative
entropy cone in finite-temperature bootstrap problems motivated
broadening the design into a unified multi-cone framework, and the solver
was subsequently rewritten in Rust as \sdpx{}~\cite{sdpx_rs}, building on
the homogeneous interior-point architecture of
\clarabel{}~\cite{Goulart:2024clarabel} with C and Python interfaces.
The full source code, interfaces, and benchmark suite are available at
\url{https://github.com/yongjunx23-del/SDPX.rs} (release v1.0.0,
commit \texttt{7dc05f9}), with experimental settings documented in
\texttt{benchmarks/PAPER.md}.

\acknowledgments
The author thanks Gang Yang,
Tinghong Shen, Xizhe Liu, Laurentiu Rodina, Guorui Zhu, Anna Tokareva,
and Guangzhuo Peng for testing \sdpx{} on physics problems and providing
valuable feedback. The author also thanks Yuan Xin for sharing his
\qics{} implementation of the thermal bootstrap, and the developers of
\clarabel{} and \sdpb{} for making their open-source implementations
available. Numerical benchmarks were performed on the UCAS HIAS HPC
cluster.

During the development of \sdpx{}, the author made extensive use of
agentic AI tools---including \texttt{Codex}, \texttt{Claude},
\texttt{Antigravity}, and \texttt{Pi Agent}---to implement and refactor
the codebase, optimize numerical kernels, automate benchmark campaigns,
and assist in drafting and revising the manuscript. All mathematical
derivations, independent numerical audits (Section~\ref{sec:bench_protocol}
and Appendix~\ref{app:repro}), software, and reported results were
verified by and remain the sole responsibility of the author.

\clearpage
\appendix

\section{Solver Interfaces and Examples}
\label{app:interfaces}

\sdpx{} uses GMP and MPFR for multiprecision arithmetic and
BLAS/LAPACK for numerical linear algebra. From the repository root,
the following commands build the solver, the polynomial matrix program
(PMP) tools, and the shared library used by Python:
\begin{lstlisting}[language=bash]
cargo build --locked --release -p sdpx-solver -p sdpx-pmp -p sdpx-ffi
export PATH="$PWD/target/release:$PATH"
\end{lstlisting}
The default solver build supports \texttt{Float64} and MPFR arithmetic
at 128, 256, 512 and 1024 bits. Adding
\texttt{-{}-features all-precisions} enables MPFR precisions from
128 to 2048 bits in steps of 64.

\paragraph{Changing the objective in Python.}
To illustrate the objective scan in Section~\ref{sec:bench_socp},
consider a single unit disc. We wish to maximize $x_1+t x_2$ over
this disc. In the minimization convention of Section~\ref{sec:conic_duality},
we take $P=0$, $q=(-1,-t)^\top$ and choose $A$ and $b$ so that
\[
  b-Ax=(1,x_1,x_2)^\top\in\mathcal{Q}_3.
\]
The maximum is $\sqrt{1+t^2}$, giving a simple check on the sign and
normalization of the objective.

The Python wrapper calls the C interface declared in
\texttt{include/sdpx.h} (ABI~5). With presolve disabled, we can
update the objective on the same solver instance. The call to
\texttt{warm\_start\_from} then requests a starting iterate from
the preceding solve, as described in Section~\ref{sec:warm_starts}.
\begin{lstlisting}[language=Python]
from fractions import Fraction
from scipy.sparse import csc_matrix
from python.sdpx import Solver, SecondOrderCone, write_sdpxb

P = csc_matrix((2, 2))
A = csc_matrix([[0., 0.], [-1., 0.], [0., -1.]])
b = [1, 0, 0]
cones = [SecondOrderCone(3)]
q = [[-1, 0], [-1, -Fraction(3, 4)]]

with Solver(P, q[0], A, b, cones, precision_bits=256,
            presolve=False) as solver:
    for i, cost in enumerate(q):
        if i:
            solver.update(cost, b)
            solver.warm_start_from(solver)
        info = solver.solve()
        if info["status"] != "Solved":
            raise RuntimeError(info["status"])
        h = -solver.result_wire(as_fraction=True)["objective"]
        print(float(h))
        write_sdpxb(f"disc{i}.sdpxb", P, cost, A, b, cones,
                    precision_bits=256, wire_scalars=True)
\end{lstlisting}
For $t=0$ and $3/4$, the expected maxima are $1$ and $5/4$.
The call to \texttt{result\_wire} returns the stored MPFR objective
as an exact fraction. Only the displayed value is converted to
double precision. The accuracy of the optimum still depends on the
stopping tolerances.

\filbreak
\paragraph{Command-line solves and checkpoints.}
The two files written above contain the problem data, including the
sparse matrices in compressed sparse column format and the coefficients
at the chosen precision. The following commands repeat the scan in
separate processes.
\begin{lstlisting}[language=bash]
sdpx disc0.sdpxb --precision 256 --warm-checkpoint disc.ckpt \
    --output sol0.json
sdpx disc1.sdpxb --precision 256 --restart disc.ckpt \
    --output sol1.json
\end{lstlisting}
For a nearby problem, \texttt{-{}-warm-checkpoint} saves an earlier
interior iterate when available and otherwise saves the final iterate.
To resume an interrupted solve, use \texttt{-{}-checkpoint} to save
accepted iterates periodically and \texttt{-{}-restart} to read the
most recent one. The solver also accepts conic JSON input. For MPFR
calculations, supply noninteger coefficients as decimal strings.

\paragraph{Polynomial matrix programs.}
For a PMP in XML or JSON format, \texttt{sdpx-pmp2sdp} writes the
sampled blocks to a new directory. Separating conversion from the
solve allows the two stages to be timed independently, as in
Section~\ref{sec:bench_protocol}. For example, the following commands
use 512 bits for both stages.
\begin{lstlisting}[language=bash]
sdpx-pmp2sdp --input pmp.xml --output sampled \
    --precision 512 --threads 64
sdpx sampled --precision 512 --threads 64 \
    --settings benchmarks/pmp_ising3d/settings_ising3d.json \
    --output point.json
\end{lstlisting}
The settings file disables early feasibility termination, as in the
M27 comparison. In an exclusion scan, setting
\texttt{find\_dual\_feasible} to \texttt{true} allows the solver
to return \texttt{DualFeasible} before optimality.
The separate command \texttt{sdpx-bootstrap certify} checks
a candidate exclusion functional by correcting the Gram matrices
and testing their positivity at working precision
(Section~\ref{sec:verification}). For an extremal solution,
\texttt{sdpx-bootstrap spectrum} searches for zeros of the functional.

For distributed solves, launch \texttt{sdpx} under MPI with the
sampled directory accessible to all ranks. The option
\texttt{-{}-threads} specifies the number of workers per rank.
The \sdpx{} scaling measurements in Section~\ref{sec:bench_pmp}
use a single process on one node.

\clearpage
\section{Benchmark Settings and Reproducibility}
\label{app:repro}

Table~\ref{tab:benchmark_settings} gives the working precisions and
acceptance tolerances for the comparisons in Section~\ref{sec:benchmarks},
following the timing and memory conventions of
Section~\ref{sec:bench_protocol}. All solver code, benchmark drivers, and
reproduction instructions correspond to \sdpx{} release v1.0.0
(commit \texttt{7dc05f9})~\cite{sdpx_rs}, whose solver and arithmetic
source code is identical to commit \texttt{8a03552} used for the timed
runs (see \path{benchmarks/PAPER.md}; the
standalone examples in \texttt{benchmarks/} differ from
Table~\ref{tab:bench_lp_eft} in fixing rather than eliminating $g_3$ and
from Table~\ref{tab:bench_pmp_prec} in choosing
$\Delta_\epsilon=1.412625$ with a free OPE ratio).

\begin{table}[!htbp]
\centering\small
\setlength{\tabcolsep}{3pt}
\renewcommand{\arraystretch}{1.1}
\begin{tabular*}{\linewidth}{@{\extracolsep{\fill}}lrrrr@{}}
\toprule
Benchmark & Cores & $p$ (bits) & $\epsilon_{\rm feas}$ &
$\epsilon_{\rm gap}$ \\
\midrule
Gravitational EFT & 1 & 53 & $10^{-8}$ & $10^{-8}$ \\
\addlinespace[3pt]
Scalar scattering & 64 & 128 & $10^{-16}$ & $10^{-12}$ \\
                  & 64 & 256 & $10^{-35}$ & $10^{-12}$ \\
                  & 64 & 512 & $10^{-45}$ & $10^{-12}$ \\
\addlinespace[3pt]
Two matrices, ground state & 32 & 512 & $10^{-12}$ & $10^{-12}$ \\
Thermal, both formulations & 32 & 53 & $10^{-8}$ & $10^{-8}$ \\
Thermal, native formulation & 32 & $128,\,256,\,512$ & $10^{-24}$ & $10^{-18}$ \\
\addlinespace[3pt]
Lattice $\mathrm{SU}(2)$, $L=12,14$ & 64 & 53 & $10^{-7}$ & $10^{-7}$ \\
\addlinespace[3pt]
M27, precision scan & 64 & $128$--$768$, $1024$ & $10^{-30}$ & $10^{-30}$ \\
M27, scaling & $8$--$128$ & 1024 & $10^{-30}$ & $10^{-30}$ \\
Ising navigator & 64 & 512 & $10^{-26}$ & $10^{-16}$ \\
\bottomrule
\end{tabular*}
\caption{Settings for the benchmarks in Section~\ref{sec:benchmarks}.
Each run uses the indicated number of physical cores on one node.
The working precision $p$ applies to \sdpx{} and, in matched
comparisons, to the reference solver. \scone{} selects its working
precision automatically. In~\eqref{eq:benchmark_audit}
we set $\epsilon_{\rm abs}=\epsilon_{\rm rel}=\epsilon_{\rm gap}$.
The M27 rows give the solvers' own error and gap thresholds.
The precision scan uses steps of 64 bits through 768 bits, followed
by 1024 bits. The scaling study doubles the core count at each step.}
\label{tab:benchmark_settings}
\end{table}

\paragraph{Stopping tests and independent checks.}
For a fixed conic input, the native \sdpx{} benchmark driver divides
the Euclidean norms of the primal and dual residuals by $\max(1,\|b\|_\infty)$
and $\max(1,\|q\|_\infty)$, respectively. To allow for the separate
complementarity check, it divides both internal gap tolerances by
$4(1+\widehat\nu)$, where $\widehat\nu$ bounds $\nu$ in~\eqref{eq:ipm_mu}
from above by assigning $3r$ to each reduced entropy block. We apply~\eqref{eq:benchmark_audit} at the tolerances
in Table~\ref{tab:benchmark_settings}, before restoring any additive
constant in the objective.\footnote{A separate single-thread
validation of build \texttt{8a03552} (solver-identical to release
\texttt{7dc05f9}) on UCAS HIAS comprised 53 solves, including replays.
All passed~\eqref{eq:benchmark_audit}
at the validation tolerances. We exclude these runs from the
performance comparisons.}

The native driver records model preparation, the solver call and
the independent check as \texttt{prep\_s}, \texttt{solve\_s} and
\texttt{audit\_s}. It measures \texttt{total\_s} directly because
input generation and loading can overlap. For exported inputs,
the companion \texttt{.bench.json} file records the input digest,
precision, objective sign and offset.

\paragraph{Gravitational EFT.}
For Table~\ref{tab:bench_lp_eft} we set $M=8\pi G_N=1$ and minimize
$15x_0/2$ subject to $2\alpha_x[1]=1$, $\alpha_x[p^2]=0$ and
the positivity constraints of Section~\ref{sec:bench_lp}. The second
equality eliminates the contribution of $g_3$. The general
\texttt{lp\_eft} example fixes $g_3$ when bounding $g_2$.
For each $J=2,4,\ldots,24$ we take
\[
  M^2/m_i^2=\cos^2\!\left(\frac{i\pi}{2N_m}\right),
  \qquad 0\leq i<N_m,\qquad N_m=6\,144\times 2^j,\quad j=0,1,2,3.
\]
One spin-zero row, 81 equally spaced samples on $0\leq bM\leq28$
and 79 tail inequalities give $12N_m+161$ inequalities in total.
We generate the finest mass grid in binary128 arithmetic with
84-point Gauss--Legendre quadrature, divide each finite-mass row
by its largest absolute coefficient and round to binary64. We
subsample these rows for the three coarser grids.

Both C interfaces receive identical arrays and use a limit of 200
iterations. We use the condensed KKT system in \sdpx{} and the
interior-point optimizer in \mosek{}~11.2.2 with basis identification
disabled. After one warm-up per solver, we time \texttt{sdpx\_solve}
and \texttt{MSK\_optimizetrm} in six pairs. Each solver runs first
three times. We report the median for each solver.

For Figure~\ref{fig:eft_dispersion} we start at $N_m=6\,144$.
We bracket zeros of $F'_x(k)$ on 2\,560 subintervals of $[0,28]$
and refine the minima by the secant method. We add a row if its
slack falls below $-10^{-8}$ after the same row normalization.
The two additions occur at $k\simeq20.03781073$ and $20.01164863$,
in that order. We replay this sequence six times. The figure shows
the median cumulative solve time, including the shared initial cold
solve and excluding the search for violations. We evaluate
the residuals, gap and complementarity in exact rational arithmetic
on the stored binary data for both the table and the figure.

\paragraph{Scalar scattering.}
For Table~\ref{tab:bench_socp_rho} we use the original monomial
basis and the 300 energies of Section~\ref{sec:bench_socp}.
With $\ell_{\max}=3L_{\rm cut}$, each panel in $w=\sqrt{4-t}$
uses $\max(96,\ell_{\max}+64)$ Gauss--Legendre nodes. We evaluate
the integrals at $768+16\ell_{\max}$ bits, rounded up to a multiple
of 64, and retain 768 bits for the input and the independent checks
of the original unitarity discs, residuals, gap and complementarity.

For \scone{}~0.2.0~\cite{Guerrieri:2026scone} we use automatic
working precision and 512 bits for the data and certificates.
Since \scone{} divides the interval width by $|L|+|U|$, we set
\texttt{gap} to $4.999\times10^{-13}$. For each interval $[L,U]$
we check that
\[
  U-L\leq10^{-12}\max\{1,\min(|L|,|U|)\}
\]
and that the 512-bit \sdpx{} objective lies in the interval.

We time each configuration once. The \sdpx{} timer covers
\texttt{sdpx\_solve} after packing and preparation. The \scone{}
timer excludes input, preconditioning and final checks and includes
the restart at $N_{\max}=60$. The peak RSS of \sdpx{} includes the
high-precision input. In Figure~\ref{fig:warm_start_scan}, we keep
the 3\,900 discs at $N_{\max}=28$ fixed and solve at 256 bits for
$\theta=0^\circ,3^\circ,\ldots,15^\circ$. Both totals include the
first cold solve and all preparation, objective updates and iterate
transfers. They exclude common input generation, packing and checks.

\paragraph{Two-matrix model.}
At $m=\lambda=1$ we first obtain independent bounds $e_-\leq e\leq e_+$
on the energy density. For the ground state we use an oscillator
comparison and a Gaussian variational state. At $\beta=1$ we bound
the derivative of the concave function $-N^{-2}\log Z_\beta$ by
secants. We round the bounds outwards. For a Gram matrix $G$ of
operators of weight at most $\lfloor(L-4)/2\rfloor$, we form
$(e-e_-)G$ and $(e_+-e)G$ before lifting the trace products
as in~\eqref{eq:trace_lift}. We impose positivity on both lifted
matrices. The weight restriction allows for the quartic interaction.

For Table~\ref{tab:bench_sdp_osc} we convert the same packed
triangles to sparse SDPA format for the GMP build of
\sdpaomp{}~\cite{Zheng:sdpa_omp}, with \texttt{epsilonStar} and
\texttt{epsilonDash} set to $10^{-13}$. We sum the lower and upper
endpoint times, measuring the \sdpx{} solver call and the \sdpaomp{}
main loop. We check the \sdpaomp{} solutions with 108 decimal
digits of precision and obtain the \sdpx{} rational dual certificates
separately with \texttt{-{}-certify}.

Table~\ref{tab:bench_ore}(a) uses a common PSD and ORE formulation.
For \qics{}~1.1.3~\cite{He:2024qics} we expand the packed triangles
isometrically, request an internal tolerance of $10^{-9}$ and
restore the original row scaling of the slack before checking both
solvers at $10^{-8}$. We time the \sdpx{} solver call and
\texttt{solver.solve()} in \qics{} after model and solver
construction. After one warm-up per solver
we alternate the order of three paired trials in fresh processes
with a shared compilation cache. We report the median separately
for each endpoint for which both solvers pass all three trials.

In Table~\ref{tab:bench_ore}(b) the native formulation projects out
common recession directions along the boundary of the ORE blocks. At $L=7$ this
reduces the number of variables from 13 to 10. The largest ordinary ORE
block has order 15, so none of these runs uses the matrix-free
Hessian products of Section~\ref{sec:schur_reductions}. The
double-precision checks use the same tolerances as in panel~(a). For the multiprecision runs we use a maximum
step fraction of $0.95$, a centering floor of $0.2$ and no
fixed-$\tau$ phase. We solve once per endpoint and precision at
$L=7,\ldots,11$. Four of the ten endpoints pass at 128 bits.
We report the sum of both solve times at 256 and 512 bits, where
both endpoints pass at every truncation. These bounds have
numerical checks only.

\paragraph{Lattice gauge theory.}
For Table~\ref{tab:bench_sdp_su2} we retain all inequivalent
endpoint sectors, including the reflection-positivity constraints,
and eliminate the loop equations before solving. We use the
condensed KKT system with a maximum step fraction of $0.99$ in
\sdpx{}. At $L=12,14$ we time one successful \sdpx{} solver call
and one \mosek{}~11.2.2 call to \texttt{task.optimize()} per
cutoff. We reconstruct the eliminated loops and check the original
equations outside the timed interval.

At $L=14$ the initial \mosek{} run exhausted its 236\,GiB virtual
address-space allowance. We repeated the run with the same input,
tolerances and processor model under a 220\,GiB resident-memory
limit. At $L=16$ neither solver completed the separate memory test
under a 236\,GiB address-space limit per process. We report only
the dimensions at this cutoff.

\paragraph{Ising exclusion at fixed dimensions.}
For Table~\ref{tab:bench_pmp_prec} and Figure~\ref{fig:ising_m27}
we use a single XML file generated at 1216 bits
(SHA-256 prefix \texttt{002e076c5e96}) at
$(\Delta_\sigma,\Delta_\epsilon)=(0.5181489,1.415)$ with
$\Lambda=27$ and $k_{\max}=40$. We retain spins 0 through 64 and
the pairs $(67,68),(71,72),\ldots,(87,88)$. Fixing $r=1.456889$
in~\eqref{eq:ising_projection} gives 39 matrix and 78 scalar blocks
(whereas the standalone public XML example sets
$\Delta_\epsilon=1.412625$ with $r$ free, giving 40 matrix and 77 scalar
blocks). The intermediate precisions in Table~\ref{tab:bench_pmp_prec}
require the \texttt{all-precisions} feature described in
Appendix~\ref{app:interfaces}.

At each precision, \texttt{sdpx-pmp2sdp} and
\texttt{pmp2sdp} read the same XML sampling data and use their
respective defaults for the bilinear basis. We use one \sdpx{}
worker or one \sdpb{}~\cite{Landry:2019qug} MPI rank per physical
core. The \sdpb{} build reports \texttt{67ebd53-dirty}. For $c$
cores we allow 500 iterations and $5\,400\max(1,64/c)$ seconds.
We disable early feasibility termination and require the reported
primal error, dual error and duality gap each to fall below $10^{-30}$.

We time conversion separately. The solve interval includes loading
the sampled SDP, writing the solution and any periodic \sdpb{}
checkpoints. We disable the final checkpoint. Over this interval
we sample the sum of the resident sizes of all processes in the
solver process tree once per second and report its maximum (which counts
per-rank resident pages across the MPI ranks of \sdpb{} versus a single
shared-memory process in \sdpx{}).

\paragraph{Ising navigator.}
In Figure~\ref{fig:ising_island} the OPE ratio is free. We use
$\Lambda=19$, $k_{\max}=20$ and $\ell_{\max}=24$. To construct
$\vec\Sigma(p)$ in~\eqref{eq:sigma_navigator}, we sample each
continuous sector at $\Delta=\Delta_j^{\min}+\delta_k$ with
\[
  \delta_k\in\{0.03,\,0.15,\,0.5,\,1.2,\,2.5,\,4.5,\,7.5,\,12,\,18,\,26\}.
\]
We include the full isolated matrix~\eqref{eq:ising_iso} once.
The samples determine the normalization only. We impose positivity
over the full half-line in each continuous sector.

Let $\vec B_i(p)$ be the componentwise trace of the sampled crossing
matrix including the block prefactor. At $p_0=(0.51775,1.40940)$
we choose positive weights in binary64 arithmetic according to
\[
  \vec\Sigma(p)=\sum_i w_i\vec B_i(p),\qquad
  w_i\propto\frac{[4(3-2\sqrt{2})]^{\Delta_i}}
                     {\|\vec B_i(p_0)\|_\infty}.
\]
We use a numerator of one for the isolated matrix, fix the scale by
$\|\vec\Sigma(p_0)\|_\infty=\|\vec V_{\mathbf 1}(p_0)\|_\infty$
and keep the weights fixed along the trajectory.

For the BFGS search and contour trace in Figure~\ref{fig:ising_island}(a)
we write $\delta p=J_u\,\delta u$, where
\[
 J_u=\bigl(s_\parallel e_1,\ s_\perp e_2\bigr),\qquad
 e_1=\frac{(1,8.2)^\top}{\sqrt{1+8.2^2}},\qquad
 e_2=\frac{(-8.2,1)^\top}{\sqrt{1+8.2^2}}.
\]
We take $s_\parallel=1.4\times10^{-3}$ and $s_\perp=4.5\times10^{-5}$,
so that $\nabla_u\mathcal N=J_u^\top\nabla_p\mathcal N$. The initial
Newton search holds $\Delta_\epsilon$ fixed in physical coordinates.

\paragraph{Navigator replay.}
For Figure~\ref{fig:ising_island}(b) we replay the first 32 recorded
points (\path{benchmarks/pmp_ising3d/coords32.json}) of the original
search at 512 bits with \texttt{-{}-no-cascade} and
\texttt{-{}-cheb-nodes 0}. Both sequences share the first cold solve.
For each subsequent point we either launch a fresh process or
update the sampled problem and transfer the previous iterate.
The first cold attempt uses internal gap tolerances smaller by
a factor of 1024 than the first warm attempt so that larger cold-start
feasibility residuals are less likely to violate the complementarity
check via~\eqref{eq:audit_gap_identity}. Both sequences use
the same independent acceptance tests. We sum \texttt{solve\_s}
once per point, including all attempts at the eight points that
required cold retries. The totals exclude block generation, setup,
updates, gradient evaluation and independent checks.
\clearpage


\providecommand{\href}[2]{#2}\begingroup\raggedright\endgroup

\end{document}

%% file: ising_performance.tex
\begin{figure}[!htbp]
\centering
\includegraphics[width=\linewidth]{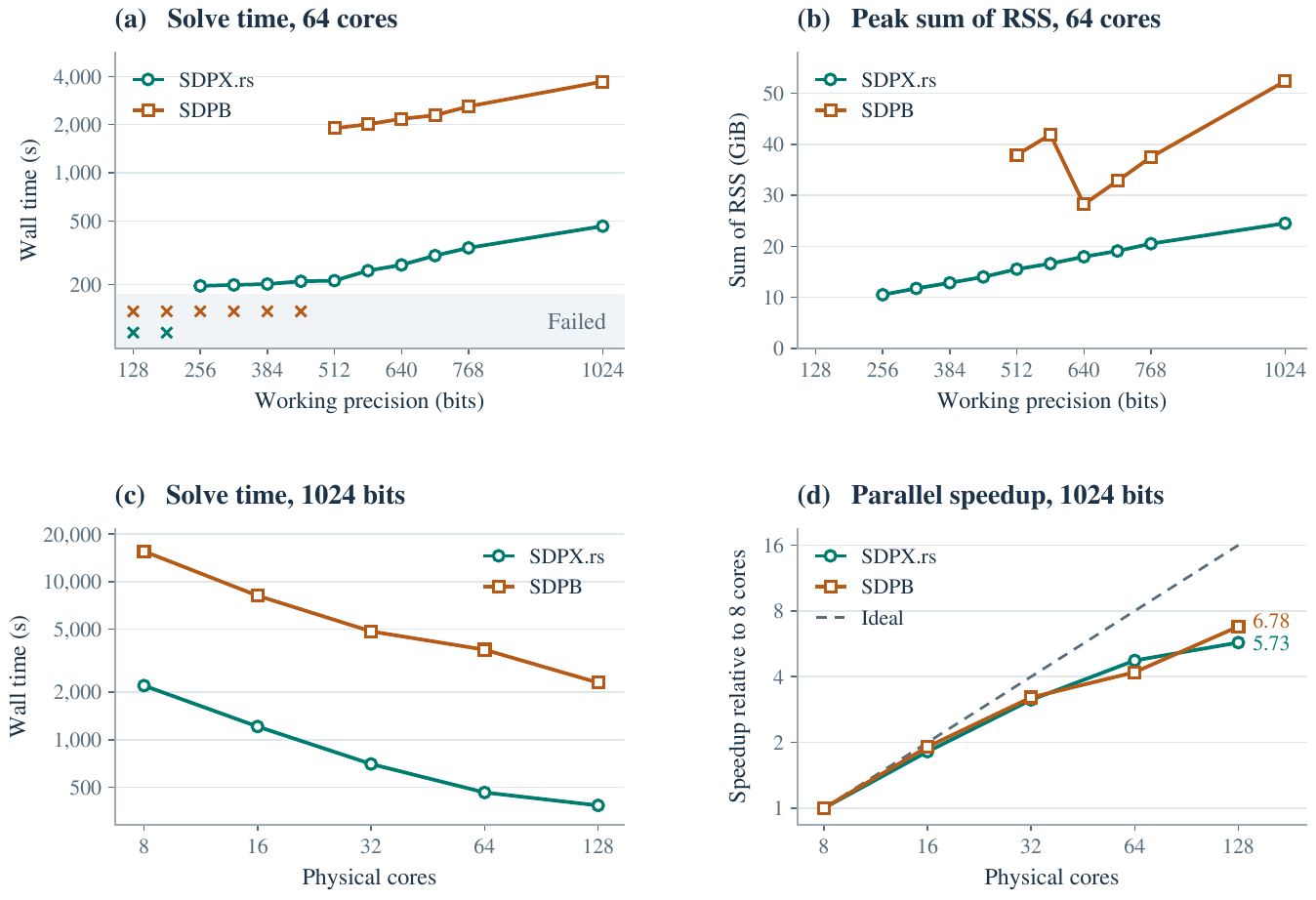}
\caption{Working precision and single-node scaling for M27.
The top row shows (a) solve time and (b) peak aggregate RSS as
functions of working precision on 64 physical cores. Crosses in
the shaded region indicate unsuccessful runs and carry no timing
information. Shared memory pages may be counted more than once.
The bottom row shows (c) solve time at 1024 bits and (d) parallel
speedup $T(8)/T(c)$ relative to each solver's eight-core run.
The dashed line gives the ideal speedup $c/8$ for $c$ cores. Both time axes
are logarithmic and all solve times exclude PMP conversion.
The two studies share the 64-core run at 1024 bits.}
\label{fig:ising_m27}
\end{figure}

\paragraph{Working precision, speed, and memory comparison.}
Table~\ref{tab:bench_pmp_prec} and Figure~\ref{fig:ising_m27}(a,b)
compare \sdpx{} and \sdpb{} on M27 across working precisions from 128 to
1024 bits on 64 physical cores, starting from the same 1216-bit XML
input. To benchmark full central-path convergence on equal footing, early
feasibility termination is disabled and both solvers are required to
drive primal error, dual error, and duality gap below $10^{-30}$.

\input{ising_table}

Three observations stand out. First, \sdpx{} converges at 256 bits,
whereas \sdpb{} requires 512 bits, and it does so in roughly half the
iterations ($70$ steps at every converged precision versus $141$ for
\sdpb{}). Every \sdpb{} run below 512 bits ends in a Cholesky
factorization failure.\footnote{At 448 bits, for example, \sdpb{} reaches
duality gap $8.48\times10^{-33}$ while dual feasibility stalls at
$1.06\times10^{-24}$, after which a Schur-complement block is no longer
numerically positive definite. We have not isolated the cause. Likely
contributing factors in \sdpx{} are cone-preserving Ruiz equilibration
(Section~\ref{sec:schur_reductions}), Nesterov--Todd scaling
(Section~\ref{sec:ipm_kkt}) and the certified backward-error checks of
Section~\ref{sec:arith_rns}, but differences in initialization and
step-length rules may matter as well. In exclusion scans where only a
separating functional is needed rather than a $10^{-30}$ optimum, the
\texttt{DualFeasible} early exit of Section~\ref{sec:verification}
terminates earlier still.}

Second, across all six precisions where both solvers converge
(512--1024 bits), \sdpx{} achieves a $7.5$--$9.0\times$ solve-time
speedup ($7.4$--$8.7\times$ including PMP conversion) while
cutting peak aggregate resident memory by $36\%$--$60\%$. The \sdpx{}
solve time grows only mildly between 256 and 512 bits, consistent with
\texttt{f64}-preconditioned iterative refinement amortizing the dense
condensed Schur solves while confining multiprecision arithmetic to
residual evaluations and \texttt{RNS-BLAS} bilinear contractions in a
single shared-memory process.\footnote{The drop in
\sdpb{} peak aggregate RSS from 576 to 640 bits also appears in the
median sampled RSS ($41.55$ to $27.86$\,GiB); its origin is unclear.}

\paragraph{Single-node strong scaling.}
Figure~\ref{fig:ising_m27}(c,d) examines strong scaling on M27 at 1024
bits across $c\in\{8,16,32,64,128\}$ physical cores on a single node,
comparing shared-memory thread parallelism in \sdpx{} against
one-rank-per-core MPI execution in \sdpb{}, with parallel efficiency
measured relative to eight cores:
\[
  E(c)=\frac{8\,T(8)}{c\,T(c)}.
\]
Iteration counts remain invariant ($70$ vs.\ $141$) across all core
counts. Parallel efficiency falls steadily for both solvers: at 64 cores
$E(64)\simeq59\%$ for \sdpx{} and $52\%$ for \sdpb{}, and at 128 cores
$E(128)\simeq36\%$ and $42\%$, respectively, so that the overall 8-to-128-core
speedups are $5.7$ for \sdpx{} and $6.8$ for \sdpb{}. We have not
profiled the causes of this saturation. Throughout $8\leq c\leq128$,
\sdpx{} remains $6.0\text{--}8.0\times$
faster than \sdpb{}---an 8-core \sdpx{} run completing slightly faster
than a 128-core \sdpb{} run.

%% file: ising_table.tex
\begin{table}[!htbp]
\centering\small
\setlength{\tabcolsep}{3pt}
\begin{tabular*}{\linewidth}{@{\extracolsep{\fill}}rrrrrrrrr@{}}
\toprule
& \multicolumn{4}{c}{\sdpx{}} & \multicolumn{4}{c}{\sdpb{}}\\
\cmidrule(lr){2-5}\cmidrule(l){6-9}
Bits & Convert & Solve & Total & GiB & Convert & Solve & Total & GiB\\
\midrule
128 & 6.78 & \multicolumn{3}{c}{Numerical error} & 22.45 & \multicolumn{3}{c}{Cholesky failure}\\
192 & 7.78 & \multicolumn{3}{c}{Numerical error} & 22.77 & \multicolumn{3}{c}{Cholesky failure}\\
\addlinespace[2pt]
256 & 7.48 & 196.51 & 203.99 & 10.51 & 23.36 & \multicolumn{3}{c}{Cholesky failure}\\
320 & 8.88 & 199.23 & 208.11 & 11.75 & 27.57 & \multicolumn{3}{c}{Cholesky failure}\\
384 & 8.48 & 201.73 & 210.21 & 12.84 & 22.35 & \multicolumn{3}{c}{Cholesky failure}\\
448 & 8.18 & 209.83 & 218.01 & 14.00 & 24.71 & \multicolumn{3}{c}{Cholesky failure}\\
\addlinespace[2pt]
512 & 8.88 & 211.90 & 220.79 & 15.52 & 23.96 & 1897.85 & 1921.80 & 37.92\\
576 & 9.33 & 244.49 & 253.82 & 16.60 & 26.07 & 2011.28 & 2037.35 & 41.89\\
640 & 8.05 & 265.68 & 273.73 & 17.96 & 32.69 & 2172.20 & 2204.89 & 28.24\\
704 & 10.43 & 303.86 & 314.29 & 19.08 & 26.87 & 2287.39 & 2314.26 & 32.81\\
768 & 10.08 & 339.57 & 349.66 & 20.52 & 26.26 & 2600.22 & 2626.48 & 37.48\\
\addlinespace[2pt]
1024 & 11.34 & 463.93 & 475.27 & 24.51 & 28.63 & 3714.04 & 3742.67 & 52.37\\
\bottomrule
\end{tabular*}
\caption{Working precision and solver performance for M27 on
64 physical cores. All times are in seconds. We sum the conversion
and solve times before rounding the total.
Both solvers use the same 1216-bit XML input and a common convergence
tolerance of $10^{-30}$. Memory is the peak aggregate RSS during
the solve, in GiB. For unsuccessful runs, we report the failure mode
and omit the solve time, total time and memory.}
\label{tab:bench_pmp_prec}
\end{table}

%% file: ising_navigator.tex
\begin{figure}[!htbp]
\centering
\includegraphics[width=\linewidth]{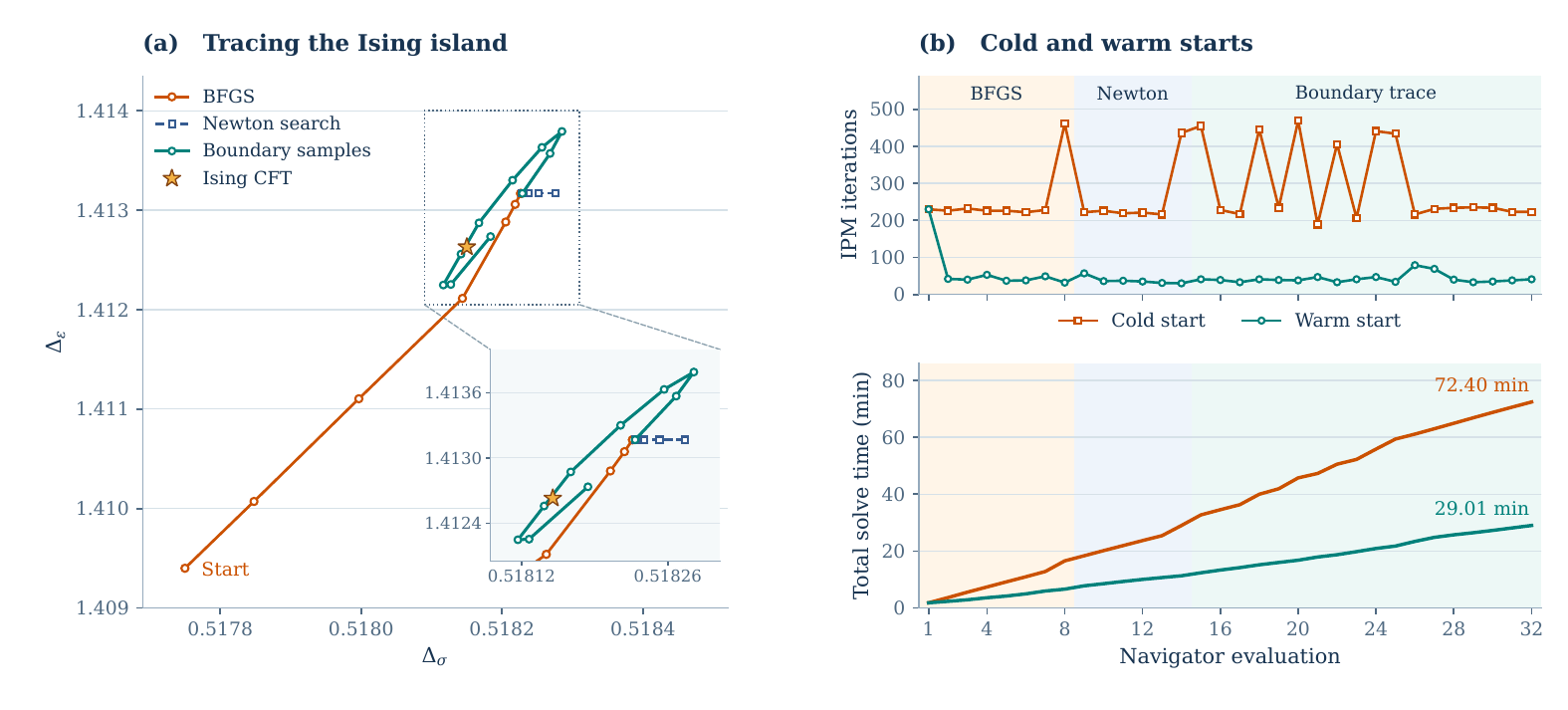}
\caption{The three-dimensional Ising navigator at $\Lambda=19$
with a free OPE ratio, using 512-bit arithmetic on 64 physical cores.
(a) BFGS localization, the initial Newton search and the trace in
both directions in the $(\Delta_\sigma,\Delta_\epsilon)$ plane.
The inset shows ten samples near $\mathcal N=0$, connected as a
guide to the eye. The star marks the reference dimensions
$(0.51815,1.41263)$. (b) Cold and warm starts in an \sdpx{} replay
of the first 32 evaluations of the main trajectory. The upper panel
shows the number of interior-point iterations per evaluation and the
lower panel shows the cumulative solve time. Shaded regions distinguish
the three stages of the search. Both sequences share the initial
cold solve, and all subsequent solver attempts are included.}
\label{fig:ising_island}
\end{figure}

\paragraph{Boundary localization and operator-changing warm starts.}
Figure~\ref{fig:ising_island}(a) illustrates the three-stage navigator
search at $\Lambda=19$ ($k_{\max}=20$, $\ell_{\max}=24$) in 512-bit
arithmetic on 64 physical cores ($\epsilon_{\rm feas}=10^{-26}$,
$\epsilon_{\rm gap}=10^{-16}$). After rotating and rescaling
$(\Delta_\sigma,\Delta_\epsilon)$ into principal-axis coordinates $u$
aligned with the elongated island (Appendix~\ref{app:repro}), seven BFGS
descent steps~\cite{Reehorst:2021ykw} move from an excluded point
($\mathcal N>0$) into the allowed interior ($\mathcal N<0$), six 1D
Newton steps at fixed $\Delta_\epsilon$ locate an initial boundary root
$\mathcal N=0$, and a tangent-predictor / normal-Newton-corrector loop
\[
  \delta u=-\frac{\mathcal N(u)}{\|\nabla_u\mathcal N(u)\|^2}
  \nabla_u\mathcal N(u)
\]
traces the $\mathcal N=0$ level curve in both directions around the 3D
Ising CFT reference point.\footnote{Starting from
$p_0=(0.51775,1.40940)$ with $\mathcal N(p_0)\simeq3.71\times10^{-2}$,
BFGS reaches $p_{\rm in}\simeq(0.518226,1.413168)$ with
$\mathcal N(p_{\rm in})\simeq-5.72\times10^{-7}$, and stepping
$\Delta_\sigma$ by $+5\times10^{-5}$ followed by 1D Newton converges near
$(0.518229,1.413168)$ ($\mathcal N\simeq1.72\times10^{-7}$). The ten
inset samples approach $\mathcal N=0$ from the excluded side with
$5.79\times10^{-8}\lesssim\mathcal N\lesssim1.53\times10^{-5}$; connecting
segments are guides to the eye and do not establish contour closure.}

Unlike the fixed-operator scans of Sections~\ref{sec:bench_lp}
and~\ref{sec:bench_socp}, every step in $(\Delta_\sigma,\Delta_\epsilon)$
modifies the crossing blocks and rebuilds the sampled operator $A(p)$.
Replaying the first 32 trajectory evaluations (eight BFGS, six 1D Newton,
and eighteen contour steps from a shared initial cold solve) shows that
updating the sampled PMP in place and warm-starting from the preceding
centered checkpoint (Section~\ref{sec:warm_starts}) remains highly
effective (Figure~\ref{fig:ising_island}(b)): both sequences pass all
32 acceptance audits with $\mathcal N(p)$ agreeing to within
$6.17\times10^{-17}$, while warm starts cut total iterations across the
31 continuation points by nearly $7\times$ ($8\,682$ to $1\,285$) and
reduce cumulative solve time across all 32 evaluations by $60\%$ ($72.40$
to $29.01$ minutes including the shared $1.84$-minute initial cold solve,
or $70.56$ to $27.18$ minutes across the 31 continuation points---a
$2.6\times$ speedup, and $2.45\times$ during boundary
tracing).\footnote{Reported solve times include all solver attempts and
exclude block generation, model updates, gradient evaluation, and
external audits. Because a small objective gap alone does not bound
complementarity when feasibility residuals are nonzero~\eqref{eq:audit_gap_identity},
cold starts use a tighter internal gap threshold; eight cold points
required retry solves to pass complementarity, whereas every warm start
passed on its first attempt (restricting to the 23 continuation points
where cold starts also passed on the first attempt still yields a
$2.05\times$ warm-start speedup).}

%% file: main.bbl
\begin{thebibliography}{99}

\bibitem{Rattazzi:2008pe}
R.~Rattazzi, V.S.~Rychkov, E.~Tonni and A.~Vichi, \emph{{Bounding scalar
  operator dimensions in 4D CFT}},
  \href{https://doi.org/10.1088/1126-6708/2008/12/031}{\emph{JHEP} {\bfseries
  12} (2008) 031} [\href{https://arxiv.org/abs/0807.0004}{{\ttfamily
  0807.0004}}].

\bibitem{El-Showk:2012cjh}
S.~El-Showk, M.F.~Paulos, D.~Poland, S.~Rychkov, D.~Simmons-Duffin and
  A.~Vichi, \emph{{Solving the 3D Ising Model with the Conformal Bootstrap}},
  \href{https://doi.org/10.1103/PhysRevD.86.025022}{\emph{Phys. Rev. D}
  {\bfseries 86} (2012) 025022}
  [\href{https://arxiv.org/abs/1203.6064}{{\ttfamily 1203.6064}}].

\bibitem{Kos:2014bka}
F.~Kos, D.~Poland and D.~Simmons-Duffin, \emph{{Bootstrapping Mixed Correlators
  in the 3D Ising Model}},
  \href{https://doi.org/10.1007/JHEP11(2014)109}{\emph{JHEP} {\bfseries 11}
  (2014) 109} [\href{https://arxiv.org/abs/1406.4858}{{\ttfamily 1406.4858}}].

\bibitem{Poland:2018epd}
D.~Poland, S.~Rychkov and A.~Vichi, \emph{{The Conformal Bootstrap: Theory,
  Numerical Techniques, and Applications}},
  \href{https://doi.org/10.1103/RevModPhys.91.015002}{\emph{Rev. Mod. Phys.}
  {\bfseries 91} (2019) 015002}
  [\href{https://arxiv.org/abs/1805.04405}{{\ttfamily 1805.04405}}].

\bibitem{Hellerman:2009bu}
S.~Hellerman, \emph{{A Universal Inequality for CFT and Quantum Gravity}},
  \href{https://doi.org/10.1007/JHEP08(2011)130}{\emph{JHEP} {\bfseries 08}
  (2011) 130} [\href{https://arxiv.org/abs/0902.2790}{{\ttfamily 0902.2790}}].

\bibitem{Friedan:2013cba}
D.~Friedan and C.A.~Keller, \emph{{Constraints on 2d CFT partition functions}},
  \href{https://doi.org/10.1007/JHEP10(2013)180}{\emph{JHEP} {\bfseries 10}
  (2013) 180} [\href{https://arxiv.org/abs/1307.6562}{{\ttfamily 1307.6562}}].

\bibitem{Collier:2016cls}
S.~Collier, Y.-H.~Lin and X.~Yin, \emph{{Modular Bootstrap Revisited}},
  \href{https://doi.org/10.1007/JHEP09(2018)061}{\emph{JHEP} {\bfseries 09}
  (2018) 061} [\href{https://arxiv.org/abs/1608.06241}{{\ttfamily
  1608.06241}}].

\bibitem{Afkhami-Jeddi:2019zci}
N.~Afkhami-Jeddi, T.~Hartman and A.~Tajdini, \emph{{Fast Conformal Bootstrap
  and Constraints on 3d Gravity}},
  \href{https://doi.org/10.1007/JHEP05(2019)087}{\emph{JHEP} {\bfseries 05}
  (2019) 087} [\href{https://arxiv.org/abs/1903.06272}{{\ttfamily
  1903.06272}}].

\bibitem{Hartman:2019pcd}
T.~Hartman, D.~Maz{\'a}{\v{c}} and L.~Rastelli, \emph{{Sphere Packing and
  Quantum Gravity}}, \href{https://doi.org/10.1007/JHEP12(2019)048}{\emph{JHEP}
  {\bfseries 12} (2019) 048}
  [\href{https://arxiv.org/abs/1905.01319}{{\ttfamily 1905.01319}}].

\bibitem{Adams:2006sv}
A.~Adams, N.~Arkani-Hamed, S.~Dubovsky, A.~Nicolis and R.~Rattazzi,
  \emph{{Causality, analyticity and an IR obstruction to UV completion}},
  \href{https://doi.org/10.1088/1126-6708/2006/10/014}{\emph{JHEP} {\bfseries
  10} (2006) 014} [\href{https://arxiv.org/abs/hep-th/0602178}{{\ttfamily
  hep-th/0602178}}].

\bibitem{Arkani-Hamed:2020blm}
N.~Arkani-Hamed, T.-C.~Huang and Y.-t.~Huang, \emph{{The EFT-Hedron}},
  \href{https://doi.org/10.1007/JHEP05(2021)259}{\emph{JHEP} {\bfseries 05}
  (2021) 259} [\href{https://arxiv.org/abs/2012.15849}{{\ttfamily
  2012.15849}}].

\bibitem{Caron-Huot:2020cmc}
S.~Caron-Huot and V.~Van~Duong, \emph{{Extremal Effective Field Theories}},
  \href{https://doi.org/10.1007/JHEP05(2021)280}{\emph{JHEP} {\bfseries 05}
  (2021) 280} [\href{https://arxiv.org/abs/2011.02957}{{\ttfamily
  2011.02957}}].

\bibitem{Tolley:2020gtv}
A.J.~Tolley, Z.-Y.~Wang and S.-Y.~Zhou, \emph{{New positivity bounds from full
  crossing symmetry}},
  \href{https://doi.org/10.1007/JHEP05(2021)255}{\emph{JHEP} {\bfseries 05}
  (2021) 255} [\href{https://arxiv.org/abs/2011.02400}{{\ttfamily
  2011.02400}}].

\bibitem{Bellazzini:2020cot}
B.~Bellazzini, J.~Elias~Mir{\'o}, R.~Rattazzi, M.~Riembau and F.~Riva,
  \emph{{Positive moments for scattering amplitudes}},
  \href{https://doi.org/10.1103/PhysRevD.104.036006}{\emph{Phys. Rev. D}
  {\bfseries 104} (2021) 036006}
  [\href{https://arxiv.org/abs/2011.00037}{{\ttfamily 2011.00037}}].

\bibitem{Paulos:2016but}
M.F.~Paulos, J.~Penedones, J.~Toledo, B.C.~van Rees and P.~Vieira, \emph{{The
  S-matrix bootstrap II: two dimensional amplitudes}},
  \href{https://doi.org/10.1007/JHEP11(2017)143}{\emph{JHEP} {\bfseries 11}
  (2017) 143} [\href{https://arxiv.org/abs/1607.06110}{{\ttfamily
  1607.06110}}].

\bibitem{Paulos:2017fhb}
M.F.~Paulos, J.~Penedones, J.~Toledo, B.C.~van Rees and P.~Vieira, \emph{{The
  S-matrix bootstrap. Part III: higher dimensional amplitudes}},
  \href{https://doi.org/10.1007/JHEP12(2019)040}{\emph{JHEP} {\bfseries 12}
  (2019) 040} [\href{https://arxiv.org/abs/1708.06765}{{\ttfamily
  1708.06765}}].

\bibitem{Guerrieri:2021ivu}
A.~Guerrieri, J.~Penedones and P.~Vieira, \emph{{Where Is String Theory in the
  Space of Scattering Amplitudes?}},
  \href{https://doi.org/10.1103/PhysRevLett.127.081601}{\emph{Phys. Rev. Lett.}
  {\bfseries 127} (2021) 081601}
  [\href{https://arxiv.org/abs/2102.02847}{{\ttfamily 2102.02847}}].

\bibitem{Kruczenski:2022lot}
M.~Kruczenski, J.~Penedones and B.C.~van Rees, \emph{{Snowmass White Paper:
  S-matrix Bootstrap}},  \href{https://arxiv.org/abs/2203.02421}{{\ttfamily arXiv:2203.02421}}.

\bibitem{EliasMiro:2026phases}
J.~Elias~Mir\'o, A.~Guerrieri and M.A.~G\"um\"u\c{s}, \emph{{The Phases of the
  Scalar S-Matrix Island}},  \href{https://arxiv.org/abs/2605.06613}{{\ttfamily arXiv:2605.06613}}.

\bibitem{Caron-Huot:2021rmr}
S.~Caron-Huot, D.~Maz\'a\v{c}, L.~Rastelli and D.~Simmons-Duffin,
  \emph{{Sharp boundaries for the swampland}},
  \href{https://doi.org/10.1007/JHEP07(2021)110}{\emph{JHEP}
  {\bfseries 07} (2021) 110}
  [\href{https://arxiv.org/abs/2102.08951}{{\ttfamily 2102.08951}}].

\bibitem{Lin:2020mme}
H.W.~Lin, \emph{{Bootstraps to strings: solving random matrix models with
  positivity}}, \href{https://doi.org/10.1007/JHEP06(2020)090}{\emph{JHEP}
  {\bfseries 06} (2020) 090}
  [\href{https://arxiv.org/abs/2002.08387}{{\ttfamily 2002.08387}}].

\bibitem{Han:2020bkb}
X.~Han, S.A.~Hartnoll and J.~Kruthoff, \emph{{Bootstrapping Matrix Quantum
  Mechanics}},
  \href{https://doi.org/10.1103/PhysRevLett.125.041601}{\emph{Phys. Rev. Lett.}
  {\bfseries 125} (2020) 041601}
  [\href{https://arxiv.org/abs/2004.10212}{{\ttfamily 2004.10212}}].

\bibitem{Berenstein:2021dyf}
D.~Berenstein and G.~Hulsey, \emph{{Bootstrapping Simple QM Systems}},
  \href{https://arxiv.org/abs/2108.08757}{{\ttfamily arXiv:2108.08757}}.

\bibitem{Kazakov:2021lel}
V.~Kazakov and Z.~Zheng, \emph{{Analytic and numerical bootstrap for one-matrix
  model and ``unsolvable'' two-matrix model}},
  \href{https://doi.org/10.1007/JHEP06(2022)030}{\emph{JHEP} {\bfseries 06}
  (2022) 030} [\href{https://arxiv.org/abs/2108.04830}{{\ttfamily
  2108.04830}}].

\bibitem{Anderson:2016rcw}
P.D.~Anderson and M.~Kruczenski, \emph{{Loop Equations and bootstrap methods in
  the lattice}},
  \href{https://doi.org/10.1016/j.nuclphysb.2017.06.009}{\emph{Nucl. Phys. B}
  {\bfseries 921} (2017) 702}
  [\href{https://arxiv.org/abs/1612.08140}{{\ttfamily 1612.08140}}].

\bibitem{Cho:2022lcj}
M.~Cho, B.~Gabai, Y.-H.~Lin, V.A.~Rodriguez, J.~Sandor and X.~Yin,
  \emph{{Bootstrapping the Ising Model on the Lattice}},
  \href{https://arxiv.org/abs/2206.12538}{{\ttfamily arXiv:2206.12538}}.

\bibitem{Kazakov:2022xuh}
V.~Kazakov and Z.~Zheng, \emph{{Bootstrap for lattice Yang-Mills theory}},
  \href{https://doi.org/10.1103/PhysRevD.107.L051501}{\emph{Phys. Rev. D}
  {\bfseries 107} (2023) L051501}
  [\href{https://arxiv.org/abs/2203.11360}{{\ttfamily 2203.11360}}].

\bibitem{Kazakov:2024ald}
V.~Kazakov and Z.~Zheng, \emph{{Bootstrap for Finite $N$ Lattice Yang-Mills
  Theory}}, \href{https://doi.org/10.1007/JHEP03(2025)099}{\emph{JHEP}
  {\bfseries 03} (2025) 099}
  [\href{https://arxiv.org/abs/2404.16925}{{\ttfamily 2404.16925}}].

\bibitem{Fawzi:2023fpg}
H.~Fawzi, O.~Fawzi and S.O.~Scalet, \emph{{Certified algorithms for equilibrium
  states of local quantum Hamiltonians}},
  \href{https://doi.org/10.1038/s41467-024-51592-3}{\emph{Nature Commun.}
  {\bfseries 15} (2024) 7394}
  [\href{https://arxiv.org/abs/2311.18706}{{\ttfamily 2311.18706}}].

\bibitem{Cho:2024owx}
M.~Cho, B.~Gabai, J.~Sandor and X.~Yin, \emph{{Thermal Bootstrap of Matrix
  Quantum Mechanics}},
  \href{https://doi.org/10.1007/JHEP04(2025)186}{\emph{JHEP} {\bfseries 04}
  (2025) 186} [\href{https://arxiv.org/abs/2410.04262}{{\ttfamily
  2410.04262}}].

\bibitem{Barthel:2012sdp}
T.~Barthel and R.~H{\"u}bener, \emph{{Solving Condensed-Matter Ground-State Problems by Semidefinite Relaxations}},
  \href{https://doi.org/10.1103/PhysRevLett.108.200404}{\emph{Phys. Rev. Lett.} {\bfseries 108} (2012) 200404}
  [\href{https://arxiv.org/abs/1106.4966}{{\ttfamily 1106.4966}}].

\bibitem{Navascues:2008npa}
M.~Navascu{\'e}s, S.~Pironio and A.~Ac{\'i}n, \emph{{A convergent hierarchy of semidefinite programs characterizing the set of quantum correlations}},
  \href{https://doi.org/10.1088/1367-2630/10/7/073013}{\emph{New J. Phys.} {\bfseries 10} (2008) 073013}
  [\href{https://arxiv.org/abs/0803.4290}{{\ttfamily 0803.4290}}].

\bibitem{Simmons-Duffin:2015qma}
D.~Simmons-Duffin, \emph{{A Semidefinite Program Solver for the Conformal
  Bootstrap}}, \href{https://doi.org/10.1007/JHEP06(2015)174}{\emph{JHEP}
  {\bfseries 06} (2015) 174}
  [\href{https://arxiv.org/abs/1502.02033}{{\ttfamily 1502.02033}}].

\bibitem{Landry:2019qug}
W.~Landry and D.~Simmons-Duffin, \emph{{Scaling the semidefinite program solver
  SDPB}},  \href{https://arxiv.org/abs/1909.09745}{{\ttfamily arXiv:1909.09745}}.

\bibitem{Kos:2016ysd}
F.~Kos, D.~Poland, D.~Simmons-Duffin and A.~Vichi, \emph{{Precision Islands in
  the Ising and $O(N)$ Models}},
  \href{https://doi.org/10.1007/JHEP08(2016)036}{\emph{JHEP} {\bfseries 08}
  (2016) 036} [\href{https://arxiv.org/abs/1603.04436}{{\ttfamily
  1603.04436}}].

\bibitem{Reehorst:2021ykw}
M.~Reehorst, S.~Rychkov, D.~Simmons-Duffin, B.~Sirois, N.~Su and B.C.~van Rees,
  \emph{{Navigator Function for the Conformal Bootstrap}},
  \href{https://doi.org/10.21468/SciPostPhys.11.3.072}{\emph{SciPost Phys.}
  {\bfseries 11} (2021) 072}
  [\href{https://arxiv.org/abs/2104.09518}{{\ttfamily 2104.09518}}].

\bibitem{mosek}
{MOSEK ApS}, \href{https://docs.mosek.com/11.2/intro/index.html}
  {\emph{The MOSEK Optimization Suite}}, version 11.2 (2026).

\bibitem{Goulart:2024clarabel}
P.J.~Goulart and Y.~Chen, \emph{{Clarabel: An interior-point solver for conic
  programs with quadratic objectives}},
  \href{https://arxiv.org/abs/2405.12762}{{\ttfamily arXiv:2405.12762}}.

\bibitem{Coey:2020hypatia}
C.~Coey, L.~Kapelevich and J.P.~Vielma, \emph{{Solving natural conic
  formulations with Hypatia.jl}}, {\emph{INFORMS J. Comput.} {\bfseries 34}
  (2022) 2686} [\href{https://arxiv.org/abs/2005.01136}{{\ttfamily
  2005.01136}}].

\bibitem{Guerrieri:2026scone}
A.~Guerrieri, \emph{{scone: a cone solver for the S-matrix bootstrap}},
  \href{https://arxiv.org/abs/2612.18881}{{\ttfamily arXiv:2612.18881}}.

\bibitem{Nakata:2010sdpa}
M.~Nakata, \emph{{A numerical evaluation of highly accurate multiple-precision
  arithmetic version of semidefinite programming solver: SDPA-GMP, -QD and
  -DD}},  in \emph{2010 IEEE International Symposium on Computer-Aided Control
  System Design}, pp.~29--34, 2010,
  \href{https://doi.org/10.1109/CACSD.2010.5612693}{DOI}.

\bibitem{Zheng:sdpa_omp}
Z.~Zheng, ``{\texttt{SDPA-OMP}: OpenMP-Threaded High-Precision SDPA Solvers
  (\texttt{sdpa-gmp-omp}, \texttt{sdpa-qd-omp}, \texttt{sdpa-dd-omp})}.''
  \url{https://github.com/Canonical111/sdpa-gmp-omp}, 2024.

\bibitem{He:2024qics}
K.~He, J.~Saunderson and H.~Fawzi, \emph{{QICS: Quantum Information Conic
  Solver}},  \href{https://arxiv.org/abs/2410.17803}{{\ttfamily arXiv:2410.17803}}.

\bibitem{sdpx_rs}
Y.~Xu, ``{\texttt{SDPX.rs}: A High-Precision Conic Solver in Rust for the
  Numerical Bootstrap}.''
  \url{https://github.com/yongjunx23-del/SDPX.rs}, 2026.

\bibitem{Nesterov:1994}
Y.~Nesterov and A.~Nemirovskii, \emph{{Interior-Point Polynomial Algorithms in
  Convex Programming}}, SIAM (1994).

\bibitem{Boyd:2004}
S.~Boyd and L.~Vandenberghe, \emph{{Convex Optimization}}, Cambridge University
  Press (2004).

\bibitem{Lin:2025srf}
H.W.~Lin and Z.~Zheng, \emph{{High-Precision Bootstrap of Multimatrix
  Quantum Mechanics}},
  \href{https://doi.org/10.1103/cyq8-4sd7}{\emph{Phys. Rev. Lett.}
  {\bfseries 136} (2026) 181603}
  [\href{https://arxiv.org/abs/2507.21007}{{\ttfamily 2507.21007}}].

\bibitem{Adams:2025nww}
S.M.~Adams, \emph{{Thermal bootstrap of large-$N$ matrix models via
  conic optimization}},
  \href{https://doi.org/10.1007/JHEP04(2026)193}{\emph{JHEP}
  {\bfseries 04} (2026) 193}
  [\href{https://arxiv.org/abs/2511.01209}{{\ttfamily 2511.01209}}].

\bibitem{Fawzi:2019ore}
H.~Fawzi, J.~Saunderson and P.A.~Parrilo, \emph{{Semidefinite approximations of
  the matrix logarithm}},
  \href{https://doi.org/10.1007/s10208-018-9385-0}{\emph{Found. Comput. Math.}
  {\bfseries 19} (2019) 259}
  [\href{https://arxiv.org/abs/1705.00812}{{\ttfamily 1705.00812}}].

\bibitem{Lasserre:2001}
J.B.~Lasserre, \emph{{Global Optimization with Polynomials and the Problem of
  Moments}}, {\emph{SIAM J. Optim.} {\bfseries 11} (2001) 796}.

\bibitem{Borwein:1981facial}
J.M.~Borwein and H.~Wolkowicz, \emph{{Facial reduction for a cone-convex
  programming problem}}, {\emph{J. Austral. Math. Soc. Ser. A} {\bfseries 30}
  (1981) 369}.

\bibitem{Ye:1994hsd}
Y.~Ye, M.J.~Todd and S.~Mizuno, \emph{{An $O(\sqrt{n}L)$-iteration homogeneous
  and self-dual linear programming algorithm}}, {\emph{Math. Oper. Res.}
  {\bfseries 19} (1994) 53}.

\bibitem{NesterovTodd:1998}
Yu.E.~Nesterov and M.J.~Todd, \emph{Primal-Dual Interior-Point
  Methods for Self-Scaled Cones},
  \href{https://doi.org/10.1137/S1052623495290209}
  {\emph{SIAM J. Optim.} {\bfseries 8} (1998) 324}.

\bibitem{Mehrotra:1992}
S.~Mehrotra, \emph{On the Implementation of a Primal-Dual Interior
  Point Method},
  \href{https://doi.org/10.1137/0802028}{\emph{SIAM J. Optim.}
  {\bfseries 2} (1992) 575}.

\bibitem{Ruiz:2001}
D.~Ruiz, \emph{A scaling algorithm to equilibrate both rows and
  columns norms in matrices},
  \href{https://www.numerical.rl.ac.uk/media/reports/drRAL2001034.pdf}
  {Technical Report RAL-TR-2001-034}, Rutherford Appleton
  Laboratory (2001).

\bibitem{Gu:1995dc}
M.~Gu and S.C.~Eisenstat, \emph{{A Divide-and-Conquer Algorithm for the
  Symmetric Tridiagonal Eigenproblem}}, {\emph{SIAM J. Matrix Anal. Appl.}
  {\bfseries 16} (1995) 172}.

\bibitem{Ozaki:2025scheme2}
K.~Ozaki, Y.~Uchino and T.~Imamura, \emph{{Ozaki Scheme~II: A GEMM-oriented
  emulation of floating-point matrix multiplication using an integer modular
  technique}},
  \href{https://doi.org/10.1177/10943420261467787}{\emph{Int. J. High
  Perform. Comput. Appl.} (2026)}
  [\href{https://arxiv.org/abs/2504.08009}{{\ttfamily 2504.08009}}].

\bibitem{Chang:2024stress}
C.-H.~Chang, V.~Dommes, R.S.~Erramilli, A.~Homrich, P.~Kravchuk,
  A.~Liu et~al., \emph{Bootstrapping the 3d Ising Stress Tensor},
  \href{https://doi.org/10.1007/JHEP03(2025)136}{\emph{JHEP}
  {\bfseries 03} (2025) 136}
  [\href{https://arxiv.org/abs/2411.15300}{{\ttfamily 2411.15300}}].

\bibitem{Ozaki:2012efp}
K.~Ozaki, T.~Ogita, S.~Oishi and S.M.~Rump, \emph{{Error-free transformations
  of matrix multiplication by using fast routines of matrix multiplication and
  its applications}}, {\emph{Numer. Algorithms} {\bfseries 59} (2012) 95}.

\bibitem{CarsonHigham:2017}
E.~Carson and N.J.~Higham, \emph{A New Analysis of Iterative
  Refinement and Its Application to Accurate Solution of
  Ill-Conditioned Sparse Linear Systems},
  \href{https://doi.org/10.1137/17M1122918}{\emph{SIAM J. Sci.
  Comput.} {\bfseries 39} (2017) A2834}.

\bibitem{Peng:2026grav}
G.~Peng, L.~Rodina, A.~Tokareva and Y.~Xu, \emph{{Sampling the Graviton Pole
  and Deprojecting the Swampland}},
  \href{https://arxiv.org/abs/2604.15235}{{\ttfamily arXiv:2604.15235}}.

\bibitem{Guerrieri:2021msx}
A.~Guerrieri and A.~Sever, \emph{{Rigorous Bounds on the Analytic $S$ Matrix}},
  \href{https://doi.org/10.1103/PhysRevLett.127.251601}{\emph{Phys. Rev. Lett.}
  {\bfseries 127} (2021) 251601}
  [\href{https://arxiv.org/abs/2106.10257}{{\ttfamily 2106.10257}}].

\bibitem{EliasMiro:2022xaa}
J.~Elias~Mir{\'o}, A.~Guerrieri and M.A.~G{\"u}m{\"u}{\c{s}},
  \emph{{Bridging positivity and S-matrix bootstrap bounds}},
  \href{https://doi.org/10.1007/JHEP05(2023)001}{\emph{JHEP} {\bfseries 05}
  (2023) 001} [\href{https://arxiv.org/abs/2210.01502}{{\ttfamily
  2210.01502}}].

\bibitem{EliasMiro:2025csdr}
J.~Elias~Mir{\'o}, A.~Guerrieri, M.A.~G{\"u}m{\"u}{\c{s}} and A.~Zahed,
  \emph{{A Geometric View on Crossing-Symmetric Dispersion Relations}},
  \href{https://doi.org/10.1007/JHEP07(2026)255}{\emph{JHEP} {\bfseries 07}
  (2026) 255} [\href{https://arxiv.org/abs/2509.14170}{{\ttfamily
  2509.14170}}].

\bibitem{Rodina:2026real}
L.~Rodina, A.~Tokareva and Y.~Xu, \emph{{The Real EFThedron: A Moment Geometry
  for the Nonperturbative S-Matrix}},
  \href{https://arxiv.org/abs/2610.12615}{{\ttfamily arXiv:2610.12615}}.

\bibitem{Guo:2025su3}
Y.~Guo, Z.~Li, G.~Yang and G.~Zhu, \emph{{Bootstrapping $\mathrm{SU}(3)$
  Lattice Yang-Mills Theory}},
  \href{https://doi.org/10.1007/JHEP12(2025)033}{\emph{JHEP} {\bfseries 12}
  (2025) 033} [\href{https://arxiv.org/abs/2502.14421}{{\ttfamily
  2502.14421}}].

\bibitem{Liu:2023elz}
A.~Liu, D.~Simmons-Duffin, N.~Su and B.C.~van Rees, \emph{{Skydiving to
  Bootstrap Islands}},
  \href{https://doi.org/10.1007/JHEP11(2025)003}{\emph{JHEP} {\bfseries 11}
  (2025) 003} [\href{https://arxiv.org/abs/2307.13046}{{\ttfamily
  2307.13046}}].

\bibitem{Chen:2024cuclarabel}
Y.~Chen, D.~Tse, P.~Nobel, P.~Goulart and S.~Boyd,
  \emph{{CuClarabel: GPU Acceleration for a Conic Optimization Solver}},
  \href{https://arxiv.org/abs/2412.19027}{{\ttfamily arXiv:2412.19027}}.

\bibitem{Kouya:2026lu}
T.~Kouya, \emph{{Accelerating Multiple-Precision LU Decomposition
  with Ozaki Scheme~II}},
  \href{https://arxiv.org/abs/2609.29554}{{\ttfamily arXiv:2609.29554}}.

\bibitem{Nakamae:2026cholesky}
H.~Nakamae, T.~Endo and K.~Fujisawa,
  \emph{{Mixed-Precision Cholesky Factorization for Semidefinite
  Programming Using Ozaki Scheme~II}},
  in \href{https://sc26.supercomputing.org/proceedings/workshops/workshop_pages/ws_haclph111.html}
  {\emph{SC26 Workshop on High-Accuracy Computing on Low-Precision
  Hardware}} (2026).

\bibitem{sdpx_jl}
Y.~Xu, ``{\texttt{SDPX.jl}: Arbitrary-Precision Primal-Dual Interior-Point
  Solver for LP, SOCP, and Semidefinite Optimization in Julia}.''
  \url{https://github.com/yongjunx23-del/SDPX.jl}, 2026.

\end{thebibliography}
